\documentclass{article}
\usepackage{graphicx}
\usepackage{amsmath}
\usepackage{mathtools}
\usepackage{amssymb}
\usepackage{ amssymb }
\usepackage{amsthm}
\usepackage{physics}
\usepackage{ dsfont }
\usepackage{braket}
\usepackage{siunitx}
\usepackage{booktabs}
\usepackage{graphicx}
\usepackage{enumerate}
\usepackage{sidecap}
\usepackage[a4paper, total={6in, 8in}]{geometry}
\usepackage [autostyle, english = american]{csquotes}
\MakeOuterQuote{"}
\usepackage{float}
\usepackage[toc,page,title]{appendix}
\usepackage{multirow}
\usepackage{amsthm}
\usepackage{mathtools}
\usepackage{braket}
\usepackage{sidecap}
\usepackage{eucal}
\usepackage{comment}
\usepackage{enumerate}
\usepackage{setspace}
\usepackage[super]{nth}
\usepackage{hyperref}
\usepackage{todonotes}
\usepackage{thmtools}
\usepackage{thm-restate}
\usepackage{bm}
\usepackage{authblk}

\usepackage[capitalise]{cleveref}
\Crefname{lemma}{Lemma}{Lemmas}
\Crefname{proposition}{Proposition}{Propositions}
\Crefname{definition}{Definition}{Definitions}
\Crefname{theorem}{Theorem}{Theorems}
\Crefname{fact}{Fact}{Facts}
\Crefname{conjecture}{Conjecture}{Conjectures}
\Crefname{corollary}{Corollary}{Corollaries}
\Crefname{example}{Example}{Examples}
\Crefname{section}{Section}{Sections}
\Crefname{appendix}{Appendix}{Appendices}
\Crefname{figure}{Fig.}{Figs.}
\Crefname{equation}{Eq.}{Eqs.}
\Crefname{table}{Table}{Tables}
\Crefname{item}{Property}{Properties}
\Crefname{remark}{Remark}{Remarks}
\Crefname{axioms}{Axioms}{Axioms}

\declaretheorem[name=Theorem]{theorem}
\declaretheorem[name=Fact]{fact}
\declaretheorem[name=Lemma]{lemma}
\declaretheorem[name=Definition]{definition}
\declaretheorem[name=Corollary]{corollary}
\declaretheorem[name=Proposition]{proposition}

\usepackage[backend=bibtex,style=alphabetic,doi=false,isbn=false,url=false,maxbibnames=20,sorting=none]{biblatex}
\bibliography{refs}

\newcommand{\Wg}{\textrm{Wg}}

\newcommand{\ntr}[1]{\textrm{tr}_{#1}}
\newcommand{\Udg}{U^{\dagger}}
\newcommand{\Vdg}{V^{\dagger}}
\newcommand{\Ddg}{D^{\dagger}}
\newcommand{\Edg}{E^{\dagger}}
\newcommand{\EE}{\mathbb{E}}
\newcommand{\bigO}{\mathcal{O}}

\newcommand{\fpl}{\mathcal{F}_{t,\lambda}}
\newcommand{\Wmat}{\mathsf{W^{(2t,d)}}}
\newcommand{\Pmat}{\mathsf{P^{(\lambda)}}}
\newcommand{\opnorm}[1]{\norm{#1}_{\text{op}}}

\newcommand{\poly}{\mathsf{poly}}
\newcommand{\negl}{\mathsf{negl}}

\newcommand{\eq}[1]{\text{Eq.~\ref{eq:#1}}}

\newcommand{\thm}[1]{Theorem~\ref{thm:#1}}
\newcommand{\lem}[1]{Lemma~\ref{lem:#1}}

\title{Generating global randomness and hiding nonlocal magic with quantum dynamics on local subsystems}
\date{}

\author[1,*]{Tamara Kohler}
\author[2,\textdagger]{Shengqiao Luo}
\author[3,\textdaggerdbl]{Arjun Mirani}
\author[3,\S]{Huaijin Wang}
\affil[1]{Department of Computer Science, Stanford University}
\affil[2]{Department of Computer Science, University of Oxford}
\affil[3]{Leinweber Institute for Theoretical Physics, Stanford University}
\begin{document}

\maketitle
\begingroup
  \renewcommand{\thefootnote}{}%
  \footnotetext{%
    Authors are listed in alphabetical order.\newline
    \mbox{%
      \textsuperscript{*}\texttt{tkohler@stanford.edu},\enspace
      \textsuperscript{\textdagger}\texttt{shengqiao.luo@gtc.ox.ac.uk},\enspace
      \textsuperscript{\textdaggerdbl}\texttt{asmirani@stanford.edu},\enspace
      \textsuperscript{\S}\texttt{jeanhjw@stanford.edu}%
    }%
  }
\endgroup

\begin{abstract}
We provide two classes of results demonstrating how global randomness can emerge from unitary dynamics on local quantum subsystems, requiring only modest initial entanglement between the subsystems. First, we give a sufficient condition for when independent local pseudorandom unitaries can transform a known seed state into globally pseudorandom states without further communication. We specialise to the case where the seed state is a network of Bell pairs, and under suitable cryptographic assumptions we establish necessary and sufficient asymptotic conditions on connectivity of a publicly known network and the size of each local subsystem. Our construction allows connected parties to share only a single Bell pair, replacing large pairwise entanglement resources with sufficient network connectivity. We extend the construction to nonmaximally entangled pairs and auxiliary entangled states. These extensions yield computationally indistinguishable ensembles with zero versus growing nonlocal magic, with separation holding simultaneously across every bipartition of the parties. Second, we study bipartite entangled systems where each subsystem evolves under time-independent chaotic Hamiltonian dynamics. We show that for independently sampled GUE Hamiltonians on each subsystem, the seed entanglement allows the system to form a global polynomial state design in constant time. This holds for arbitrary seed entanglement spectra whose second Renyi entropy is at least $\omega(\log n)$. Replacing the GUE with independent SYK dynamics on each subsystem, this behavior does not persist. We establish no-go results for negligible-error state $t$-designs for every $t \geq 2$ under constant-order SYK dynamics at all times, and for complex SYK of interaction order $2p$, with $p=\omega(\sqrt{N\log N})$ and $p < N/2$ at all polynomial normalized times. In the double-scaling regime, the same witness also gives a distinguisher for an initial normalized-time window $o(N^{1/4})$. In these regimes, our no-go results also rule out negligible-error unitary designs from fixed-time static or single-quench SYK dynamics. Taken together, our results shed new light on the interplay between randomness, entanglement, and nonlocal magic. 
\end{abstract}
\clearpage
\begingroup
\hypersetup{hidelinks}
\tableofcontents
\endgroup

\section{Introduction}

Random quantum states connect fundamental questions about information scrambling to practical methods for characterizing quantum systems~\cite{hayden2007mirrors,huang2020predicting}. 
Generating truly random quantum states requires time exponential in the number of qubits; however, it is possible to construct pseudorandom states, which appear random to bounded observers, with significantly fewer resources \cite{ji2018pseudorandom,aaronson2023quantumpseudoentanglement,schuster2025random}. 

Many constructions generate pseudorandom states using dynamics that couple different parts of the system.
However, interactions coupling distinct parts of a system need not occur during the random dynamics itself.
If local random dynamics are applied to states with preshared-correlations, this can allow local random dynamics to produce global random states \cite{cheng2025tensor,lee2026gluing}. 
This raises the question: when can separated quantum subsystems, evolving independently and exchanging no  information, generate states that appear globally random? 

Local unitaries cannot change the entanglement spectrum across any partition between subsystems. 
Therefore global randomness that emerges from local random dynamics cannot create new entanglement across those partitions, and must instead conceal the structure of entanglement that is already present. Understanding when this is possible requires identifying both the necessary correlations and the dynamical processes capable of using them.

Previous work has made progress on answering this question.
Cheng, Feng and Ippoliti construct pseudorandom states from isometric tensor networks \cite{cheng2025tensor}, and one consequence of their result is a sufficient criteria for local random unitaries to generate pseudorandom states when acting on parties who share Bell pairs.
In subsequent work, Lee, Kwon and Cho
proved an entanglement assisted gluing theorem for local random unitaries acting on arbitrary bipartite pure seeds, and several multipartite families (specifically, quantum Markov chains and GHZ states)~\cite{lee2026gluing}. 
In this work, we formulate a sufficient condition for a multipartite seed state to generate a pseudorandom state ensemble under block local, random  unitary dynamics, without prescribing any tensor network realisation. 
Bell-pair networks provide an application for our result, for which we obtain connectivity conditions which we show are necessary and sufficient if the network is public.
In the Bell-network setting, our bound permits the required connectivity to be distributed across multiple edge-disjoint spanning trees, rather than imposed through large entanglement resources on particular edges as in previous results \cite{cheng2025tensor,lee2026gluing}.
We also show how to modify qualifying seed states, which allows us to use the construction to study what properties can be concealed by global randomness. 

In particular, we study computational hiding of nonlocal magic. 
Nonlocal magic is non-stabilizerness that cannot be removed by arbitrary unitaries acting locally on separate partitions of a state.
It is clear from its definition that nonlocal magic across a particular partition is invariant under unitaries that act locally with respect to that partition.
Therefore the nonlocal magic in a pseudorandom state obtained via our construction is the same as the nonlocal magic in the initial multipartite seed state.
Using this we are able to construct examples of pseudo-nonlocal magic: pairs of computationally indistinguishable state ensembles with zero and growing nonlocal magic, respectively. 
The resource separation holds simultaneously across every bipartition of the blocks, each of which contains $\omega(\log n)$ qubits.

These results motivate connections to holography, where nonlocal magic has been related to the response of cosmic-brane areas \cite{cao2025backreaction}.
Related work connects tripartite nonlocal magic of an encoding’s Choi state to leading matter–geometry coupling in approximate quantum codes \cite{cao2026statedependentgeometriesmagicenrichedquantum}.
It also highlights a resource distinction between pseudorandomness in states, which does not require any Pauli-entangling power across block-respecting cuts in its generating circuit, and pseudorandom dynamics, which does.

The preceding results allow general block-local unitaries. 
We next ask whether initial entanglement can enable global randomness when each subsystem is instead restricted to time-independent Hamiltonian evolution. 
Questions along this line have been studied before.
Previous work has established no-go results showing that evolution under constant-local Hamiltonians and any evolution times fails to form a 2-design or a PRU \cite{cui2025hamiltonian}. 
However, mechanisms to generate designs from Hamiltonian evolution have been explored. For example, \cite{hou2026statekdesignshamiltonianevolution} use randomizing initial states and evolution times to generate approximate state designs for GUE evolution, while \cite{nandy2026unitarykdesignsindependenthamiltonian} obtained designs from evolution under a fixed Hamiltonian interspersed with two Pauli kicks.
Another method to construct designs from Hamiltonian evolution is \textit{quenching}: switching between independently sampled static Hamiltonians from the same ensemble, a discrete analog of Brownian evolution.
\cite{Zhang_2020} studied entanglement dynamics following SYK quenches.
For the Gaussian Unitary Ensemble (GUE), \cite{Chen_2024_gue} and \cite{Zhou_2026} show that a single quench is sufficient to obtain a unitary design. \cite{tiutiakina2023framepotentialbrowniansyk} provide large-$N$ evidence that independent interacting $(q>2)$ Brownian Sachdev-Ye-Kitaev (SYK) evolutions of a maximally entangled seed approach the Haar frame potential relevant to approximate state-designs. 

In our setup, the Hamiltonians on both sides are sampled independently and held fixed throughout the evolution. The physical intuition behind this is related to the quenched constructions cited above. The purpose of quenching is to disrupt the spectral correlations that could otherwise be used to distinguish the evolution from Haar \cite{Chen_2024_gue, Zhou_2026}. In the tensor network picture, quenching contracts indices between the time evolution unitaries of different Hamiltonians. Since Bell pairs can also be used to contract indices in a tensor network, we ask what happens when block-local dynamics, consisting of a tensor-product of two different Hamiltonian evolutions, acts on an entangled initial state. As tensor-product evolution cannot form a negligible error approximate unitary $t$-design for $t\geq2$, we ask whether additive-error state designs can nevertheless be obtained this way. The Hamiltonian ensembles we investigate, namely GUE and SYK, are widely used models of chaotic dynamics in many-body and high-energy physics. 

For independently sampled GUE Hamiltonians acting on each half of a sufficiently entangled initial state (which need not consist of Bell pairs), we find that a global approximate state design is formed in constant time, for suitably chosen values of the evolution time. This holds for arbitrary initial states, as long as the second Renyi entropy of the Schmidt spectrum is $\omega(\log n)$. In the SYK case, by contrast, we identify limitations on the ability of block-local dynamics to produce global randomness in the final state. Adapting the conserved-Hamiltonian construction of \cite{cui2025hamiltonian}, we prove state-design no-go results for two independent constant-order Majorana and number-conserving complex SYK evolutions at all times (including different evolution times on each side) for a maximally entangled input state. These lower bounds consider state-moment trace norms, and provide a counterpoint to the frame-potential-based numerical evidence in \cite{Zhou_2026} concerning achievable design accuracy for constant-order SYK. Related energy-based state-design obstructions also appear in \cite{hou2026statekdesignshamiltonianevolution}. For complex SYK, previous works \cite{Benet_2001, Pluha__2002} establish its embedded-GUE covariance structure. We further obtain a state-design no-go result at growing interaction order: for $N$ complex modes per block at half-filling and interaction order $2p$, with $p<N/2$ and $p^2/(N\log N) \rightarrow \infty$, an occupation correlation survives with inverse-polynomial strength through every fixed polynomial window $|u_A|, |u_B| \leq N^C$ of normalized times $u_A, u_B$. The same observable gives a weaker no-go result in the double-scaling regime $p^2/N \rightarrow \lambda_c \in (0,\infty)$ for normalized times $|u_A|, |u_B| = o(N^{1/4})$. Beyond this initial time window, the state-design property remains an open question. In the regimes where our no-go theorems hold, they imply that fixed-time evolution under a single SYK Hamiltonian, or single-quenched evolution under two successive independent SYK Hamiltonians, cannot form a negligible-error approximate unitary design.

In \cref{sec:main results} we cover the necessary background and explain our main technical results, providing high level intuition for the proof ideas.
The physical implications of our results are discussed in \cref{sec:discussion}.
The proofs for results involving general unitary dynamics are given in \cref{sec:unitaries}, while those involving the GUE are given in \cref{sec:GUE} and SYK in \cref{sec:SYK}.

\section{Main results}\label{sec:main results}

\subsection{Preliminaries}

\subsubsection*{Notation and setup}
We consider $n = mb$ qubits partitioned into $m$ disjoint blocks indexed by $V = [m]$.
Each block contains $b$ qubits.
We write:
\[
\mathcal{H} = \otimes_{v \in V} \mathcal{H}_v \textrm{, \ \ \  \ \ \ } \mathcal{H}_v = \left( \mathbb{C}^2\right)^{\otimes b} \textrm{, \ \ \  \ \ \ } D = 2^b
\]
A unitary is block local if it has the form:
\[
U = \otimes_{v \in V} U_v
\]
A block respecting partition of the $n$ qubits is given by $\mathcal{H} = \mathcal{H}_S \otimes \mathcal{H}_{V \setminus S}$ for $S$ a non-empty proper subset of $V$, and $\mathcal{H}_S = \otimes_{v \in S}\mathcal{H}_v$.
We denote the set of unitaries on a Hilbert space $\mathcal{H}$ by $U(\mathcal{H}).$

\begin{definition}[Locally randomised seed ensemble]\label{defn: locally randomised seed ensemble} Let $\ket{\Omega} \in \mathcal{H}$ be a seed state, and let $\nu$ be a distribution on $U(\mathcal{H}_v)$. The locally randomised seed ensemble $\mathcal{E}_\nu(\Omega)$ is obtained by independently sampling $U_v \sim \nu$ for all $v \in V$ and preparing:
\[
\ket{\Omega_U} = \otimes_{v \in V} U_v \ket{\Omega}
\]    
\end{definition}

\subsubsection{Approximate randomness in quantum information theory}

There are two notions of approximate randomness that commonly appear in quantum information.
The first is an information theoretic notion, referred to as $t$-designs.
A $\epsilon$-approximate state (unitary) $t$-design is an ensemble of states (unitaries) whose first $t$-moments are $\epsilon$-close to those of the Haar measure (see e.g. \cite{low2010pseudorandomnesslearningquantumcomputation} for a review).
More precisely:

\begin{definition}
    [$\epsilon$-approximate state $t$-designs]\label{def:spprox_state_designs}
    An ensemble of states $\mathcal{E}$ is an $\epsilon$-approximate state $t$-design if:
    \[
    \Vert M_{\mathcal{E}}^{(t)} - M_H^{(t)} \Vert_1 \leq \epsilon
    \]
    where $\Vert \cdot \Vert_1$ is the trace norm, $H$ denotes the Haar measure on quantum states and $M_{\mathcal{X}}^{(t)} = \mathbb{E}_{\ket{\psi} \sim \mathcal{X}}\left[ \ketbra{\psi}^{\otimes t}\right]$ is the $t$-copy moment of a state drawn from the distribution $\mathcal{X}$
\end{definition}

\begin{definition}
    [$\epsilon$-approximate unitary $t$-designs]
    An ensemble of unitaries $\mathcal{U}$ is an additive error $\epsilon$-approximate unitary $t$-design if:
    \[
    \Vert \mathcal{N}_{t,\mathcal{U}} - \mathcal{N}_{t,H} \Vert_{\diamond} \leq \epsilon
    \]
    where $\Vert \cdot \Vert_{\diamond}$ is the diamond norm, $H$ denotes the unitary Haar measure and $\mathcal{N}_{t,\mathcal{X}}(\rho) = \mathbb{E}_{U \sim \mathcal{X}}\left[U^{\otimes t}\rho (U^\dagger)^\otimes t \right]$.
\end{definition}

The second notion is computational.
A pseudorandom state (unitary) ensemble cannot be distinguished from the Haar ensemble by any computationally bounded observer.
In the following two definitions let $\mathcal{H}$ be a Hilbert space and $\mathcal{K}$ be a key space, both of which depend on a security parameter $q$. 

\begin{definition}[Pseudorandom quantum states (PRS) \cite{ji2018pseudorandom}]
    A keyed family of quantum states $\{\ket{\psi_k} \in \mathcal{H}\}_{k \in \mathcal{K}}$ is pseudorandom if the following two conditions hold:
    \begin{enumerate}
        \item \textbf{(Efficient generation).} There is a $\poly(q)$-time quantum algorithm that generates state $\ket{\phi_k}$ on input $k$.
        \item \textbf{(Pseudorandomness).} Any polynomially many copies of $\ket{\psi_k}$ with the same random key $k \in \mathcal{K}$ is computationally indistinguishable from the same number of copies of a Haar random state, i.e. any $\poly(q)$-time quantum algorithm given as input $\poly(q)$ many copies of $\ket{\psi_k}$ has distinguishing advantage at most $\negl(q)$.
    \end{enumerate}
\end{definition}

\begin{definition}[Pseudorandom unitaries \cite{ji2018pseudorandom}]\label{def:gen:prior-pru}
    A family of unitary operators $\{U_k \in U(\mathcal{H})\}_{k \in\mathcal{K}}$ is pseudorandom if two conditions holds:
    \begin{enumerate}
        \item \textbf{(Efficient computation).} There is an efficient quantum algorithm $Q$ such that for all $k$ and any $\ket{\psi} \in {H}$, $Q(k,\ket{\psi}) = U_k\ket{\psi}$
        \item \textbf{(Pseudorandomness).} $U_k$ with a random key $k$ is computationally indistinguishable from a Haar random unitary operator, i.e. any $\poly(q)$=time quantum algorithm that makes at most $\poly(q)$-queries to an oracle for $U_k$ has at most $\negl(q)$ distnguishing advantage.
    \end{enumerate}
\end{definition}

\subsubsection{Nonlocal magic}

Nonlocal magic is the non-stabilizerness in a quantum state that cannot be removed by any local change of basis, i.e. for any magic measure $\mathcal{M}$ the non-local magic of a quantum state is given by \cite{cao2025backreaction}:
\[
\mathcal{M}^{NL}(\psi;A:B) = \min_{U_A,U_B}\mathcal{M}\left(U_A \otimes U_B \ket{\psi} \right)
\]
From this definition it is not clear that it is possible, given any description of a quantum state, to compute its nonlocal magic.
The definition involves an optimisation over two unitary groups, and magic measures themselves are nontrivial functions of quantum states.

However, a recent paper demonstrated that the nonlocal min-relative entropy of nonstabilizerness (NMRE) of a quantum state has a closed form solution. 
The min-relative entropy of a quantum state $D_{\min}(\ket{\psi}) = -\log F_{stab}(\ket{\psi})$ where the stabilizer fidelity $F_{stab}(\ket{\psi}) = \max_{C \in \text{Clifford}_N} \lvert\braket{0^N| C | \psi}\rvert^2$ measures the maximum fidelity of $\ket{\psi}$ with a single stabilizer state.
Using quantification of stabilizer entanglement, \cite{sierant2026exactquantificationnonlocalmagic,viscardi2026nonlocal} demonstrates that the NMRE of a multi-qubit state across any (possibly unequal) bipartition can be computed directly from the entanglement spectrum:
\begin{fact}[\cite{sierant2026exactquantificationnonlocalmagic,viscardi2026nonlocal}]\label{fact:gen:prior-nmre}
    For an $n$-qubit quantum state $\ket{\Psi}$ consider a bipartition into disjoint sets $A \cup B$, and let $\nu = \min\{n_A,n_B\}$, $d = 2^\nu$.
Writing $\ket{\Psi} = \sum_{x=0}^{d-1}\mu_x \ket{a_x}\ket{b_x}$ with $\mu_0 \geq \mu_1 \geq \ldots \geq \mu_{d-1}$, the NMRE is given by:
\[
D_{\min}^{NL}(\Psi;A:B) = -\log \left[ \max_{0\leq k \leq \nu} \frac{1}{2^k} \left( \sum_{x=0}^{2^k-1} \mu_x \right)^2\right]
\]
\end{fact}

\noindent In analogy with the notion of pseudoentanglement \cite{aaronson2023quantumpseudoentanglement}  and pseudo-magic \cite{gu2024pseudomagic}, we define pseudo-nonlocal magic:
\begin{definition}[Pseudo-nonlocal magic]\label{defn:pseudo nlm}
    A pair of state ensembles $\ket{\psi_k}$ and $\ket{\phi_k}$ exhibit pseudo-nonlocal magic across a partition $S:S^c$ with a gap of $\Delta(D_{\min}^{NL};S:S^c)$ if:
    \begin{enumerate}
        \item Given $k$  $\ket{\psi_k}$  ($\ket{\phi_k}$) is efficiently preparable by a uniform, $\poly(n)$-size quantum circuit
        \item The NMRE of $\ket{\psi_k}$ across the cut $S:S^c$ is at least $f(n)$ and the NMRE of $\ket{\phi_k}$ across the same cut is at most $g(n)$ where $f(n) - g(n) \geq \Delta(D_{\min}^{NL};S:S^c)$
        \item No $\poly(n)$-time quantum algorithm can distinguish between polynomially many copies of $\ket{\psi_k}$ and polynomially many copies of $\ket{\phi_k}$ with distinguishing advantage more than $\negl(n)$
    \end{enumerate}
\end{definition}

\subsubsection{The Gaussian Unitary Ensemble}
For the Hamiltonian results we specialize  to two blocks, $A$ and $B$. In the qubit setting, $n = 2b$ and each block has dimension $d = 2^b$. We use $t$ exclusively for the number of copies and $\theta_A, \theta_B \in \mathbb{R}$ for evolution times, with $\hbar=1$. The Haar reference is the ensemble of pure states on the full system, comprising the tensor product of these two Hilbert spaces. 
\begin{definition}[Bipartite static Hamiltonian ensemble]\label{def:static_ham_ensemble}
    Let $\nu$ be a distribution on Hermitian operators on $\mathbb{C}^d$, and let $\ket{\Omega} \in \mathbb{C}^d \otimes \mathbb{C}^d$ be a fixed normalized seed, independent of the Hamiltonians. Draw $H_A$, $H_B$ independently from $\nu$ and set
    \[
    \begin{split}
        \ket{\psi_{H_a,H_B}} &= \left( e^{-i\theta_AH_A} \otimes e^{-i\theta_BH_B}\right)\ket{\Omega},\\
        M^{(t)}_{\nu,\Omega}(\theta_A,\theta_B) &= \mathbb{E}_{H_A,H_B}\left[(\ket{\psi_{H_A,H_B}}\bra{\psi_{H_A,H_B}})^{\otimes t}\right],\\
        \epsilon_{t,\nu, \Omega}(\theta_A,\theta_B) &= \norm{M^{(t)}_{\nu,\Omega}(\theta_A,\theta_B)-M^{(t)}_{H, d^2}}_1.
    \end{split}
    \]
\end{definition}
We use the following convention for the GUE:
\begin{definition}[Gaussian Unitary Ensemble (GUE)]
    The Gaussian Unitary Ensemble with dimension $N$ is a family of complex Hermitian random matrices specified by
    \[
    \mathbf{G}_{ij} = \frac{g_{ij}+ig'_{ij}}{\sqrt{2N}} \quad if \; j>i, \qquad \mathbf{G}_{ii}= \frac{g_{ii}}{\sqrt{N}},
    \]
    where $g_{ii}$, $g_{ij}$, $g'_{ij}$ are independent standard (real) Gaussians.
\end{definition}

\subsubsection{SYK Hamiltonian}
The SYK results use the static ensemble in \cref{def:static_ham_ensemble}, with both local Hamiltonians drawn from the same model and with maximally entangled input state
\[
    \ket{\Phi_d} = \frac{1}{\sqrt{d}}\sum_{a=1}^d\ket{a}_A\ket{a}_B.
\]
Each block is the specified charge or parity sector and $d$ denotes its dimension, so the state is maximally entangled between the sectors using occupation-number bases, with the same Jordan-Wigner convention. Write $\epsilon_t^{Maj}$ or $\epsilon_t^{cSYK}$ for the trace distance expression with this seed and the corresponding sector Haar reference. 
\begin{definition}[Majorana SYK]
    Let $L$ be an even number of Majorana modes in each block, with Hermitian operators $\chi_1, \cdots, \chi_L$ satisfying $\{\chi_i, \chi_j\} = 2\delta_{ij}I$. For even $q \geq 2$, define
    \[
    H = \sum_{S \subseteq L, |S| = q}J_S\Gamma_S, \qquad \Gamma_S=  i^{q(q-1)/2}\prod_{j \in S}^{\nearrow}\chi_j,  \quad J_S \overset{\mathrm{iid}}{\sim} \mathcal{N}(0,\sigma^2)
    \]
    where $\sigma > 0$ and the product is ordered by increasing index. Restrict both blocks to the same fermion-parity sector, of dimension $d = 2^{L/2-1}$, and assume $L>2q$. 
\end{definition}

\begin{definition}[Complex SYK with GUE couplings]\label{def:cSYK}
    Let $N$ be even, with $N$ complex fermion modes in each block, satisfying $\{c_i, c_j^{\dagger}\} = \delta_{ij}I$ and $\{c_i,c_j\} = 0$. Restrict to the half-filled sector
    \[
    \mathcal{H}_Q = \bigwedge^Q \mathbb{C}^N, \qquad Q = N/2, \qquad d = \binom{N}{Q}.
    \]
    For $1 \leq p \leq Q$ and $I = \{i_1 < \cdots < i_p\}$ set $C_I = c_{i_p}\cdots c_{i_1}$, and define
    \[
    H_0 = \sum_{|I|=|J|=p}J_{IJ}C_I^{\dagger}C_J, \qquad H= H_0-\tau(H_0)I, \qquad \tau(X) = d^{-1}\Tr_{\mathcal{H}_Q}X. 
    \]
    The coefficient matrix $J = J^{\dagger}$ is a mean-zero Gaussian Hermitian matrix of size $K = \binom{N}{p}$, with covariance 
    \[
    \mathbb{E}[J_{IJ}J_{KL}] = v_J^2 \delta_{IL}\delta_{JK}, \qquad v_J \geq 0.
    \]
\end{definition}
This is the fermionic embedded GUE, denoted EGUE$(p)$ in the random matrix literature \cite{Benet_2001, Pluha__2002}. Subtracting $\tau(H_0)I$ changes only a global phase, so $H$ and $H_0$ give the same output-state moments. For $p=Q$, the operators $C^{\dagger}_IC_J$ are matrix units on $\mathcal{H}_Q$, so $H_0$ is a full $d-$dimensional GUE matrix up to its variance scale. For $p <Q$, GUE randomness is present in the coefficient matrix and is embedded into the larger many-body space. Using the variance identity from \cite{Benet_2001}, we define normalized time for the evolution as follows.
\begin{definition}[Normalized time for complex SYK]
    Define
    \[
    s_0^2 = \mathbb{E}\tau(H_0^2)=v_J^2\binom{Q}{p}\binom{Q+p}{p},\quad \hat{H_0} = H_0/s_0, \quad u = s_0\theta,
    \]
    and
    \[
    r=\frac{Q-p}{Q+p}, \quad \hat{\epsilon}_t^{cSYK}(u_A,u_B) = \epsilon_t^{cSYK}(u_A/s_0,u_B/s_0) 
    \]
    where $v_J^2 > 0$.
\end{definition}

\subsection{A general criterion for block-local pseudorandomness}

Our first main result is a general criterion for global pseudrandom states to emerge from an arbitrary multipartite seed state undergoing block-local pseudorandom dynamics. 
Our proof uses the same basic permutation-moment strategy as Cheng, Feng and Ippoliti \cite[Eqs (3)-(7)]{cheng2025tensor}.
We first separate out configurations where the same permutation is applied to each block from configurations where different permutations are applied to different blocks.
This allows us to exploit the common permutation symmetry so that we can factor out the contribution from uniform permutations (which correspond to the global symmetric configurations appearing in the Haar moment), and bound the contributions from the remaining configurations. 
Here we isolate the dependence on an arbitrary multipartite seed $\ket{\Omega}$ on $n = mb$ qubits in its partition function:
\begin{definition}[Partition function]\label{defn:partition function}
    Let $P_{\pi_v}^{(v)}$ act on $\mathcal{H}_v^{\otimes t}$ by applying the permutation $\pi_v \in S_t$ to the $t$-copies of $\mathcal{H}_v$, and let $\ket{\underline \Omega_t} = \ket{\Omega}^{\otimes t}$ Write:
    \[
    Z_{\Omega,t} = \frac{1}{t!}\sum_{\pi_1,\ldots,\pi_m \in S_t} \lvert \braket{\underline \Omega_t|\left(\otimes_{v=1}^m P_{\pi_v}^{(v)} \right) | \underline \Omega_t} \rvert
    \]
\end{definition}
\noindent Note that there are $t!$ terms in the sum where the $\pi_v$ are all equal to each other.
The normalised contribution of these terms is 1, so:
\begin{equation}
    \epsilon_{\Omega,t} = Z_{\Omega,t}-1
\end{equation}
is the total absolute weight of the non-uniform permutations, after accounting for the common permutation symmetry. 

\begin{theorem}[General seed state criteria] \label{cor:PRs} 
Let $\{\ket{\Omega_n}\}$ be an efficiently preparable family of seed states on $n=mb$ qubits. 
    Assuming the existence of quantum secure one-way functions, there exists a family of $b$-qubit PRUs, with security parameter $n$, such that the locally randomised seed ensemble $\mathcal{E}_{PRU}(\Omega)$ is a PRS with security parameter $n$ if $\epsilon_{\Omega,t} = \negl(n)$ for all $t = \poly(n)$.
\end{theorem}

\noindent The proof of \cref{cor:PRs} is given in \cref{sec:general criteria proofs}.
An immediate corollary is that any qualifying seed state can be modified by tensoring on auxilliary states without changing the PRS property:

\begin{corollary}\label{lem:PRS tree}
Let $\ket{\Omega}$ and $\ket{\mu}$ be normalized pure states shared among the same parties, with each party's registers grouped into one block. Then:
\[
Z_{\Omega \otimes \mu,t}\leq Z_{\Omega,t}
\]
Consequently, tensoring with an efficiently preparable auxiliary seed preserves the sufficient condition of \cref{cor:PRs}, provided the total system size increases by at most a polynomial factor.
\end{corollary}

\subsubsection{Pseudorandom states from entanglement networks}

We can specialise \cref{cor:PRs} to the case where the seed state is a network of Bell pairs shared between distinct parties.
Doing so we obtain necessary and sufficient conditions for a publicly known entanglement network to result in a PRS after the action of independent PRUs.
Our result improves on the single-spanning tree bound of \cite[Sec. S3.C2]{cheng2025tensor} by combining multiple edge-disjoint spanning trees, using Holder's inequality.

\medskip

\noindent\textbf{Entanglement networks}
We represent shared pairwise entanglement by a graph $G = (V,E)$. Each edge $(u,v) \in E$ uses one qubit in block $u$ and one qubit in block $v$. Therefore a network fits within the available registers if $\deg(G) \leq b$. We write $\kappa(G)$ for the maximum number of edge-disjoint spanning trees in $G$. Parallel edges are allowed.

\begin{definition}[Bell pair network seed]\label{defn:bell pair network}
For an entanglement network $G = (V,E)$ with $\deg(G) \leq b$ define:
\[
\ket{\Phi_G} = \otimes_{(u,v) \in E} \ket{\Phi^+}_{uv}\otimes \ket{0}_{rest}
\]
where $\ket{\Phi^+} = \frac{\ket{00} + \ket{11}}{\sqrt{2}}$
\end{definition}

\begin{theorem}[Pseudorandom states from Bell-pair networks]\label{thm:PRS tree} Let $G$ be an entanglement network with $\deg(G)\leq b$. Assuming the existence of quantum secure one-way functions, $\mathcal{E}_{PRU}(\Phi_G)$ is a pseudorandom state ensemble whenever $b = \omega(\log n)$ and $\kappa(G) = \omega(\log n)$. 

\end{theorem}

\noindent The proof of \cref{thm:PRS tree} is contained in \cref{section:bell pair network proofs}. At a high level, each Bell edge penalizes disagreement between the permutations at its endpoints. Edge-disjoint spanning trees provide enough independent connectivity to suppress the total weight of disagreements, while the relative permutations on a rooted tree can be summed independently.

The graph parameters obtained are optimal assuming the entanglement graph is publicly known (see \cref{thm:optimality}).
From \cref{thm:PRS tree} we can straightforwardly obtain a PRS construction where each party shares a single Bell pair with $\omega(\log n)$ other parties:

\begin{corollary}\label{thm:bell PRS}
For every sufficiently large number of parties $m$ let $\kappa = \omega(\log m)$ such that $\kappa \leq \lfloor\frac{m-1}{2}\rfloor$, $b = 2\kappa$ and $n=mb$. There exist entanglement graphs where each party shares a single Bell pair with exactly $b$ other parties such that the parties can construct an $n$-qubit PRS by acting locally.
\end{corollary}

\noindent The entanglement graphs for \cref{thm:bell PRS} can be obtained by taking the union of $\kappa$ edge disjoint Hamiltonian cycles of the complete graph on $m$ vertices.

\subsection{Pseudo-nonlocal magic across all block-respecting partitions}

Locally randomised seed states have the same nonlocal magic across all block respecting cuts as the initial seed state.
They therefore provide a natural method to construct examples of pseudo-nonlocal magic across multiple cuts.\footnote{While pseudo-nonlocal magic is not discussed in \cite{lee2026gluing}, their multipartite results on quantum Markov chains do provide a method to construct pseudo-nonlocal magic. However, the constructions we provide here are more flexible, and do not require a quantum-Markov-chain structure, allowing a broader choice of seeds.}
We achieve this via two methods.
In the first method \cref{lem:PRS tree} is used, and an auxilliary entangled seed state with high nonlocal magic across all block respecting cuts is used.
The resulting state ensemble is pseudorandom, and therefore computationally indistinguishable from $\mathcal{E}(\Phi_G)$ for any entanglement network $G$ satisfying the conditions of \cref{thm:PRS tree}, which has zero nonlocal magic across all block respecting cuts.
The particular auxilliary seed state we use is given by the van-Dam Hayden catalyst state \cite{vandam2003universal}:

\begin{definition}[van-Dam Hayden seed state]\label{defn:gamma seed state}
For an entanglement network $G = (V,E)$ with $\deg(G) + \lceil \log L \rceil \leq b$ define:
\[
\ket{\Phi^{\Gamma}_G} = \otimes_{(u,v) \in E} \ket{\Phi^+}_{uv} \otimes \ket{\Gamma'}_{rest}
\]
where $\ket{\Gamma'}$ is an inverse exponential precision preparation of $\ket{\Gamma} = \sum_{j=1}^L \sqrt{\lambda_j}\otimes_{v \in V} \ket{j}_v$ and $\lambda_j = (jH_L)^{-1}$ for $H_L = \sum_{i=1}^L i^{-1}$.
\end{definition}

\begin{theorem}\label{thm:pseudo nlm from additional seed}
  Assuming the existence of quantum secure one-way functions, the locally randomised seed ensembles $\mathcal{E}(\Phi_G)$ and $\mathcal{E}(\Phi_{G'}^{\Gamma})$ form a pseudo-nonlocal magic ensemble across all block respecting partitions as long as $b,\kappa(G),\kappa(G') = \omega(\log n)$. The nonlocal magic gap scales as $\Delta\left(D_{\min}^{NL}\right) = \log \ln L -2 + o(1)$ where $L = L(n) \rightarrow \infty$
\end{theorem}

In the second method we construct the high nonlocal magic ensemble by replacing the Bell pair network by a network of non-maximally entangled bipartite states.
This version does not require preshared multipartite entanglement:

\begin{definition}[$p$-network seed state]\label{defn:p seed state}
For an entanglement network $G = (V,E)$ with $\deg(G) \leq b$ define:
\[
\ket{\Psi_{G}(p)} = \otimes_{(u,v) \in E} \ket{\psi(p)}_{uv} \otimes \ket{0}_{rest}
\]
where $\ket{\psi(p)} = \sqrt{p}\ket{00} + \sqrt{1-p}\ket{11}$ for $p \in (\frac{1}{2},1)$.\end{definition}

\begin{theorem}\label{thm:pseudo nlm from non bell pairs}
    Assuming the existence of quantum secure one-way functions, the locally randomised seed ensembles $\mathcal{E}(\Phi_{G'})$ and $\mathcal{E}(\Psi_{G}(p))$ for a fixed (independent of $n$) choice of $p$, form a pseudo-nonlocal magic ensemble across all block respecting partitions as long as $b,\kappa(G),\kappa(G') = \omega(\log n)$. The nonlocal magic gap scales as $\Delta\left(D_{\min}^{NL};S:S^c\right) = \frac{1}{2}\log\lvert \partial_{G}(S)\rvert + O(1) \geq \frac{1}{2}\log\kappa(G) - C_p$, where the additive constant depends on the choice of $p$, but not on $n$.
\end{theorem}

\subsection{State designs under block-local Hamiltonian evolution}
We specialize the local randomization of the preceding sections to a single time-independent Hamiltonian evolution in each of two blocks. Results in this section concern the state-design notion of \cref{def:spprox_state_designs}. Throughout this section, an error is negligible in $N$ if it is smaller than every inverse power of that parameter for sufficiently large $N$.
\paragraph{GUE.} We show that for evolution under independently sampled GUE Hamiltonians on each subsystem, the seed entanglement allows the system to form a global polynomial state design in constant time.
\begin{theorem}\label{thm:gue_summary}
    Consider a $n$-qubit bipartite system, divided into two equal subsystems $A$ and $B$ of dimension $d = 2^{n/2}$ each. Let $\lambda$ denote the Schmidt spectrum of the initial state, and let $P(\lambda)$ be the purity of each subsystem. Choose a fixed time $\theta_r$, such that $2\theta_r$ is a root of the first Bessel function of the first kind, and $\theta_r > (72)^{1/3}$. Suppose $4t\sqrt{P_2(\lambda)} \leq 1$. Then, there are constants $C_{\theta_r}>0$ and $\tilde{C}_{\theta_r}>0$ independent of $d$ and $t$ such that the following holds: for $d \geq \tilde{C}_{\theta_r}(t+1)^4$, a tensor product of two independent GUE$_d$ evolutions $e^{-i\theta_r G_A}\otimes e^{-i\theta_r G_B}$ for time $\theta_r$ gives a distribution of final states whose additive 1-norm design error is 
    \[
    \epsilon_{t,\lambda}^{GUE}(\theta_r,\theta_r) \leq C_{\theta_r}\biggl[tP_2(\lambda) + (t+1)^{10}\sqrt{\frac{\log d}{d}}\biggr].
    \]
    Consequently, for every polynomially bounded $t(n) \geq 2$,
    \[\epsilon_{t(n),\lambda(n)}^{GUE}(\theta_r,\theta_r) = 2^{-\omega(\log n)}
    \]
    for every Schmidt spectrum satisfying 
    \[
    H_2(\lambda) = -\log P_2(\lambda) =\omega(\log n).
    \]
\end{theorem}

This is \cref{thm:gue_main} of \cref{sec:GUE}. The proof strategy is to bound the frame potential, a $2$-norm based measure of the randomness of an ensemble, and use this to bound the $1$-norm additive error. This involves standard techniques such as Weingarten calculus, as well as properties of the GUE derived using recently developed finite-dimensional random matrix theory techniques from the quantum information literature.

\paragraph{Constant-order SYK.} For maximally entangled input, constant-order SYK gives a no-go state-design result for all evolution time, allowing for different evolution time in each block. We use $[x]_+ = \max \{x,0\}$ in the bounds below.
\begin{theorem}[Constant-order SYK at arbitrary times.]
    Start with maximally entangled seed $\ket{\Phi_d}$ and two independent Hamiltonians from the same ensemble. For every $\theta_A, \theta_B \in \mathbb{R}$ and every $t \geq 2$:
    \begin{enumerate}
        \item For Majorana SYK of even order $q \geq 2$ with $L > 2q$, 
        \[
        \epsilon_t^{Maj}(\theta_A,\theta_B) \geq \frac{1}{2}\left[\binom{L}{q}^{-3}-\frac{1}{2^{L-2}+1}\right]_+.
        \]
        For fixed $q$ and sufficiently large $L$, the RHS is at least $(q!)^3/(4L^{3q})$.
        \item For the complex SYK in \cref{def:cSYK},
        \[
        \epsilon_t^{cSYK}(\theta_A,\theta_B) \geq \frac{1}{2}\left[\left(\binom{N}{p}^2-1\right)^{-3} - \frac{1}{\binom{N}{Q}^2+1}\right]_+.
        \]
        For fixed $p$ and $Q=N/2$, this gives $\Omega_p(N^{-6p})$ as $N \rightarrow \infty$.
    \end{enumerate}
\end{theorem}
These are \cref{thm:fix_deg_maj_SYK} and \cref{thm:fix_deg_cmp_SYK} of \cref{subsec:fixed_deg}. These no-go results exclude negligible-error state $t-$designs for every $t \geq 2$, uniformly over the evolution times. The proof adapts the conserved Hamiltonian direction argument of \cite{cui2025hamiltonian} to two independent Hamiltonians acting on a fixed maximally entangled input. 

\paragraph{Growing-order SYK.} As $p$ grows, the interaction space becomes large enough that the constant-order lower bounds become smaller than inverse polynomial. We identify non-negligible memory of a single-mode occupation observable to prove a no-go state-design result. 
\begin{theorem}
    Consider the half-filled complex ensemble of \cref{def:cSYK}, with maximally entangled seed $\ket{\Phi_d}$. Let $p = p(N)$ be an integer sequence such that 
    \begin{equation}
        1 \leq p \leq N/2-1, \qquad \frac{p^2}{N\log N} \rightarrow \infty
    \end{equation}
    as $N \rightarrow \infty$ through even integers. There is an absolute constant $c > 0$ such that, for every fixed $C>0$, there exists a sufficiently large $N_0$, dependent on $C$ and the sequence $p(N)$, such that for all even $N \geq N_0$, for every pair of normalized times satisfying $|u_A|,|u_B| \leq N^C$ and every integer copy number $t \geq 1$, 
    \begin{equation}
        \hat{\epsilon}^{cSYK}_t(u_A, u_B) \geq c\left(\frac{Q-p}{Q+p}\right)^2(1+|u_A|)^{-3}(1+|u_B|)^{-3}. 
    \end{equation}
    In particular, for a constant $c_C > 0$, 
    \begin{equation}
        \inf_{\max\{|u_A|,|u_B|\} \leq N^C} \hat{\epsilon}_t^{cSYK}(u_A,u_B) \geq c_CN^{-(6C+2)}, \qquad t \geq 1.
    \end{equation}
\end{theorem}
This is \cref{thm:growing_deg_SYK_nogo} of \cref{subsec:growing_deg}. The observable identified here is $B \otimes B^T$ where $B = 2c_1^{\dagger}c_1-I$ on $\mathcal{H}_Q$. The theorem uses a polynomial constraint on normalized time $u$, so the corresponding physical window is $|\theta_A|,|\theta_B| \leq N^C/s_0$. This theorem addresses the growing-$p$ regime where $p = \omega(\sqrt{N\log N})$ and $p < Q$, which includes orders approaching $Q$ but excludes $p=Q$ and the conventional double-scaling regime. 

A separate lower-bound in \cref{lem:SYK_growing_order_general} applies to the same half-filled complex-SYK setup for all $1 \leq p \leq Q$ such that 
\begin{equation}
    \hat{\epsilon}_t^{cSYK}(u_A,u_B) \geq [1-a_{N,p}u_A^2]_+[1-a_{N,p}u_B^2]_+, \quad t \geq 1,
\end{equation} 
where $a_{N,p}=1-r=4p/(N+2p)$. The trace distance is therefore at least $(1-\eta^2)^2$ on $|u_A|, |u_B| \leq \eta a^{-1/2}_{N,p}$ for every fixed $0 < \eta <1$. For $p^2/N \rightarrow \lambda_c \in (0,\infty)$ as $N \rightarrow \infty$, $a^{-1/2}_{N,p} \sim N^{1/4}/(2\lambda_c^{1/4})$. This extends the state-design no-go result to the double scaling regime within the initial time window $|u_A|, |u_B| \leq T_N = o(N^{1/4})$. 

\paragraph{Remark: No-go for negligible-error unitary design formation from static and single-quenched SYK Hamiltonian evolution for fixed time.} In the regimes where our theorems apply, it follows that neither of the following unitary ensembles can form a negligible-error unitary design within a given parity or charge sector: (1) time evolution under a single randomly sampled SYK Hamiltonian for a fixed time; (2) time evolution under single-quenched SYK evolution, with fixed-time evolution under independent Hamiltonians before and after the quench. These fixed times could be constant or growing with system size, depending on the regime under consideration (see theorems above). For (1), the argument is as follows. In our bipartite SYK setup, when both subsystems are evolved for the same time, the time-evolution unitaries on either side of the cut are drawn from the same ensemble, i.e. fixed-time evolution under a single randomly sampled SYK Hamiltonian. By the bipartite version of the constructions in \cite{lee2026gluing} and \cite{cheng2025tensor}, we know that replacing our SYK time-evolution unitaries with independent samples from a negligible error unitary $t$-design would result in the final state ensemble forming a negligible-error state $t$-design. By our no-go results above on state design formation, the unitary ensemble from which the time-evolution unitaries are sampled, i.e. static SYK evolution, cannot be a negligible-error unitary design. For (2), the argument is similar, using the fact that the ensemble of Choi states of a negligible-error unitary design is a negligible-error state design. Since $(U_A \otimes U_B) \ket{\Phi}$ is the Choi state of $W = U_AU_B^T$, and $U_A U_B^T$ is distributed identically to $U_A U_B$ by transpose invariance, the above argument also yields a unitary-design obstruction for single-quenched SYK evolution with independent Hamiltonians for possibly different evolution times before and after the quench. Thus, in the relevant regimes, both static and single-quenched evolution fail to form a negligible-error unitary $t$-design for any $t \geq 2$ when evolution times are fixed. 

\section{Discussion}\label{sec:discussion}

\subsection{Multipartite extensions and open questions}

An open question from our results is whether it is possible to construct pseudorandom states with zero nonlocal magic across every partition of the qubits (not just partitions that respect a particular decomposition).
Our results do not rule out this possibility, however they do restrict the possible proof approaches.

\Cref{thm:optimality} rules out a construction of PRS from a Bell-pair-network seed state acted on by one-qubit unitaries, but leaves open the possibility that a multipartite entangled stabilizer seed state acted on by one qubit unitaries may form a PRS.
A natural candidate is a locally rotated random stabilizer state. 
In \cite{Zhang_2026} such ensembles are considered, and are shown to form approximate state $t$-designs for $t$ below $O(\sqrt{n})$.
In \cref{prop:distinguisher} (\cref{sec:distinguisher}) we demonstrate that this information theoretic indistinguishability from Haar cannot persist for all $t=\poly(n)$.
We provide an $n$-copy measurement that distinguishes every locally rotated stabilizer states from Haar random states.
The measurement is a support-projector measurement, following the approach in \cite{ananth2023pseudorandomfunctionlikequantumstate}.
It accepts all locally rotated stabilizer states with probability one, and has Haar acceptance probability $2^{-\Omega(n^2)}$.
We do not know of any efficient implementation of the distinguishing measurement we propose, so this is an information theoretic obstruction, and does not rule out that such ensembles could be pseudorandom.
We leave as an open question whether this support measurement, or another measurement detecting the same structure, could be implemented efficiently.

This highlights a distinction between our results for pseudo-nonlocal magic and those for pseudoentanglement.
In the case of pseudoentanglement it is provably impossible to computationally hide a gap of zero vs $\omega(\log n)$ entanglement.
However, there are constructions which hide the maximum possible gap ($\omega(\log n)$ vs $n$) across all large enough bipartitions of the qubits \cite{aaronson2023quantumpseudoentanglement}.
In contrast, our constructions show that it is possible to computationally conceal whether a state ensemble has zero or growing nonlocal magic, but whether it is possible to do this across general partitions, and not just those that respect blocks of size $\omega(\log n)$ remains open. 

\subsection{Connections to holography}

\subsubsection{Pseudoentanglement with and without nonlocal magic}

It is generally expected that, outside of Python's lunch geometries, the AdS/CFT dictionary should be efficiently implementable \cite{brown2019pythonslunchgeometricobstructions}.
This would imply that bulk geometries without a Python's lunch should not be dual to boundary states which are pseudoentangled.\footnote{For pseudoentangled ensembles, the relevant Python’s Lunch can occur in the bulk dual of the ensemble-averaged state, rather than in every individual member \cite{Engelhardt2026}.}
While there are strong arguments for this conclusion from the bulk \cite{Engelhardt_2021,Engelhardt2026}, there is currently no known property of boundary states that explains why they cannot exhibit pseudoentanglement. 
Nonlocal magic is a natural candidate.
It captures structure beyond the amount of entanglement, has been related to gravitational backreaction \cite{cao2025backreaction}, and is closely tied to total magic (which is a necessary ingredient for pseudoentanglement \cite{fattal2004entanglementstabilizerformalism,Grewal_2026}).
One might therefore ask whether there are regimes of nonlocal magic that remove the obstruction to learning entanglement. 

Our results suggest that an explanation based solely on the amount of NMRE is unlikely: pseudoentanglement remains possible while the NMRE is chosen through an arbitrary efficiently preparable auxiliary seed, subject to the available dimensions and entropy.
We show that pseudoentanglement is consistent with tunable nonlocal magic across all block respecting cuts, subject to the available dimensions and entropy. 
Let two Bell-network seeds have different cut entropies and satisfy our pseudorandomnesss criterion from \cref{cor:PRs}.
Tensoring the same efficiently preparable auxilliary state onto both seeds preserves the pseudorandomness and adds the same entropy across each block-respecting cut.
Their entanglement gap is therefore unchanged.
Invariance of NMRE under tensoring with Bell pairs implies that both ensembles inherit the auxiliary state's nonlocal magic.
These identities hold simultaenously across all block-respecting cuts, and the resulting NMRE value can be tuned while retaining large entanglement gaps.

\subsubsection{Holographic pseudo-nonlocal magic}
Recent work relates nonlocal magic and entanglement-spectrum nonflatness to gravitational backreaction in holography.
A particularly direct spectral quantity is the capacity of entanglement $C_E = \textrm{Var}_{\rho_A}(-\ln \rho_A)$, which controls the derivative of the refined Renyi entropy at replica index one.
Under the semiclassical cosmic-brane prescription, this derivative determines the corresponding variation of the brane area \cite{cao2025backreaction,de_Boer_2019,Dong_2016}.

Our network constructions exhibit computationally hidden differences in precisely this spectral quantity.
Across a cut with $q$ crossing edges, the Bell-network ensemble has $C_E = 0$, whereas the nonmaximally entangled pair ensemble has $C_E = qp(1-p)\left[\ln\left(\frac{ p}{1-p}\right)\right]^2$.
These values are preserved by the local randomization which makes the ensembles computationally indistinguishable. 
Therefore, efficient tests on copies cannot, in general, certify the spectral structure associated with a nontrivial replica-area response.
This conclusion concerns all block-respecting cuts simultaneously. 

It is worth noting that we have not established holographic duals for these constructions.
They nevertheless motivate a question complementary to holographic pseudoentanglement: can boundary states with different replica responses remain computationally indistinguishable within a controlled holographic setting?
Establishing such a realization would extend the question of geometry reconstruction beyond RT entropy data to the response of the replica geometry \cite{akers2024holographicpseudoentanglementcomplexityadscft}.

\subsection{Comparing the preparation unitaries for PRS to PRUs}\label{sec:generating}

Our constructions distinguish the dynamical resources required for state and unitary pseudorandomness.
For a Bell network seed, the complete preparation circuit has the form $W_k = \otimes_v U_{k_v}C_G$ with $C_G$ Clifford. 
Across every block respecting bipartition, conjugation by $W_k$ maps Pauli strings to product operators, so its Pauli entangling power, $\mathcal{G}_{A:B}(W_k)$ vanishes across all block respecting cuts $A:B$ \cite{Andreadakis_2026}.
Nevertheless, $W_k\ket{0^n}$ forms a PRS.
Such a unitary ensemble cannot be a PRU: a four query measurement of Pauli entangling power distinguishes it from Haar with constant advantage.\footnote{We use the forward conjugation convention $\mathcal{G}_{A:B} = P_E(U^\dagger)$. Let $d = 2^n$ and $Q = d^{-2}\sum_{P \in \mathcal{P}_n}P^{\otimes 4}$. Prepare the state $Q/d^2$, apply $U^{\otimes 4}$ and measure $T_A = SWAP^A_{12} SWAP^{A}_{34}$. \cite[Eq. 6]{Andreadakis_2026} gives $\langle T_A \rangle = 1 - \mathcal{G}_{A:B}(U)$ so the probability of outcome $+1$ is $1-\mathcal{G}_{A:B}(U)/2$. The input is efficiently preparable: for each qubit position, prepare two identical Bell states, chosen uniformly from the four Bell states, on register pairs 12 and 34. The Haar average of $\mathcal{G}_{A:B}$ is bounded below by a positive constant independent of the system size and block respecting cut \cite[Proposition~3]{Andreadakis_2026} and it gives constant distinguishing advantage using four forward queries. }
This gives another resource separation between PRUs and PRSs, to add to the existing resource separation in imaginarity \cite{brakerski2019pseudorandomquantumstates,Haug2025pseudorandom}.
The same observation applies to earlier Bell-seed constructions with a Clifford preparation followed by block local randomization \cite{cheng2025tensor,lee2026gluing}. 

This distinction also limits the interpretation of state pseudorandomness as a signature of global scrambling, an observation that has previously arisen in the context of low-depth random unitaries \cite{schuster2025random, LaRacuente_2026} and pseudomagic states \cite{gu2024pseudomagic}. 
During the block local randomization stage, operators remain confined to their original blocks, and commutators between initially separated block observables remain zero.
Nevertheless, suitable initial entanglement permits the final state ensemble to be globally pseudorandom. 
Therefore, pseudorandomness of an output ensemble does not establish that the generating dynamics spread information throughout the system.
The apparent global randomness may instead arise by concealing correlations distributed beforehand.
This can be compared to existing work on pseudochaotic dynamics \cite{gu2024simulatingquantumchaoschaos,Lee_2025}.

In \cref{app:proofs for generating} we compare the resources, in terms of magic states, needed to implement these two types of unitaries when the final local unitary is free.\footnote{We consider ordinary T state costs (which includes T states required for the final local operation) separately in \cref{genext:subsec:ordinary-cost}.}
In this model, our preparation unitaries have zero cost, while every forward secure PRU family has superlogarithmic cost with probability close to one over the key for every fixed error below one.

\section{Proofs of pseudorandomness from block-local random unitaries}\label{sec:unitaries}

\subsection{Proof of \cref{cor:PRs}}\label{sec:general criteria proofs}

\paragraph{Proof overview.}
We first analyze independent Haar randomization of an arbitrary seed using Weingarten calculus methods.\footnote{For a review of Weingarten calculus see \cite{Collins_2022}.}
The moment expansion assigns an independent permutation of the copies to each block, but the tensor-power seed is invariant under a common permutation applied to all blocks simultaneously.
We exploit this redundancy by fixing one block's permutation and evaluating the common-permutation sum exactly as the global symmetrizer before taking trace norms as in \cite{cheng2025tensor}. 
Summing over the common permutation first in this way results in a factor which is close to 1, rather than the $t!$ factor which would arise from bounding each permutation operator separately. 
This separates
the seed-dependent contribution, controlled by $Z_{\Omega,t}-1$, from finite-dimensional and normalization corrections. 
Replacing the local Haar unitaries by PRUs then gives \cref{cor:PRs}.

\begin{lemma} \label{lem:PRS seed}
Consider a pure $n$-qubit seed state $\ket{\Omega}$.
Let $M_\Omega^{(t)} = \underset{U_i \sim \textnormal{Haar}(D)}{\mathbb{E}}\left(\left[\left(\otimes_{i=1}^{m} U_i\right) \ketbra{\Omega}{\Omega} \left( \otimes_{i=1}^{m} U_i\right)^\dagger\right]^{\otimes t}\right)$ where $n = mb$, $D = 2^b$ and $t \leq D$.
Then:
\[
\Vert M_\Omega^{(t)} - M_H^{(t)} \Vert_1 \leq C_{n,t} Z_{\Omega,t}R_{D,t}^{m}-1
\]

where:
\begin{itemize}
    \item $M_H^{(t)}$ is the $t$-copy moment of a Haar random state
    \item $C_{n,t} = 2^{-nt}t!\norm{\Pi_{sym}}_1$
    \item $Z_{\Omega,t}$ is the partition function (see \cref{defn:partition function})
    \item $ R_{D,t}= D^t \frac{(D-t)!}{D!}$
\end{itemize}
\end{lemma}
\begin{proof}

Let $A_\Omega(\underline \pi) = \tr\left[P^\dagger_{\underline \pi} \ketbra{\Omega}{\Omega}^{\otimes t} \right]$. Then applying \cite[Corollary 2.4]{audit46:CollinsSniady2006} to each block independently we obtain:
\[
M_\Omega^{(t)} = \sum_{\underline \pi \underline \sigma \in S_t^m}\left(\prod_{i =1}^{m} \Wg(\pi_i \sigma^{-1}_i;D)\right)A_\Omega(\underline \pi) P_{\underline \sigma}= \sum_{\underline \pi \underline \tau \in S_t^m}\left(\prod_{i =1}^{m} \Wg(\tau_i^{-1};D)\right)A_\Omega(\underline \pi) P_{\underline \tau \underline \pi}
\]

Define the operator $M_0^{(t)}$ which retains the leading term of the local Haar moment expansion:
\[
M_0^{(t)} = 2^{-nt} \sum_{\underline \pi} A_\Omega(\underline \pi) P_{\underline \pi} = 2^{-nt} \sum_{\underline \pi \underline \tau} A_\Omega(\underline \pi) P_{\underline \tau \underline \pi} \delta_{\underline \tau, \underline e}
\]
We will first bound the error resulting from replacing $M_\Omega^{(t)}$ by $M_0^{(t)}$ and then compare $M_0^{(t)}$ with the global Haar moment.
We have:
\[
 M_\Omega^{(t)} - M_0^{(t)}  = 2^{-nt}\sum_{\underline \pi \underline \tau} A_\Omega(\underline \pi) K_D(\underline \tau) P_{\underline \tau \underline \pi}
\]
where $K_D(\underline \tau) = 2^{nt} \prod_{i} \Wg(\tau_i^{-1};D) - \delta_{\underline \tau, \underline e} $

Since $\ketbra{\Omega}{\Omega}^{\otimes t}$ is iid, we have that $P_{\gamma}^{\otimes m} \ket{\Omega}^{\otimes t} = \ket{\Omega}^{\otimes t}$.
So $A_\Omega(\underline \pi) = A_\Omega(\gamma \pi_1,\gamma \pi_2, \ldots, \gamma\pi_m) = A_\Omega(\pi_1 \gamma ,\pi_2\gamma , \ldots, \pi_m\gamma)$.
We can therefore pick a root subset of qubits where the permutation acting is always the identity, giving:
\[
\begin{split}
    \Vert M_\Omega^{(t)} - M_0^{(t)}  \Vert_1 &= \Vert 2^{-nt}\sum_{\substack{\underline a \in S_t^m: a_r = e \\ \gamma \in S_t, \underline \tau \in S_t^m}} A_\Omega(\underline a) K_D(\underline \tau) P_{\underline \tau \underline a}P_\gamma^{\otimes m}\Vert_1 \\
    &= \Vert 2^{-nt}t! \sum_{\substack{\underline a \in S_t^m: a_r = e \\ \underline \tau \in S_t^m}} A_\Omega(\underline a)K_D(\underline \tau)  P_{\underline \tau\underline a}\Pi_{sym}\Vert_1\\
    &\leq 2^{-nt}t! \sum_{\substack{\underline a \in S_t^m: a_r = e \\ \underline \tau \in S_t^m}} \lvert A_\Omega(\underline a)\rvert \lvert K_D(\underline \tau)\rvert \Vert \Pi_{sym} P_{\underline a\underline \tau}\Vert_1 \\
    &= 2^{-nt}t! \Vert \Pi_{sym}\Vert_1 \sum_{\substack{\underline a \in S_t^m: a_r = e \\ \underline \tau \in S_t^m}} \lvert A_\Omega(\underline a)\rvert \lvert K_D(\underline \tau)\rvert
    \\
    &= C_{n,t}Z_{\Omega,t} \sum_{ \underline \tau \in S_t^m} \lvert K_D(\underline \tau)\rvert
    \end{split}
\]

\noindent where in the final line we have used:
\[
\begin{split}
     Z_{\Omega,t} = \frac{1}{t!}\sum_{\pi_1,\ldots,\pi_m \in S_t} \lvert \braket{\underline \Omega_t|\left(\otimes_{v=1}^m P_{\pi_v}^{(v)} \right) | \underline \Omega_t} \rvert =  \sum_{\underline a \in S_t^m:a_r=e} \lvert \braket{\underline \Omega_t|\left(\otimes_{v=1}^m P_{\underline a_v}^{(v)} \right) | \underline \Omega_t} \rvert = \sum_{\underline a \in S_t^m:a_r=e} \lvert A_\Omega(\underline a)\rvert
\end{split}
\]

\noindent To evaluate the sum over $\tau$ we use that the sign of the unitary Weingarten function $\Wg(\tau;D)$ is given by $\textrm{sgn}(\tau)$, and note that $2^{nt} \Wg(e;D)^m = \left[D^t\Wg(e;D) \right]^m \geq1$:
\[
\begin{split}
    \sum_{\underline \tau \in S_t^m}\lvert K_D(\underline \tau)\rvert &= \sum_{\underline \tau \in S_t^m} \left(2^{nt} \prod_{i} \textrm{sgn}(\tau_i) \Wg(\tau_i^{-1}; D) - \delta_{\underline \tau, e} \right) \\
    &= 2^{nt} \left( \sum_{\tau \in S_t} \textrm{sgn}(\tau)\Wg(\tau;D) \right)^m - 1 \\
    &= \left( D^t \frac{(D-t)!}{D!}\right)^m - 1 \\
    &= R_{D,t}^m-1
\end{split}
\]
where in the penultimate line we have inserted the well known result for $\sum_{\tau \in S_t}\textrm{sgn}(\tau)\Wg(\tau;D)$. 
So:
\begin{equation}\label{eq:mg m0}
 \Vert M_\Omega^{(t)} - M_0^{(t)}  \Vert_1 \leq C_{n,t} Z_{\Omega,t} \left(R^m_{D,t} -1 \right)
\end{equation}
Using the gauge invariance of $A_\Omega(\underline \pi)$ we can rewrite $M_0^{(t)}$ as:
\[
M_0^{(t)} = 2^{-nt} t! \Pi_{sym} \sum_{\underline a \in S_t^m : a_r = e} A_\Omega(\underline a) P_{\underline a}
\]
The $\underline a = \underline e$ term in the sum gives a contribution of $2^{-nt}t!\Pi_{sym}$ to $M_0^{(t)}$.
The contribution of the other terms can be bounded as:
\begin{equation}\label{eq: m0 synchro}
\begin{split}
\Vert M_0^{(t)} - 2^{-nt}t!\Pi_{sym} \Vert_1 &= t! 2^{-nt}\Vert \Pi_{sym} \sum_{\substack{\underline a \in S_t^m:a_r = e \\ \underline a\neq \underline e}} A_\Omega(\underline a) P_{\underline a} \Vert_1 \\
&\leq t! 2^{-nt} \sum_{\substack{\underline a \in S_t^m:a_r = e \\ \underline a\neq \underline e}}\lvert A_\Omega(\underline a)\rvert \Vert \Pi_{sym}   P_{\underline a} \Vert_1 \\
&= C_{n,t}(Z_{\Omega,t}-1)
\end{split}
\end{equation}
Finally, using $M_H^{(t)} = \frac{\Pi_{sym}}{\textrm{rank}\Pi_{sym}}$ we find:
\begin{equation}\label{eq syncro haar}
    \Vert 2^{-nt}t!\Pi_{sym} - M_H^{(t)} \Vert_1 = C_{n,t}-1
\end{equation}
Putting together \cref{eq:mg m0}, \cref{eq: m0 synchro} and \cref{eq syncro haar} we find:
\begin{equation}
    \Vert M_\Omega^{(t)}-M_H^{(t)}\Vert_1 \leq C_{n,t}Z_{\Omega,t}R_{D,t}^m-1
\end{equation}
\end{proof}

\noindent We can now prove \cref{cor:PRs}:
\begin{proof}
    We first show that for seed states satisfying this criteria, $\Vert M_{\Omega}^{(t)} - M_H^{(t)}\Vert_1 = \negl(n)$:

Note that:
\[
    C_{n,t} = 2^{-nt}t!\norm{\Pi_{sym}}_1 = \prod_{j=0}^{t-1} \left(1 + \frac{j}{2^n} \right)
\]

And:
\[
R_{D,t} = D^t \frac{(D-t)!}{D!} = \left[\prod_{k=0}^{t-1}\left( 1 - \frac{k}{D}\right) \right]^{-1}
\]

Therefore using \cref{lem:PRS seed} and setting $Z_{\Omega,t} = e^{n^{-\omega(1)}}$:
\[
\begin{split}
 \Vert M_\Omega^{(t)}-M_H^{(t)}\Vert_1 &\leq e^{n^{-\omega(1)}}\prod_{j=0}^{t-1}\left(1+ \frac{j}{2^n} \right)\left(\prod_{j=0}^{t-1} \left(1-\frac{j}{D} \right)\right)^{-m}-1 \\
 &\leq e^{n^{-\omega(1)}}\left(1+ \frac{t-1}{2^n} \right)^t\left( 1-\frac{t-1}{2^b} \right)^{-tm}-1 \\
 &= \exp\left(n^{-\omega(1)}+t\log\left(1 + \frac{t-1}{2^n} \right) - tm \log\left(1 - \frac{t-1}{2^b} \right)\right)-1 \\
 &= O\left(\exp\left(n^{-\omega(1)} \right) -1\right) = O\left(n^{-\omega(1)}\right) = \negl(n)
\end{split}
\]

Note that for $m\geq 2$, having $\epsilon_{\Omega,t} = \negl(n)$ for all $t = \poly(n)$ implies $\epsilon_{\Omega,2} = \frac{1}{2}\sum_{\varnothing \neq S \subsetneq V} \tr(\rho_S^2) \geq \tr(\rho_v^2) \geq 2^{-b}$.
While if $m=1$ this implies $b=n$.
So $\epsilon_{\Omega,2} = \negl(n)$ forces $b = \omega(\log n)$.

The final step is to replace the Haar random unitaries with pseudorandom unitaries. 
Some care has to be taken here: using $b$-qubit PRUs with security parameter $b$ only guarantees that the distinguishing advantage of any $\poly(b)$-time quantum algorithm is upper bounded by $\negl(b)$.
To obtain the necessary security guarantees we instead use a PFC ensemble \cite{metger2024nonadaptive}, where the security parameter for the pseudorandom permutation and pseudorandom function is $n$. 
Such pseudorandom permutations and pseudorandom functions exist assuming the existence of quantum secure one-way functions \cite{Zhandry_2025}.
The random Clifford is still a random Clifford on $b$-qubits.
As long as $b = \omega(\log n)$ this guarantees that any $\poly(n)$-bounded quantum adversary has distinguishing advantage at most $\negl(n)$ (this follows immediately from \cite[Lemmas 3.3 \& 3.4]{metger2024nonadaptive}, or \cite[Theorem 3]{ma2025constructrandomunitaries}).\footnote{Note these PRUs can be implemented in time $\poly(n)$, but not necessarily in time $\poly(b)$. This is compatible with the definition of the PRS, since the overall time complexity is still $\poly(n)$.}

\end{proof}

\noindent Proof of \cref{lem:PRS tree}:
\begin{proof}
    We have that:
\[ \tr\left[P_{\underline \pi}\ketbra{\Omega'}{\Omega'}^{\otimes t}\right] = \tr\left[ P_{\underline \pi}\ketbra{\Omega}{\Omega}^{\otimes t}\right]\tr\left[P_{\underline \pi}\ketbra{\mu}{\mu}^{\otimes t}\right]
\]
Therefore $A_{\Omega \otimes \mu}(\underline \pi) = A_{\Omega}(\underline \pi)A_{ \mu}(\underline \pi)$.
For any pure state $\ket{\mu}$ we have $\lvert A_{ \mu}(\underline \pi) \rvert \leq 1$ because the permutation operator is unitary.
Therefore:
\[
Z_{\Omega \otimes \mu,t} = \frac{1}{t!} \sum_{\underline \pi}\lvert A_{\Omega}(\underline \pi) A_{\mu}(\underline \pi) \rvert \leq Z_{\Omega,t}
\]

\end{proof}

\subsection{Bell pair networks and optimality}\label{section:bell pair network proofs}

\paragraph{Proof overview} In Bell-pair networks, each edge suppresses disagreement between the permutations at its
endpoints. 
We combine edge-disjoint spanning trees using Holder's inequality to reduce the bound to factorized sums over relative permutations on tree edges. 
The matching necessity bounds use SWAP
tests to detect excess purity when the blocks or network connectivity are too small. 

\subsubsection{Proof of \cref{thm:PRS tree}}
\begin{proof}
Note that:
\[
\begin{split}
    \tr[(P_\pi \otimes P_\sigma)\ketbra{\Phi^+}{\Phi^+}^{\otimes t}] &= \tr[(P_{\pi\sigma^{-1}} \otimes \mathbb{I}) \ketbra{\Phi^+}{\Phi^+}^{\otimes t}] \\
    &= \prod_{r=1}^{c(\pi\sigma^{-1})} \frac{2}{2^{l_r}} = 2^{c_{\pi\sigma^{-1}}-t} = 2^{-\lvert \pi\sigma^{-1}\rvert}
\end{split}
\]
where $l_r$ denotes the length of the $r^{\textrm{th}}$ cycle in $\pi\sigma^{-1}$.
Therefore:
\[
\tr[P_{\underline \pi}\ketbra{\Phi_G}{\Phi_G}^{\otimes t}] = \prod_{(uv)\in E} 2^{-\lvert \pi^{-1}_u \pi_v \rvert} = 2^{-B_G(\underline \pi)}
\]

where $B_G(\underline \pi) = \sum_{(uv) \in E}\lvert \pi_u^{-1}\pi_v\rvert$. Therefore:
\[
Z_{\Phi,t} = \sum_{\underline a \in S_t^m: a_r = e} \lvert \tr\left[P_{\underline a} \ketbra{\Phi_G}{\Phi_G}^{\otimes t} \right]\rvert = \sum_{\underline a \in S_t^m: a_r = e} 2^{-B_G(\underline a)}
\]

We can bound $Z_{\Phi,t}$ using the edge disjoint spanning tree condition.
We have that $B_G(\underline \pi) \geq \sum_{j =1}^\kappa B_{T_j}(\underline \pi)$. 
Therefore the generalized Holder's  inequality gives:
\[
Z_{\Phi,t} \leq \sum_{\substack{\underline a \in S_t^m \\ a_r=e}} \prod_{j=1}^\kappa 2^{-B_{T_j}(\underline a)} \leq \prod_{j=1}^\kappa \left( \sum_{\substack{\underline a \in S_t^m \\ a_r=e}} 2^{-\kappa B_{T_j}(\underline a)}\right)^{1/\kappa}
\]
Since $a_r = e \forall T_j$ we can change the summation variable.
For $l = (uv) \in E_T$ let $b_l = a_{u}^{-1}a_v$.
Then:
\[
\begin{split}
    \sum_{\substack{\underline a \in S_t^m \\ a_r=e}} 2^{-\kappa B_{T_j}(\underline a)} &= \sum_{\underline b \in S_t^{m-1}} \prod_{l \in E_{T_j}} 2^{-\kappa \lvert b_l\rvert} \\
    &= \prod_{l \in E_{T_j}}\sum_{\pi \in S_t} 2^{-\kappa \lvert \pi \rvert} \\
    &= \prod_{l \in E_{T_j}} \prod_{k=1}^{t-1}(1+k2^{-\kappa}) = \left(\prod_{k=1}^{t-1} (1+k2^{-\kappa}) \right)^{m-1}
\end{split} 
\]
where the last line follows from the generating identity for the unsigned Stirling numbers of the first kind. 

Then using $\kappa = \omega(\log n)$ we find:
\[
    Z_{\Phi,t} \leq \left(1+t2^{-\kappa}\right)^{t(m-1)} \leq \exp(t^2 m 2^{-\kappa}) \leq e^{n^{-\omega(1)}}
\]
The result follows from \cref{cor:PRs}.
\end{proof}

\begin{theorem}\label{thm:optimality}
For a public graph with $m\geq 2$, if $b = O(\log n)$ or $\kappa = O(\log n)$ then $\mathcal{E}_{PRU}(\Phi_G)$ is distinguishable from Haar by poly-time quantum adversaries.
\end{theorem}
\begin{proof}
First consider $b = O(\log n)$. 
Assume that the entanglement graph contains at least one edge (if it does not the state is distinguishable from Haar via the SWAP test because it is unentangled across many cuts). 
Take any pair of blocks that share at least one edge.  
The number of edges between this pair of blocks and the remaining qubits is upper bounded by $2(b-|e|)$ where $|e|$ is the number of edges between the blocks. 
Since $|e| \geq 1$ the purity of this pair of blocks is at least:
\[
\tr(\rho_A^2) \geq 2^{-2(b-e)} \geq 42^{-2b}
\] 
while the Haar average purity is: 
\[
\mathbb{E}_H\tr(\rho_A^2) = \frac{2^{2b} + 2^{n-2b}}{2^n+1} = \left( 1+o(1)\right)2^{-2b}
\]
Therefore for $b=O(\log n)$ there is a purity gap of at least $\left(3-o(1) \right)2^{-2b}$ which is inverse polynomial in $n$ so can be efficiently detected using the SWAP test. 

Now consider $\kappa$. 
Let $\lambda = \min_{\varnothing \neq S \subsetneq V} |\partial S|$ be the minimum number of edges between any non-trivial subset of the vertices and the rest of the graph.
Therefore $G$ is a $\lambda$-connected graph, but not a $\lambda+1$-connected graph. 
A $\lambda$-connected graph has degree at least $\lambda$, and this implies every vertex of $G/P$ has degree at least $\lambda$ for any partition of the vertices $\mathcal{P}$.
Therefore $2|E(G/\mathcal{P})| \geq \lambda |\mathcal{P}|$ for any choice of $\mathcal{P}$.
The Nash-Williams-Tutte tree packing theorem \cite{kaiser2012tree} implies $\kappa = \lfloor \min_{\mathcal{P}} \frac{|E(G/ \mathcal{P})|}{|\mathcal{P}|-1}\rfloor$.
Therefore $\kappa \geq \lfloor\lambda/2\rfloor$.

So if $\kappa = C \log n$ for some constant $C$, the minimum cut in the entanglement graph has at most $O(\log n)$ edges, and the purity of the state across this cut has an inverse-poly gap from the Haar value. 
The minimum cut can be found in polynomial time, and the state ensemble can then be distinguished from Haar using a SWAP test.
\end{proof}

If the graph is hidden (i.e. the first step in the PRS is choosing a random graph) the optimality of $b$ is unchanged, since checking every possible pair of blocks only incurs polynomial overhead.

\subsection{Pseudo-nonlocal magic}
\subsubsection{Proof of \cref{thm:pseudo nlm from additional seed}}

The pseudo-nonlocal magic proofs are a straightforward consequence of the pseudorandom state constructions derived in earlier sections.

\begin{proof}
The van-Dam Hayden catalyst state $\ket{\Gamma}$ is efficiently preparable to inverse exponential precision by applying Grover-Rudolph state preparation procedure \cite{grover2002creatingsuperpositionscorrespondefficiently} followed by CNOTs.
Therefore, both ensembles form PRS (\cref{thm:PRS tree},  \cref{lem:PRS tree}) so they are computationally indistinguishable from each other.

The ensemble $\mathcal{E}_{PRU}(\Phi_G)$ has zero NMRE across all block-respecting cuts.
If the $\ket{\Gamma}$ states were prepared exactly, the ensemble $\mathcal{E}(\Phi_G^\Gamma)$ would be locally equivalent to a tensor product of Bell pairs and the van-Dam-Hayden catalyst $\ket{\Gamma_L}$ across all partitions that do not cut any of the $m$ partitions of qubits.

Since NMRE is invariant under tensoring with Bell pairs \cite[Eq S15]{sierant2026exactquantificationnonlocalmagic} this would give that across any block-respecting partition

\[
D_{\min}^{NL}(\Phi_G^\Gamma) = D_{\min}^{NL}(\Gamma_L) = \log\ln L -2 + o(1)
\]

where the last equality is taken from \cite[Section S6]{sierant2026exactquantificationnonlocalmagic}.
The preparation error changes the optimized stabilizer fidelity by at most $2^{-n}$. 
Since the ideal optimized fidelity is $\Theta(1/\ln L)$, the resulting NMREerror is $O(2^{-n}\ln L) = o(1)$ so the stated asymptotic gap is unchaged. 

\end{proof}
\subsubsection{Proof of \cref{thm:pseudo nlm from non bell pairs}}
\begin{lemma}\label{lem:PRS from non bell pairs}
Assuming the existence of quantum secure one-way functions, the locally randomised seed ensemble $\mathcal{E}(\Psi_G(p))$ is a PRS whenever $b= \omega(\log n)$ and $p^{\kappa} = n^{-\omega(1)}$.

\end{lemma}
\begin{proof}
    We have that:
    \[
    \tr\left[(P_\pi \otimes P_\sigma)\ketbra{\psi}{\psi}^{\otimes t}\right] = \tr\left[(P_{\pi\sigma^{-1}}\otimes \mathbb{I} \ketbra{\psi}{\psi}^{\otimes t}) \right] = \prod_{r=1}^{c(\pi \sigma^{-1})}\left(p^{l_r} + (1-p)^{l_r} \right) \leq \prod_{r=1}^{c(\pi \sigma^{-1})}p^{l_r-1} = p^{\lvert \pi\sigma^{-1}\rvert}
    \]

Therefore:
\[
\begin{split}
    Z_{\Psi,t} &= \sum_{\underline{\pi} \in S_t^m:\pi_r=e}\lvert\tr\left[ P_{\underline \pi} \ketbra{\Psi_G}{\Psi_G}^{\otimes t}\right] \leq \sum_{\underline{\pi} \in S_t^m:\pi_r=e} \prod_{(uv) \in E}p^{\lvert \pi_u \pi_v^{-1} \rvert} = \sum_{\underline{\pi} \in S_t^m:\pi_r=e} p^{B_G(\underline{\pi})} \\
    & \leq \sum_{\underline{\pi} \in S_t^m:\pi_r=e}  \prod_{j=1 }^\kappa p^{B_{T_j}(\underline{\pi})}  \leq  \prod_{j=1 }^\kappa \left( \sum_{\underline{\pi} \in S_t^m:\pi_r=e} p^{\kappa B_{T_j}(\underline{\pi})} \right)^{1/\kappa} \\
    & = \prod_{j=1 }^\kappa \left( \sum_{\underline{\pi} \in S_t^{m-1}} \prod_{l \in E_{T_j}}p^{\kappa\lvert \pi_l \rvert} \right)^{1/\kappa}= \prod_{j=1 }^\kappa \left( \prod_{l \in E_{T_j}}\sum_{\pi \in S_t} p^{\kappa |\pi|} \right)^{1/\kappa}\\
    &= \left(\sum_{\pi \in S_t} p^{\kappa |\pi|} \right)^{m-1} = \left(\prod_{k=1}^{t-1} \left(1+ kp^{\kappa} \right) \right)^{m-1} \\
    &\leq \left(1 + tp^{\kappa} \right)^{t(m-1)} \leq \exp(t^2mp^{\kappa}) = \exp(n^{-\omega(1)})
    \end{split}
\]
The result follows from \cref{cor:PRs}.
\end{proof}

\Cref{thm:pseudo nlm from non bell pairs} then follows almost immediately:
\begin{proof}
    Since both ensembles form PRS by \cref{thm:PRS tree} and \cref{lem:PRS from non bell pairs} they are computationally indistinguishable from each other. 

    The $\mathcal{E}(\Phi_{G'})$ ensemble has zero nonlocal magic across any cut that does not partition the $m$ sets, because the PRUs do not act across these cuts, and the state prior to acting with the PRUs is stabilizer.

    The $\mathcal{E}(\Psi_{G}(p))$ ensemble has $D_{\min}^{NL}(\Psi(p);S:S^c) = \frac{1}{2}\log\lvert\partial_{G}(S)\rvert + O(1)$ \cite[Theorem S1]{sierant2026exactquantificationnonlocalmagic}.

\end{proof}

\section{State designs from tensor product of GUE Hamiltonian evolutions on bipartite systems}\label{sec:GUE}
In this section we prove that additive-error state designs can be obtained in constant time from a tensor product of Hamiltonian evolutions, where each Hamiltonian is independently sampled from the Gaussian Unitary Ensemble (GUE).

\begin{theorem}\label{thm:gue_main}
    Consider a $n$-qubit bipartite system, divided into two equal subsystems $A$ and $B$ of dimension $d = 2^{n/2}$ each. Let $\lambda$ denote the Schmidt spectrum of the initial state, and let $P(\lambda)$ be the purity of each subsystem. Choose a fixed time $\theta_r$, such that $2\theta_r$ is a root of the first Bessel function of the first kind, and $\theta_r > (72)^{1/3}$. Suppose $4t\sqrt{P_2(\lambda)} \leq 1$. Then, there are constants $C_{\theta_r}>0$ and $\tilde{C}_{\theta_r}>0$ independent of $d$ and $t$ such that the following holds: for $d \geq \tilde{C}_{\theta_r}(t+1)^4$, a tensor product of two independent GUE$_d$ evolutions $e^{-i\theta_r G_A}\otimes e^{-i\theta_r G_B}$ for time $\theta_r$ gives a distribution of final states whose additive 1-norm design error is 
    \[
    \epsilon_{t,\lambda}^{GUE}(\theta_r,\theta_r) \leq C_{\theta_r}\biggl[tP_2(\lambda) + (t+1)^{10}\sqrt{\frac{\log d}{d}}\biggr].
    \]
    Consequently, for every polynomially bounded $t(n) \geq 2$,
    \[\epsilon_{t(n),\lambda(n)}^{GUE}(\theta_r,\theta_r) = 2^{-\omega(\log n)}
    \]
    for every Schmidt spectrum satisfying 
    \[
    H_2(\lambda) = -\log P_2(\lambda) =\omega(\log n).
    \]
\end{theorem}

Before getting into the details, let us establish some notation for this section. The tensor product evolution $e^{-i\theta_r G_A}\otimes e^{-i\theta_r G_B}$ acts on either side of an equal bipartition, so each $n/2$-qubit subsystem has Hilbert-space dimension $d = 2^{n/2}$ and the full system has dimension $d^2$. We will denote the usual trace by $\tr(\cdot)$ and the normalized trace by $\ntr{N}(\cdot) \coloneq \frac{1}{N}\tr(\cdot)$, where $N$ is the dimension of the matrix whose trace is being evaluated. We use upper-case $G$ to denote both the random variable representing a matrix sampled from the GUE, as well as specific samples from the GUE, with the meaning clear from context. Similarly, we use $W$ to represent the product of independent exponentiated GUE samples, $W = e^{-i\theta G_1}e^{-i\theta G_2}$ with $G_1, G_2 \overset{\text{i.i.d.}}{\sim} \text{GUE}$, as well as the random variable for the corresponding distribution. For some of the GUE lemmas below, which prove properties of the GUE that aren't restriced to this use case, we use $N$ rather than $d$ to refer to the matrix dimension. 

To prove \thm{gue_main}, we use the method of frame potentials, which we briefly recap here. The frame potential of an ensemble of states or unitaries is a measure of its randomness \cite{Roy_2007, Roberts_2017, Nakata_2025}. The $t$-th frame potential for an ensemble $\mathcal{E}$ of states is defined as
\begin{equation}
    \mathcal{F}_{t,\mathcal{E}} = \EE_{\phi,\phi' \sim \mathcal{E}} \abs{\braket{\phi|\phi'}}^{2t}
\end{equation}
where $\phi,\phi'$ are independent samples from $\mathcal{E}$. It can equivalently be expressed as the purity of the $t$-th moment operator $M_{\mathcal{E}}^{(t)}$:
\begin{equation}
    \mathcal{F}_{t,\mathcal{E}} = \Tr[(M_{\mathcal{E}}^{(t)})^2]
\end{equation}
The smaller the frame potential values are, the more random the ensemble is, in the sense that the frame potential is minimized by the Haar measure:
\begin{equation}
    \mathcal{F}_{t,\mathcal{E}} \geq \mathcal{F}_{t,\text{Haar}} = \EE_{\phi,\phi' \sim \text{Haar}} \abs{\braket{\phi|\phi'}}^{2t} = \frac{1}{s_{D,t}}
\end{equation}
where $s_{D,t}$ is the dimension of the symmetric subspace for $t$ tensor copies of a $D$-dimensional Hilbert space:
\begin{equation}
    s_{D,t} = \binom{D + t - 1}{t}
\end{equation}
In the ensemble of states we are considering here, our random unitaries act on a pure initial state. So the $t$-fold tensor product of a sample from our ensemble lives in the symmetric subspace of $(\mathbb{C}^{d^2})^{\otimes t}$. An $L_1$-$L_2$ norm inequality on the symmetric subspace can be re-expressed to upper bound the trace distance of the $t$-th moment of $\mathcal{E}$:
\begin{equation}
     \Vert M_{\mathcal{E}}^{(t)} - M_H^{(t)} \Vert_1  \leq \sqrt{\frac{\mathcal{F}_{t,\mathcal{E}} - \mathcal{F}_{t,\text{Haar}}}{\mathcal{F}_{t,\text{Haar}}}}  = \sqrt{s_{d^2,t}\mathcal{F}_t - 1}
\end{equation}
Now let us take a closer look at the ensemble of states whose frame potential we want to calculate. The states in our ensemble are of the form
    \begin{equation}
        \ket{\phi} = (U_A \otimes U_B)\ket{\psi_0}
    \end{equation}
    where $U_A = e^{-i\theta G_A}$ and $U_B = e^{-i\theta G_B}$ for $G_A, G_B \overset{\text{i.i.d.}}{\sim} \text{GUE}$, and the initial state $\ket{\psi_0}$ expressed in its Schmidt basis has the form
    \begin{equation}
        \ket{\psi_0} = \sum_{i=1}^{d}\sqrt{\lambda_i}\ket{i_Ai_B}
    \end{equation}
    Note that we are using the same initial state for all the members of the ensemble; the randomness comes entirely from the unitaries. The $t^{\text{th}}$ frame potential of this ensemble involves four independent unitaries from the exponentiated GUE distribution:
    \begin{align}
        \fpl &= \EE_{\phi,\phi'} \abs{\braket{\phi|\phi'}}^{2t}\\
        &= \EE_{U_A,U_B,U_A',U_B'} \abs{\bra{\psi_0} U_A^{\dagger}U_A' \otimes U_B^{\dagger}U_B' \ket{\psi_0}}^{2t}\\
        &= \EE_{U_A,U_B,U_A',U_B'} \abs{\bra{\psi_0} W_A \otimes W_B \ket{\psi_0}}^{2t}
    \end{align}
    where in the last equality we have defined $W_A \coloneq U_A^{\dagger}U_A'$ and $W_B = U_B^{\dagger}U_B'$. Note that since the GUE is invariant under sign flips, the distribution of $W_A$ is that of the product of two independently sampled exponentiated GUE Hamiltonians, and likewise for $W_B$. 
    
    A very useful fact about the GUE, which helps with analytical tractability, is that we can separately average over its eigenbasis and eigenvalue distributions \cite{Chen_2024_gue}. In particular, each element of the GUE can be expressed as
    \begin{equation}
        G \sim U{D_G}\Udg
    \end{equation}
    where $U$ is Haar random, and the distribution of $D_G$ has the appropriate eigenvalue statistics. The same property holds for exponentiated GUE.
    
    The product distribution from which $W_A$ and $W_B$ are independent samples inherits the Haar-random eigenbasis property of the GUE, so $W_A$ and $W_B$ can be expressed in the form
    \begin{align}
        W_A &= UD\Udg\\
        W_B &= VE\Vdg
    \end{align}
    where $U, V$ are independently drawn from the Haar measure and $D,E$ are diagonal matrices whose eigenvalue statistics are different from those of a single exponentiated GUE matrix. The appearance of these product matrices in the frame potential is a hint that we should expect it be close to the Haar value, because as shown in \cite{Chen_2024_gue}, the product distribution has smaller trace moments (in absolute value) than those of a single exponentiated GUE, and the smallness of these trace moments make the distribution harder to distinguish from Haar. In terms of the separated eigenbasis and eigenvalues, the frame potential we wish to calculate is
    \begin{equation}
        \fpl = \EE_{U,V,D,E} \abs{\bra{\psi_0} (UD\Udg) \otimes (VE\Vdg) \ket{\psi_0}}^{2t}
    \end{equation}
    Eventually, we will seek to upper bound this quantity in \thm{gue_main}. To do so, we first explicitly evaluate the average over $U$ and $V$, to obtain an intermediate expression dependent on $D$ and $E$, that we denote $\fpl(D,E)$:
    \begin{equation}
         \fpl(D,E) \coloneq \EE_{U,V} \abs{\bra{\psi_0} (UD\Udg) \otimes (VE\Vdg) \ket{\psi_0}}^{2t}
    \end{equation}

    We will bound $\fpl$ in the proof of the main theorem. However, we first require multiple lemmas. We will start with lemmas that partially compute the frame potential based on a Weingarten expansion, and are largely combinatorial in nature. We then move onto some GUE-specific lemmas about trace moments of exponentiated GUE matrices and their products, in particular their expectation values and concentration properties, drawing upon techniques from \cite{Chen_2024_gue}. We then put all the ingredients together for the final frame potential and trace norm bounds. In all the lemmas below, constant factors are generally chosen based on convenience rather than optimality, and sometimes specified implicitly.
    
    Let us start by evaluating $\fpl(D,E)$ using the Weingarten calculus.

\begin{lemma}\label{lem:fp_bilinear}
    (Frame potential as bilinear form.) Let $\tau$ be a permutation. For each cycle $c$ of $\tau$, let $q(c)$ be an integer-valued function, which will be specified in the proof. Let the $(2t)!$-dimensional vector $z(D)$, with indices labelled by permutations in $S_{2t}$, have the components
    \begin{equation}
        z_{\tau}(D) \coloneq \prod_{c \in \text{cycles}(\tau)}\tr(D^{q(c)})
    \end{equation}
    For any integer $j$, define the polynomial $p_j(\lambda)$ as
    \begin{equation}
        p_j(\lambda) \coloneq \sum_{x=1}^{d}\lambda_x^j,
    \end{equation}
    and for a permutation $\pi$, define $p_{\pi}(\lambda)$ as
    \begin{equation}
        p_{\pi}(\lambda) \coloneq \prod_{c \in \text{cycles}(\pi)} p_{|c|}(\lambda)
    \end{equation}
    Let $\Wmat$ denote the Weingarten matrix. Let $\Pmat$ be a $(2t)!$-by-$(2t)!$ matrix whose matrix elements are the aforementioned polynomials $p_{\pi}(\lambda)$, as follows: $\Pmat_{\sigma, \alpha} = p_{\sigma\alpha^{-1}}$ for all $\sigma,\alpha \in S_{2t}$. Define $(2t)!$-dimensional vectors $a(D) = \Wmat z(D)$ and $a(E) = \Wmat z(E)$.
    
    Then, for arbitrary diagonal unitaries $D,E$,
    \begin{align}
    \fpl(D,E)
    &=\sum_{\sigma, \tau, \alpha, \beta \in S_{2t}} \Wg_{\sigma, \tau} z_{\tau}(D) \Wg_{\alpha, \beta} z_{\beta}(E) p_{\sigma\alpha^{-1}}(\lambda)\\
    &= a^{T}(D)\; \Pmat \; a(E).
    \end{align}
    where the subscript $T$ denotes the transpose.
\end{lemma}
\begin{proof}
     It is convenient to first re-express the inner product appearing in $\fpl$ as follows. For notational convenience, we elide $A,B$ subscripts and explicit tensor products. A term like $W_{A,mn}$ denotes the $(m,n)$ matrix element of $W_A$.
    \begin{align}
        \bra{\psi_0} W_A \otimes W_B \ket{\psi_0} &= \sum_{i,j,m,n,r,s} \sqrt{\lambda_i\lambda_j}\bra{ii} \bigl(W_A\ket{m}\bra{n} \otimes W_B\ket{r}\bra{s}\bigr) \ket{jj}\\
        &= \sum_{i,j,m,n,r,s} \sqrt{\lambda_i\lambda_j} W_{A,mn}W_{B,rs}\ket{m}\braket{ii | mr} \braket{ns | jj}\\
        &= \sum_{i,j,m,n,r,s} \sqrt{\lambda_i\lambda_j} W_{A,mn}W_{B,rs}\delta_{im}\delta_{ir}\delta_{nj}\delta_{sj}\\
        &= \sum_{i,j} \sqrt{\lambda_i\lambda_j}\;  W_{A,ij} W_{B,ij}\label{eq:core_WW}
    \end{align}
    The intermediate frame potential $\fpl(D,E)$ can therefore be expressed as
    \begin{equation}\label{eq:fpl_WW}
        \fpl(D,E) = \EE_{U,V}\abs{\sum_{i,j} \sqrt{\lambda_i\lambda_j}\;  W_{A,ij} W_{B,ij}}^{2t}
    \end{equation}
    The expectation over $U,V$ above can be evaluated using standard Weingarten calculus techniques. The starting point is the formula for integration over the unitary group \cite{Collins_2022}:
    \begin{align}\label{eq:wg_integral}
        &\EE_U U_{i_1,j_1}\dots U_{i_n,j_n}\Udg_{j_1',i_1'}\dots \Udg_{j_n' i_n'}\\
        &= \EE_U U_{I,J}\Udg_{J,I}\\
        &= \sum_{\sigma, \tau \in S_n} \delta_{I,\sigma(I')}\delta_{J,\tau(J')}\Wg_{\sigma.\tau}(d)
    \end{align}
    where we have used a shorthand multi-index notation for the indices, e.g. $I = (i_1,\dots,i_n)$. The Weingarten function $\Wg_{\sigma.\tau}(d)$ depends on $\sigma$ and $\tau$ via the cycle type (equivalently, conjugacy class in $S_{n}$) of $\sigma\tau^{-1}$, and also depends on the dimension $d$ of $U$. 

    Applying this formula to \eq{fpl_WW} requires carefully keeping track of how indices contract across $2t$ copies of $W_A$ and $W_B$. Before doing so, it is helpful to explicitly expand the core expression \eq{core_WW} in its diagonal basis:
    \begin{align}
        &\sum_{i,j} \sqrt{\lambda_i\lambda_j}\;  W_{A,ij} W_{B,ij}\\
        &= \sum_{i,j} \sqrt{\lambda_i\lambda_j}\;  (UD\Udg)_{ij} (VE\Vdg)_{ij}\\ 
        &= \sum_{i,j,k,l,r,s} \sqrt{\lambda_i\lambda_j}\;  (U_{ik}D_{kl}\Udg_{lj}) (V_{ir}E_{rs}\Vdg_{sj}) 
    \end{align}
    In \eq{fpl_WW}, the above expression is multiplied by its complex conjugate, and that product is then multiplied by itself $t$ times. 
    To keep track of the indices, we will use primed indices for matrix elements from the t complex conjugate factors. For instance, for a single pair of complex conjugates, we get the following expression after accounting for unitarity:
    \begin{align}
        &\abs{\sum_{i,j} \sqrt{\lambda_i\lambda_j}\;  W_{A,ij} W_{B,ij}}^{2}\\
        &= \sum_{i,i',j,j',k,k'l,l',r,r',s,s'} \sqrt{\lambda_i\lambda_j\lambda_{i'}\lambda_{j'}}\;  U_{ik}U_{j'l'}\Udg_{lj}\Udg_{k'i'}V_{ir}V_{j's'}\Vdg_{sj}\Vdg_{r'i'}D_{kl}\Ddg_{k'l'}E_{rs}\Edg_{r's'}
    \end{align}
    
    For the $t$-copy case, we use subscripts on both primed and unprimed indices to denote which of the $t$ copies the correpsonding matrix elements came from. However, for compactness, we will use multi-index notation for products of matrix elements as in \eq{wg_integral}. We will need the following multi-indices. First, we define the following $t$-component multi-indices indexed by lower-case labels:
    \begin{align}
        &\vec{i} \coloneq (i_1,\dots,i_t), \qquad \vec{j} \coloneq (j_1,\dots,j_t), \qquad \vec{k} \coloneq (k_1,\dots,k_t), \qquad \vec{l} \coloneq (l_1,\dots,l_t)\\
        &\vec{i}' \coloneq (i_1',\dots,i_t'), \qquad \vec{j}' \coloneq (j_1',\dots,j_t'), \qquad \vec{k}' \coloneq (k_1',\dots,k_t'), \qquad \vec{l}' \coloneq (l_1',\dots,l_t')
    \end{align}
    We also need the following $2t$-component multi-indices, labelled by upper-case letters, defined by concatenating various pairs of lower-case multi-indices:
    \begin{equation}
        I \coloneq (\vec{i},\vec{j'}), \quad J \coloneq (\vec{j},\vec{i'}), \quad K \coloneq (\vec{k}, \vec{l'}), \quad L \coloneq (\vec{l}, \vec{k'}), \quad R \coloneq (\vec{r},\vec{s'}), \quad S \coloneq (\vec{s},\vec{r'})
    \end{equation}
    This allows us to write out the Weingarten expansion of \eq{fpl_WW}:
    \begin{align}
        \fpl(D,E) &= \EE_{U,V}\abs{\sum_{i,j} \sqrt{\lambda_i\lambda_j}\;  W_{A,ij} W_{B,ij}}^{2t}\\
        &= \sum_{\text{all multi-indices}}\sum_{\sigma, \tau, \alpha, \beta \in S_{2t}} \Wg_{\sigma, \tau}\Wg_{\alpha, \beta} \delta_{I,\sigma(J)}\delta_{J,\alpha^{-1}(I)}\delta_{K,\tau(L)}\delta_{R,\beta(S)} \sqrt{\lambda_{I}\lambda_{J}}D_{\vec{k},\vec{l}}\Ddg_{\vec{l'},\vec{k'}}E_{\vec{r},\vec{s}}\Edg_{\vec{s'},\vec{r'}}\label{eq:long_wg_exp}
    \end{align} 
    Now, by inspection, we can determine what form this expression takes. The term $\delta_{I,\sigma(J)}\delta_{J,\alpha^{-1}(I)}$ forces the surviving values of $I$ to correspond to fixed points of the permutation $\sigma\alpha^{-1}$, i.e. indices in the same cycle of  $\sigma\alpha^{-1}$ must have the same value. Furthermore, each value occurs in pairs, so we lose the square root and the resulting $\lambda_{I}$ dependence is of the form
    \begin{equation}
        \sum_{I \in FP(\sigma\alpha^{-1}}\lambda_{I} = \sum_{x \in [d]}\prod_{c \in \text{cycles}(\sigma\alpha^{-1})}\lambda_{x_c}^{|c|}
    \end{equation}
    where $c$ indexes cycles of $(\sigma\alpha^{-1})$, $|c|$ is the length of the corresponding cycle, and $x_c$ is a regular integer index (labelling a single Schmidt coefficient) rather than a multi-index. It is convenient to re-package the above Schmidt coefficient dependence as follows. For an integer index $j$, define the polynomial $p_j(\lambda)$ as
    \begin{equation}
        p_j(\lambda) \coloneq \sum_{x=1}^{d}\lambda_x^j,
    \end{equation}
    and for a permutation $\pi$, define $p_{\pi}(\lambda)$ as
    \begin{equation}
        p_{\pi}(\lambda) \coloneq \prod_{c \in \text{cycles}(\pi)} p_{|c|}(\lambda)
    \end{equation}
    In this notation, the Schmidt coefficient dependence of $\fpl(D,E)$ is $p_{\sigma\alpha^{-1}}(\lambda)$.
    Next, consider the dependence on $D$ and $E$. The $E$-dependence is completely analogous to the $D$-dependence, so we will just describe the $D$-dependence in detail. By inspecting the index structure of \eq{long_wg_exp}, we see that the $D$ terms contract with each other such that they appear as products of traces of $D$ and $\Ddg$. That is, each trace term could contain zero or more powers $D$ and zero or more powers of $\Ddg$. The contraction structure, and corresponding trace structure, is determined by the cycle type of $\tau$ $-$ in particular, how the $\tau$ permutation exchanges unprimed and primed indices, as well as the cycle lengths. Each exchange of a primed with an unprimed index corresponds to a $D$ multiplying a $\Ddg$.

    A convenient bookkeeping device for these traces is the following, based on the unitarity of $D$. For any index $i$, associate a corresponding ``charge'' $\epsilon_i$, which is +1 for unprimed indices and $-1$ for primed indices. For each cycle $c$ of $\tau$, define $q(c)$ by
    \begin{equation}
        q(c) \coloneq \sum_{i \in c}\epsilon_i
    \end{equation}
    Then the trace structure is compactly captured by
    \begin{equation}
        z_{\tau}(D) \coloneq \prod_{c \in \text{cycles}(\tau)}\tr(D^{q(c)})
    \end{equation}
    which reflects the fact that $D^{-1} = \Ddg$ by unitarity. Note that $q(c) = 0$ on balanced cycles, meaning those that have an equal number of primed and unprimed indices.

    We can now express \eq{long_wg_exp} much more conveniently:
    \begin{equation}\label{eq:fpl_simplified}
        \fpl(D,E) = \sum_{\sigma, \tau, \alpha, \beta \in S_{2t}} \Wg_{\sigma, \tau} z_{\tau}(D) \Wg_{\alpha, \beta} z_{\beta}(E) p_{\sigma\alpha^{(-1)}}(\lambda)
    \end{equation}
    Considering the permutations as indexing basis vectors in $(2t)!$-dimensional Euclidean space, we can write this as a bilinear form. Let $\Wmat$ denote the Weingarten matrix, which is the $(2t)!$-by-$(2t)!$ matrix whose elements are the Weingarten functions, e.g. $[\Wmat]_{\sigma,\tau} = \Wg_{\sigma, \tau}(d)$ \cite{Collins_2022}. Let $\Pmat$ be a $(2t)!$-by-$(2t)!$ matrix whose matrix elements are the previously defined polynomials $p_{\pi}(\lambda)$, as follows: $\Pmat_{\sigma, \alpha} = p_{\sigma\alpha^{-1}}$ for all $\sigma,\alpha \in S_{2t}$. Finally, define $(2t)!$-dimensional vectors $a(D) = \Wmat z(D)$ and $a(E) = \Wmat z(E)$. Now we can rewrite \eq{fpl_simplified} as
    \begin{align}
        \fpl(D,E) &=  \sum_{\sigma, \tau, \alpha, \beta \in S_{2t}} \Wg_{\sigma, \tau} z_{\tau}(D) \Wg_{\alpha, \beta} z_{\beta}(E) p_{\sigma\alpha^(-1)}(\lambda)\\
        &= \sum_{\sigma, \alpha \in S_{2t}} a_{\sigma}(D)\;  [\Pmat_{\sigma, \alpha}] \; a_{\alpha}(E) \\
        &= a^{T}(D)\; \Pmat \; a(E).\label{eq:fp_apa}
    \end{align}
\end{proof}
The goal is now to replace the expression \eq{fp_apa} with a simpler one that can be explicitly computed, and whose approximation error is bounded. We do this in the next two lemmas. First, in \lem{trace_vector} we show that the (normalized) trace moment vectors $z(D)$ and $z(E)$ that appeared in the proof of \lem{fp_bilinear} can be be approximated by keeping only those components with leading-order $d$-dependence. Then in \lem{W_identity_approx}, we quantify how close the Weingarten matrix is to the identity matrix. Starting with the trace moment vectors:
\begin{lemma}\label{lem:trace_vector}
    (Approximation of trace moment vectors). Let
    \begin{equation}
    B(D):=\max\left\{1,\max_{1\le q\le t}\left|\operatorname{Tr}(D^q)\right|\right\},
    \qquad u(D):=d^{-t}z(D).
    \end{equation}
    For $m = 2t$, if
    \begin{equation}
    \frac{m^4B(D)^4}{d^2}\le\frac12,
    \end{equation}
    then
    \begin{equation}
    \frac{\norm{u(D)-\tilde{u}(D)}_2}{\sqrt{t!}}
    \le \sqrt{6m}\,\frac{m^2B(D)^2}{d}.
    \end{equation}
\end{lemma}
\begin{proof}
    Recall from the proof of \lem{fp_bilinear} that each component of $z(D)$ consists of products of traces of products of $D$ and $\Ddg$, depending on the details of the permutation indexing that component:
    \begin{equation}\label{eq:trace_vec_tau}
        z_{\tau}(D) \coloneq \prod_{c \in \text{cycles}(\tau)}\tr(D^{q(c)})
    \end{equation}
    The number of traces appearing in $ z_{\tau}(D)$ depends on the number of cycles of $\tau$. Recall that $\tau \in S_{2t}$ acts on $t$ unprimed and $t$ primed indices; thus within each trace, the number of appearances of $D$ and $\Ddg$ depends on the number of unprimed and primed indices in the corresponding cycle. For a cycle containing an equal number of both types of indices, $q(c) = 0$, and the corresponding trace term is $\tr(\mathbb{I}) = d$. We will refer to cycles with $q(c) = 0$ as ``balanced''. 

    Let $b(\tau)$ be the number of balanced cycles of $\tau$. By the discussion above, 
    \begin{equation}
        z_{\tau}(D) \coloneq d^{b(\tau)}\prod_{c \in \text{cycles}(\tau), q(c) \neq 0}\tr(D^{q(c)})
    \end{equation}

    Define $u(D) = d^{-t}z(D)$, and let $r(\tau) = t-b(\tau)$. Then
    \begin{equation}\label{eq:u_vec_def}
        u_{\tau}(D) \coloneq d^{-r(\tau)}\prod_{c \in \text{cycles}(\tau), q(c) \neq 0}\tr(D^{q(c)})
    \end{equation}

    We see that the components of $u(D)$ with leading-order $d$-dependence are those with $r(\tau) = 0$, in which case $u_{\tau}(D) = 1$. This happens when $\tau$ contains exactly $t$ cycles, each one being a balanced transposition that pairs an unprimed index with a primed index. (Equivalently, each trace will contain a single $D$ multiplying a single $\Ddg$). We will refer to such permutations as ``perfectly paired'' permutations, and denote the set of all such permutations as $\mathcal{P}_{t} \subset S_{2t}$. It follows from the defining property of $\mathcal{P}_{t}$ that $\abs{\mathcal{P}_{t}} = t!$.

    Define a vector $\tilde{u}(D)$ such that $\tilde{u}_{\tau}(D) = 1$ for $\tau \in \mathcal{P}_{t}$ and 0 otherwise. The goal is now to find an upper bound on $\norm{u(D) - \tilde{u}(D)}_2$.

    For any permutation $\tau \in S_{2t}$, a standard fact is that the number of cycles is $2t-\abs{\tau}$, where $\abs{\tau}$ is its transposition length. Thus the number of unbalanced cycles is $2t - \abs{\tau} - b(\tau) \leq 2r(\tau)$. Let $B(D) = \max_{1\leq q \leq t}\{1, \abs{\tr(D^q)}\}$. Then by \eq{u_vec_def},
    \begin{equation}
        \abs{u_{\tau}(D)} \leq d^{-r(\tau)}B(D)^{2r(\tau)}.
    \end{equation}

    Note that $0 \leq r(\tau) \leq t$ by the definition of $r(\tau)$. If lengths of the balanced cycles of $\tau$ are $2l_1,\dots,2l_{b(\tau)}$, and the combined length of the unbalanced cycles is $s_u(\tau)$, then
    \begin{equation}
        r(\tau) = \sum_{j=1}^{b(\tau)} (l_j-1) + \frac{s_u(\tau)}{2}.
    \end{equation}

    Since $u_{\tau}(D) - \tilde{u}_{\tau}(D)$ is $0$ when $\tau$ is $r(\tau) = 0$, we proceed by bounding the number of permutations for which $r \neq 0$. 

    Consider a permutation $\tau$ for  which $r(\tau) > 0$. We can associate with it another permutation $\pi(\tau)$, with the property that $\pi(\tau)$ is perfectly paired, i.e. $\pi(\tau) \in \mathcal{P}_{t}$, by choosing some pairing of primed and unprimed indices within each balanced cycle of $\tau$, and choosing some pairing of primed and unprimed indices among the unbalanced cycles. Now we can count the number of elements on which $\tau$ differs from $\pi$: clearly $\tau$ differs on all $s_u(\tau)$ elements comprising the unbalanced cycle, as well as the balanced cycles of length $2l \geq 4$. Since $2l \leq 4(l-1)$, the number of elements on which $\tau$ differs from $\pi(\tau)$ is at most
    \begin{equation}
        4\sum_{j = 1}^{b(\tau)}(l_j-1) + s_u(\tau) \leq 4r(\tau).
    \end{equation}

    For a permutation $\pi \in \mathcal{P_t}$, the number of permutations differing from it on at most $4r$ elements is bounded as follows, where $m = 2t$:
    \begin{equation}
        \sum_{s=0}^{4r}\binom{m}{s}s! \leq (4r+1)m^{4r} \leq 3 m^{4r+1}.
    \end{equation}
    Therefore for each $r$, the number $N_r$ of permutations $\tau$ for which $r(\tau) = r$ is
    \begin{equation}
        N_r \leq 3t!m^{4r+1}.
    \end{equation}
    
    Now we can bound $\norm{u(D) - \tilde{u}(D)}_2$:
    \begin{equation}
        \norm{u(D) - \tilde{u}(D)}_2^2 \leq t!3m\sum_{r \geq 1}\biggl(\frac{m^4 B(D)^4}{d^2}\biggr)^{r} \leq t!\frac{6 m^5 B(D)^4}{d^2}
    \end{equation}
    where we have used the assumption $\frac{m^4B(D)^4}{d^2} \leq \frac{1}{2}$, giving the lemma as stated.
    \end{proof}
    
\begin{lemma}\label{lem:W_identity_approx}
    (Closeness of normalized Weingarten matrix to identity). Let $K_{2t} = \binom{2t}{2}$. If $d \geq 4K_{2t}$, then
    \begin{equation}
        \opnorm{d^{2t} \Wmat - I} \leq \frac{K_{2t}}{d-2K_{2t}}\leq\frac{4t^2}{d}.
    \end{equation}
\end{lemma}
\begin{proof}
    Recall from the definition of  \cite{Collins_2022} that the normalized Weingarten matrix, $d^{2t} \Wmat$, is the inverse of the normalized Gram matrix $d^{-2t}\mathsf{G}$ of permutations in the tensor-factor representation of $S_{2t}$. The normalized Gram matrix can be expressed as
    \begin{equation}
        d^{-2t}\mathsf{G} = I + \mathsf{H}, \qquad \text{where } \mathsf{H}_{\sigma, \tau} =
        \begin{cases}
            0, & \text{if } \sigma = \tau\\
            d^{-\abs{\sigma^{-1}\tau}} & \text{otherwise}
        \end{cases}
    \end{equation}
    The closeness of $d^{-2t}\mathsf{G}$ and hence $d^{2t} \Wmat$ to the identity can be quantified in various ways (e.g. \cite{harrow2024orthogonality} and \cite{brandao2016local}). One way to do so is the following. Let $K_{2t} = \binom{2t}{2}$. The number of permutations of transposition length $r$ is trivially at most $K_{2t}^r$. We can therefore bound the operator norm of $\mathsf{H}$ as follows:
    \begin{equation}
        \norm{\mathsf{H}}_{\text{op}} \leq \sum_{\pi \neq e}d^{-\abs{\pi}} \leq \sum_{r \geq 1} \biggl(\frac{K_{2t}}{d}\biggr)^r = \frac{K_{2t}}{d-K_{2t}}.
    \end{equation}
    Under the lemma's assumption $d \geq 4K_{2t}$, the above is bounded by 1/3. Now by a standard Neumann series bound,
    \begin{equation}
        \opnorm{d^{2t} \Wmat - I} \leq \frac{\opnorm{\mathsf{H}}}{1-\opnorm{\mathsf{H}}} \leq \frac{K_{2t}}{d-2K_{2t}} \leq \frac{4t^2}{d}.
    \end{equation}
\end{proof}
The next lemma bounds the operator norm of the matrix $\Pmat$ that encodes the entanglement-structure dependence via the Schmidt coefficients, showing that the dependence can be expressed in terms of the purity $P_2(\lambda)$.
\begin{lemma}\label{lem:schmidt_dep}
    (Entanglement spectrum dependence via purity). If $2t\sqrt{P_2(\lambda)}\leq 1/2$, then
    \begin{equation}
        \opnorm{\Pmat} \leq 1 + \frac{4t^2 P_2(\lambda)}{1-2t\sqrt{P_2(\lambda)}}\leq 2.
    \end{equation}
\end{lemma}
\begin{proof}
    Note that reach row and column of $\Pmat$ are permutations of each other, where each element is a polynomial $p_{\pi}(\lambda)$ of Schmidt coefficients, as defined in \lem{fp_bilinear}, for $\pi \in S_{2t}$. Therefore
    \begin{equation}
        \opnorm{\Pmat} \leq \sum_{\pi \in S_{2t}}p_{\pi}(\lambda)
    \end{equation}
    A nontrivial cycle of $\pi$ has length at least 2. For cycle length $j \geq 2$, using the monotonicity of $l_p$ norms gives
    \begin{equation}
        p_{j}(\lambda) = \sum_{a}\lambda_a^j \leq \biggl( \sum_{a}\lambda_a^2 \biggr)^{j/2} = P_2(\lambda)^{j/2} 
    \end{equation}
    So for a permutation $\pi$ of support size $s$, this gives $p_{\pi}(\lambda) \leq P_2(\lambda)^{s/2}$. There are no more than $(2t)^s$ permutations of support size $s$ in $S_{2t}$, so
    \begin{align}
         \opnorm{\Pmat} &\leq \sum_{\pi \in S_{2t}}p_{\pi}(\lambda)\\
         &\leq 1 + \sum_{s \geq 2} (2t\sqrt{P_2(\lambda)})^s\\
         &\leq 1 + \frac{4t^2 P_2(\lambda)}{1-2t\sqrt{P_2(\lambda)}}\\
         &\leq 2
    \end{align}
    where we have used the lemma's assumption that $2t\sqrt{P_2(\lambda)} \leq 1/2$.
\end{proof}

Before proving the main theorem, we will also need some lemmas about the expected trace moments of $W$, $\mathbb{E}[\tr(W^p)]$ as well its fluctuations, in the finite-dimensional regime. The next few lemmas deal with this, and draw upon techniques from \cite{Chen_2024_gue}. For the sake of easy comparison, in these lemmas we use similar notation to \cite{Chen_2024_gue}, and in particular use $N$ rather than $d$ to refer to the matrix dimension. To deal with the finite-$N$ regime, \cite{Chen_2024_gue} develops a version of the polynomial method (which in the quantum information literature usually appears in the context of query lower bounds) to upper bound expected trace moments. They prove the following:
\begin{equation}
    \abs{\EE_{W}(\ntr{N}(W^p))} \leq \bigO\biggl(\frac{p^{(15/4)}}{\sqrt{N}}\biggr) + \EE_{D_1,D_2}\biggl[p\bigl(\abs{\ntr{N}(D_1)} + \abs{\ntr{N}(D_2)} + \abs{\ntr{N}(D_1)\ntr{N}(D_2)} \bigr)\biggr].
\end{equation}
However, as will become clear in the proof of \thm{gue_main}, the $1/(\sqrt{N})$-dependence above does not suffice for our purpose; we need a stronger bound that scales as $1/N$. Below, we adapt the method of \cite{Chen_2024_gue}, using many useful results that they prove, but also modifying their polynomial method argument to improve the dependence on $N$. 

\cite{Chen_2024_gue} also proves concentration inequalities, using existing techniques, that control the fluctuation of $\ntr{N}(e^{-iG\theta})$ and $\ntr{N}(W^p)$ about their respective means. These are fundamentally based on the following concentration inequality for an $L$-Lipschitz function $f$ of a vector of standard normal random variables, $\vec{g}$ \cite{boucheron2013concentration}:
\begin{equation}
    \text{Pr}\biggl[\abs{f(\vec{g}) - \EE f(\vec{g)}} \geq \delta\biggr] \leq \exp\biggl(-\frac{\delta^2}{2L^2}\biggr)
\end{equation}

In \cite{Chen_2024_gue}'s trace moment concentration inequalities, the $N$-dependence comes from the Lipschitz constant of the normalized trace moments scaling as $\mathcal{O}(\frac{1}{\sqrt{N}})$. Once again we require a stronger dependence on $N$, so instead of using the operator-norm-based approach of \cite{Chen_2024_gue} to compute the Lipschitz constant, we instead use Duhamel's formula and the Hilbert-Schmidt norm (also standard techniques) to obtain a tighter Lipschitz constant scaling as $\mathcal{O}(\frac{1}{N})$ for our functions of interest.

First, consider the expected trace moments of $W$, which is the analog of Lemma IV. 3 of \cite{Chen_2024_full}. 

\begin{lemma}\label{lem:EW_bound}
    For a unitary ensemble of $N$-dimensional matrices $W$ that is the product of two unitarily invariant random matrices,
    $$ W \sim {UD_1\Udg VD_2 \Vdg}$$
    where $U, V$ are independently Haar-random and $D_1, D_2$ are random unitaries such that each $D_i$ satisfies the following condition on its normalized trace moments,
    $$ \sum_{k=1}^{p}\abs{\ntr{N}(D_i^k)} \leq 1/4.$$
    If the dimension $N \geq C_L(p+1)^4$ for some constant $C_L$, the normalized expected $p^{\text{th}}$ trace moment is bounded as follows:
    $$ \abs{\EE_{W}(\ntr{N}(W^p))} \leq C\biggl(\frac{(p+1)^8}{N}\biggr) + \EE_{D_1,D_2}p\bigl(\abs{\ntr{N}(D_1)} + \abs{\ntr{N}(D_2)} + \abs{\ntr{N}(D_1)\ntr{N}(D_2)} \bigr)$$ 
    where $C$ is a constant.
\end{lemma}
\begin{proof}
    First, we provide a high-level outline of the proof strategy, which is based on the strategy of \cite{Chen_2024_full}'s Lemma IV.3. It consists of several ingredients and finite-$N$ random matrix techniques. A number of these ingredients can be imported from \cite{Chen_2024_gue}, so we sketch them here for completeness, but refer the reader to \cite{Chen_2024_gue} for details. The key step for our purposes is the polynomial method, which we describe in detail below.

    The strategy is as follows. As noted in \cite{Chen_2024_gue}, for a given $N$, one can in principle compute $\EE_{W}(\ntr{N}(W^p))$ by explicitly using the Weingarten calculus and expanding this expression as a sum of terms. However, due to the factorial scaling of the number of terms ($\bigO(p!)$ even at leading order in $N$), naive bounds do not suffice, as they do not capture the cancellations among various terms in the Weingarten expansion. To get around the combinatorial intractability of tracking these cancellations, \cite{Chen_2024_gue} use the fact that the Weingarten expansion of $\EE_{U,V}(\ntr{N}(W^p))$ gives a low-degree rational function of $1/N$, whose $N \to \infty$ limit can be understood (in the traceless case where $\tr(D_1) = \tr(D_2) = 0$, $\lim_{N \to \infty} \EE_{U,V}(\ntr{N}(W^p))$ is a well-known free probability result \cite{Chen_2024_gue}). Combined with a priori leading-order bounds for a discrete set of finite dimensions $N$, a Markov-brothers-like inequality for rational functions can be used to interpolate a more general finite-$N$ bound.
    
    An important subtlety in applying this procedure is that the coefficients appearing in the rational function are trace moments of $D_1$ and $D_2$, so only $U, V$ are averaged over, while $D_1,D_2$ must be kept fixed. Therefore, to apply a polynomial-method-like argument, one needs a family of matrices $D_1,D_2$ of different dimensions $N$ for which $\ntr{N}(D_1), \ntr{N}(D_2)$ are artificially kept fixed until the very end. This is discussed in detail in \cite{Chen_2024_gue}. The key point is that this requires solving a \textit{moment problem}: for a fixed normalized trace moment $\alpha_q$, finding a series of diagonal matrices $D_i,N$ of different dimensions $N$ whose $q^{th}$ normalized trace moments $\ntr{N}(D_i^q)$ equal $\alpha_q$ for all $N$. \cite{Chen_2024_gue} solve this moment problem under the condition $\sum_{k=1}^{p}\abs{\ntr{N}(D_i^k)} < 1/4$ in the lemma statement. Their solution to the moment problem can be largely treated as a black-box input for the rest of our proof. 

    We now get to the heart of the proof of this lemma, which is the polynomial method. Define $F_{p,D_1,D_2}(N) = \EE_{U,V}(\ntr{N}(W^p)) = \EE_{U,V}(\ntr{N}[(UD_1\Udg VD_2 \Vdg)^p])$, so that $\EE_{W}(\ntr{N}(W^p)) = \EE_{D_1,D_2}(F_{p,D_1,D_2}(N))$. Writing out the Weingarten expansion and inspecting the structure of index contractions, as we did in the proof of \lem{fp_bilinear}, one can see that $F_{p,D_1,D_2}(N)$ is a rational function, and that the dependence on $D_1$ and $D_2$ in the numerator appears via traces of products, i.e. trace moments $\tr(D_i^q)$ for $q \leq p$, where the $D_i$ matrices are contracted according to the permutations indexing each summand. The Weingarten functions $Wg_N$ have the form \cite{Collins_2022}:
    \begin{equation}
        Wg_N(\pi) = \frac{1}{(p!)^2}\sum_{\lambda \vdash p} \frac{(f^{\lambda})^2\chi^{\lambda}(\pi)}{s_{\lambda,N}(1)}
    \end{equation} 
    where the denominator $s_{\lambda,N}(1) = \prod_{(i,j) \in \lambda}\frac{N+j-i}{h_{ij}}$. Due to the Schur polynomials appearing in the denominator, each Weingarten function has the same set of poles, $\{-(p-1),\dots,(p-1)\}$, and the maximum multiplicity of each pole is $p$. Hence we can create the following common denominator for all the summands,
    \begin{equation}
        Q_p(N) \coloneq N^p\prod_{j=1}^{p-1}(N^2-j^2)^p,
    \end{equation}
    by multiplying the numerator summands with additional factors of $(N+x)$ for $x \in \{-(p-1),\dots,(p-1)\}$. Denote the degree of $Q_p(N)$ by $M$, which is $M \coloneq p(2p-1)$. The function $F_{p,D_1,D_2}(N)$ can be expressed in the form
    \begin{equation}
        F_{p,D_1,D_2}(N) = \frac{P_0(N)}{Q_p(N)}
    \end{equation}
    where the polynomial numerator $P_0(N)$ has degree at most $M$, since the function is bounded in the $N \to \infty$ limit \cite{Chen_2024_gue}.

    Now, to apply the polynomial method in the interval $[0,1]$, we change variables to $x = L/N$, so that $N \to \infty$ corresponds to $x = 0$. Here $L$ can be chosen as $C_L(p+1)^4$ for some constant $C_L$, and we correspondingly impose the condition $N \geq C_L(p+1)^4$, for reasons that will become clear shortly. By \cite{Chen_2024_gue}'s solution to the moment problem, we know that for every integer $N \geq 48p^{7/2}$ (and therefore in our range $N \geq C_L(p+1)^4$, with $C_L$ chosen appropriately), there exist $N$-dimensional unitaries $D_1, D_2$ such that $F_{p,D_1,D_2}(N) = \EE_{U,V}(\ntr{N}[(UD_1\Udg VD_2 \Vdg)^p])$. Since $F_{p,D_1,D_2}(N)$ is a normalized trace moment of a unitary at these values of $N$, it must be bounded by 1. We will use this fact to bound $F_{p,D_1,D_2}(L/x)$ in the entire interval $[0,1]$.

    First, we rewrite $F_{p,D_1,D_2}(L/x)$ in a more convenient form. Let $h(x) = F_{p,D_1,D_2}(L/x) = P_0(L/x)/Q_p(L/x).$ Multiplying the numerator and denominator by $x^M/L^M$ gives
    \begin{equation}
        h(x) = \frac{P(x)}{R(x)},
    \end{equation}
    where the numerator $P(x)$ has degree $M$ and the denominator $R(x)$ is
    \begin{align}
        R(x) = \prod_{j=1}^{p-1}\biggl(1-\frac{j^2x^2}{L^2}\biggr)^p.
    \end{align}
    The goal is to bound $\abs{F_{p,D_1,D_2}(N) - F_{p,D_1,D_2}(\infty)}$ by bounding the derivative of $h(x)$ in the interval $[0,1]$, and using the known value of $\abs{F_{p,D_1,D_2}(\infty)}$ to obtain a bound on $\abs{F_{p,D_1,D_2}(N)}$. In rest of this proof, we use the notation $\norm{f(x)}_{\infty}$ to denote the supremum of $\abs{f(x)}$ in [0,1]. To begin bounding $\abs{h'(x)}$, apply the quotient rule to $h(x)$ and re-arrange to obtain
    \begin{equation}\label{eq:hprime}
        h'(x) = \frac{P'(x)}{R(x)} - h(x)\frac{R'(x)}{R(x)}.
    \end{equation}
    We will bound each term separately.\\
    \textit{Bounding the first term in \eq{hprime}.} For the first term, we will upper bound the numerator and lower bound the denominator. First consider the numerator, $P'(x)$. Since the degree of $P(x)$ is $M$, the Markov brothers' inequality \cite{markov1889mendeleev} in the interval [0,1] gives 
    \begin{equation}\label{eq:markov_bros_p(x)}
        \norm{P'(x)}_{\infty} \leq 2M^2 \norm{P(x)}_{\infty}
    \end{equation} 
    To understand how right-hand side scales, we need a bound on $\norm{P(x)}_{\infty}$. To obtain such a bound, note that by \cite{Chen_2024_gue}'s solution to the moment problem, as discussed above, $\abs{F_{p,D_1,D_2}(x)} \leq 1$ on the following grid of points: $\mathcal{G}_L \coloneq \{L/N: N \geq L \}$. The distance between neighboring points on the grid $\{0\} \cup \mathcal{G}_L$ is bounded by $1/L$ when $N \geq L$:
    \begin{equation}
        \frac{L}{N} - \frac{L}{N+1} = \frac{L}{N(N+1)} \leq \frac{1}{L}
    \end{equation}
    This immediately allows us to bound the maximum variation of $\abs{P(x)}$ between any $x \in [0,1]$ and its nearest grid point by $\norm{P'(x)}_{\infty}/L$. It follows that $\norm{P(x)}_{\infty}$ is bounded by:
    \begin{equation}
        \norm{P(x)}_{\infty} \leq 1 + \frac{\norm{P'(x)}_{\infty}}{L} \leq 1 + \frac{2M^2\norm{P(x)}_{\infty}}{L}
    \end{equation}
    Since $M = \bigO(p^2)$, we have chosen $L = C_L(p+1)^4 = \Omega(p^4)$ to make their ratio $\bigO(1)$. For concreteness, assume $C_L$ is chosen such that $2M^2/L \leq 1/8$. Then the above inequality gives $\norm{P(x)}_{\infty} \leq 8/7$. Inserting this into the right-hand side of \eq{markov_bros_p(x)} and using $M \leq 2p^2$ gives
    \begin{equation}
        \norm{P'(x)}_{\infty} \leq c_P\; p^4
    \end{equation}
    for a constant $c$. Next, consider the denominator $R(x)$. The functional form of $R(x)$ immediately implies that $\abs{R(x)} \leq 1$ in $[0,1]$. We can also lower bound $\abs{R(x)}$ in this interval using the fact that for $0 \leq z_i \leq 1$:
    \begin{equation}
        \prod_{i=1}^{n}(1-z_i) \geq 1 - \sum_{i}^{n}z_i
    \end{equation}
    Since each factor of $(1-\frac{j^2x^2}{L^2})$ occurs $p$ times, this gives
    \begin{equation}
        R(x) \geq 1 - p\sum_{j=1}^{p-1}\frac{j^2x^2}{L^2}
    \end{equation}
    The second term on the right-hand side is
    \begin{equation}
        \frac{px^2}{L^2}\sum_{j=1}^{p-1}j^2 \leq \frac{p}{L^2}\frac{(p-1)p(2p-1)}{6} \leq c_R
    \end{equation}
    for constant $c_R \in (0,1)$. Therefore
    \begin{equation}
        0 < c_R \leq R(x) \leq 1
    \end{equation}
    So the first term in \eq{hprime} is bounded by $\bigO(p^4)$:
    \begin{equation}\label{eq:hprime_bound_pt1}
        \norm{\frac{P'(x)}{R(x)}}_{\infty} \leq \frac{c_P}{c_R}p^4
    \end{equation}
    \textit{Bounding the second term in \eq{hprime}}. Writing out the second term explicitly and using the fact that $x \in [0,1]$ gives
    \begin{align}
        \abs{\frac{R'(x)}{R(x)}} &= 2px\sum_{j=1}^{p-1}\frac{j^2}{L^2 - j^2x^2}\\
        &\leq \frac{2px\sum_{j=1}^{p-1}j^2}{L^2 - (p-1)^2}\\
        &\leq 1.\label{eq:hprime_bound_pt2}
    \end{align}
    Furthermore, the bounds on $P(x)$ and $R(x)$ imply that $\norm{h(x)}_{\infty} \leq c_h = \bigO(1)$. Combining this with \eq{hprime_bound_pt1} and \eq{hprime_bound_pt2} gives our desired bound on $h'(x)$:
    \begin{equation}
        \norm{h'(x)}_{\infty} \leq c_{h'}p^4.
    \end{equation}
    Now we are ready to bound $\abs{F_{p,D_1,D_2}(N) - F_{p,D_1,D_2}(\infty)}$:
    \begin{align}
        \abs{F_{p,D_1,D_2}(N) - F_{p,D_1,D_2}(\infty)} &= \abs{h(L/N) - h(0)}\\
        &\leq \norm{h'(x)}_{\infty} \frac{L}{N}\\
        &\leq C\biggl(\frac{(p+1)^8}{N}\biggr)\label{eq:f_diff_bound}
    \end{align}
    for a constant $C$.
    The last ingredient we need is the following result proved in Lemma VII.9 of \cite{Chen_2024_full}:
    \begin{equation}
        \lim_{N \to \infty} \abs{F_{p,D_1,D_2}(N)} \leq p\bigl(\abs{\ntr{N}(D_1)} + \abs{\ntr{N}(D_2)} + \abs{\ntr{N}(D_1)\ntr{N}(D_2)} \bigr)
    \end{equation}
    Finally, since $\EE_{W}(\ntr{N}(W^p)) = \EE_{D_1,D_2}(F_{p,D_1,D_2}(N))$, and the leading order term coming from \eq{f_diff_bound} does not depend on $D_1, D_2$, we can put everything together to obtain the desired result:
    \begin{equation}
        \abs{\EE_{W}(\ntr{N}(W^p))} \leq C\biggl(\frac{(p+1)^8}{N}\biggr) + \EE_{D_1,D_2}\biggl[p\bigl(\abs{\ntr{N}(D_1)} + \abs{\ntr{N}(D_2)} + \abs{\ntr{N}(D_1)\ntr{N}(D_2)} \bigr)\biggr].
    \end{equation}
\end{proof}

Next, we move on to Gaussian concentration for single exponentiated GUE trace moments.
\begin{lemma}\label{lem:single_g_conc}
    If $G$ is an $N$-dimensional matrix sampled from the Gaussian Unitary Ensemble, then
    $$\text{Pr}\biggl[\abs{\ntr{N}(e^{-iG\theta}) - \EE\ntr{N}(e^{-iG\theta})} \geq \delta \biggr] \leq 2\exp\biggl(-\frac{\delta^2 N^2}{4\theta^2}\biggr)$$
\end{lemma}
\begin{proof}
    The desired statement is based on the following concentration inequality from \cite{boucheron2013concentration}. For a vector $\vec{g}$ such that each component $g_i$ is a normalized real Gaussian variable, $g_i \sim \mathcal{N}(0,1)$, and an $L$-Lipschitz function $f$,
    \begin{equation}\label{eq:gauss_conc_blm}
        \text{Pr}\biggl[\abs{f(\vec{g}) - \EE f(\vec{g)}} \geq \delta\biggr] \leq \exp\biggl(-\frac{\delta^2}{2L^2}\biggr)
    \end{equation}

    Let $A = e^{-iG\theta}$ for N-dimensional $G$ sampled from the GUE. We will need to vectorize $A$ to apply an inequality of the above form. To do so, expand $A$ in an orthonormal basis of Hermitian matrices $H_i$, such that
    \begin{equation}
        G = \sum_{j=1}^{N^2} \frac{g_j}{\sqrt{N}}H_j
    \end{equation}
    where each $g_j \sim \mathcal{N}(0,1)$, and the $H_j$ matrices are orthonormal in the Hilbert-Schmidt norm:
    \begin{equation}
        \tr(H_jH_k) = \delta_{jk}
    \end{equation}
    Let $E_{jk}$ denote a matrix whose elements are $\delta_{jk}$, i.e. all elements are $0$ except the entry $(j,k)$, which is $1$. An explicit basis satisfying the required conditions is given by matrices of the form $E_{jj}$, $(E_{jk} + E_{kj})/\sqrt{2}$, and $i(E_{jk} - E_{kj})/\sqrt{2}$ for $j < k$ ranging from $1$ to $N^2$. There are $N^2$ basis elements because $G \sim$ GUE consists of $N^2$ independent real $g_i \sim \mathcal{N}(0,1)$, coming from the $N$ independent real diagonal elements and $N(N-1)/2$ independent complex off-diagonal elements.

    The function for which we desire a concentration inequality is the normalized trace,
    \begin{equation}
        f(\vec{g}) = \ntr{N}(A(\vec{g})) = \ntr{N}(e^{-iG\theta})
    \end{equation}

    To find a Lipschitz constant for $f$, we will upper bound the 2-norm of its gradient. To do so, we first use Duhamel's formula for a differentiable matrix-valued function $M(s)$ \cite{higham2008functions}:
    \begin{equation}
        \frac{d}{ds}e^{M(s)} = \int_{0}^{1}dr\; e^{(1-r)M(s)}M'(s)e^{rM(s)}
    \end{equation}
    By our basis expansion, we have $\partial_jG = \frac{\partial G}{\partial g_j} = \frac{H_j}{\sqrt{N}}$, so Duhamel's formula applied to $(-i\theta G)$ gives
    \begin{equation}
        \partial_je^{-i\theta G} = -\frac{i\theta}{\sqrt{N}}\int_{0}^{1}dr\; e^{-i\theta(1-r)G}H_je^{-i\theta r G}
    \end{equation}
    So $\partial_j f(\vec{g})$ is given by
    \begin{equation}
        \partial_j f(\vec{g}) = -\frac{i\theta}{N\sqrt{N}}\int_{0}^{1}dr\; \tr\biggl[e^{-i\theta(1-r)G}H_je^{-i\theta r G}\biggr]
    \end{equation}
    By cyclicity of trace, the integrand is $\tr[H_je^{-i\theta G}] = \tr[H_jA]$, which is independent of the integration variable $r$, and the resulting expression is
    \begin{equation}
        \partial_j f(\vec{g}) = -\frac{i\theta}{N\sqrt{N}} \tr(H_je^{-i\theta G}).
    \end{equation}
    Hence the squared norm of the gradient $\grad_{\vec{g}}f$ is 
    \begin{equation}
        \norm{\grad_{\vec{g}}f}_2^2 = \frac{\theta^2}{N^{3}}\sum_{i=1}^{N^2}\abs{\tr(H_jA)}^2
    \end{equation}
    Since the summands above are just the modulus-squared Hilbert-Schmidt inner products of $A$ with the basis elements $H_j$, the sum evaluates to
    \begin{equation}
        \sum_{i=1}^{N^2}\abs{\tr(H_jA)}^2 = \tr(A^{\dagger}A) = \tr(\mathbf{I}) = N
    \end{equation}
    by the unitarity of $A$. Hence $\norm{\grad_{\vec{g}}f}_2^2 \leq \theta^2/N^2$, which gives us a Lipschitz constant for $f(\vec{g})$:
    \begin{equation}
        L = \frac{\abs{\theta}}{N}
    \end{equation}
    whose $N$-dependence is $\frac{1}{N}$ rather than $\frac{1}{\sqrt{N}}$.
    Since our function $f(\vec{g})$ is complex-valued, we use the fact that $\abs{f-\EE f} > \delta$ implies that the deviation of either the real or imaginary component of $f$ from its respective mean is at least $\delta/\sqrt{2}$. Taking a union bound and applying \eq{gauss_conc_blm} then gives, for our function $f(\vec{g}) = \ntr{N}(e^{-iG\theta})$,
    \begin{equation}
        \text{Pr}\biggl[\abs{\ntr{N}(e^{-iG\theta}) - \EE\ntr{N}(e^{-iG\theta})} \geq \delta \biggr] \leq 2\exp\biggl(-\frac{\delta^2 N^2}{4\theta^2}\biggr)
    \end{equation}
\end{proof}
Now we consider the concentration of trace moments of products of independent, exponentiated GUE samples.
\begin{lemma}\label{lem:prod_g_conc}
    If $G_1, G_2 \overset{\text{i.i.d.}}{\sim}$ Gaussian Unitary Ensemble are $N$-dimensional, and $W = e^{-i\theta G_1}e^{-i\theta G_2}$, then
    $$ \text{Pr}\biggl[\abs{\ntr{N}(W^p) - \EE\ntr{N}(W^p)} \geq \delta \biggr] \leq 2\exp\biggl(-\frac{\delta^2 N^2}{8p^2\theta^2}\biggr) $$
\end{lemma}
\begin{proof}
    The proof is similar to that of \lem{single_g_conc}. With $U_1 = e^{-i\theta G_1}$ and $U_2 = e^{-i\theta G_2}$, let $f(\vec{g}_1,\vec{g}_2) = \ntr{N}(W^p) = \ntr{N}((U_1 U_2)^p)$. Now $f$ is a function of $2N^2$ variables, namely the $N$-dimensional vector $\vec{g}_1$ representing $G_1$ and the $N$-dimensional vector $\vec{g}_2$ representing $G_2$. We will denote derivatives with respect to components of the first and second vector by $\partial_{1,j}$ and $\partial_{2,j}$ respectively. By the product rule, the derivative of $W$ with respect to any of the components is
    \begin{equation}
        \partial W^p = \sum_{r=0}^{p-1}W^r(\partial W)W^{p-1-r}
    \end{equation}
    The trace of each summand is the same, by cyclicity of trace:
    \begin{equation}
        \tr(W^r(\partial W)W^{p-1-r}) = \tr((\partial W) W^{p-1})
    \end{equation}
    Hence the derivative of our function $f(\vec{g_1}.\vec{g}_2)$ with respect to any of the variables is
    \begin{equation}
        \partial f(\vec{g_1},\vec{g_2}) = \frac{p}{N}\tr((\partial W)W^{p-1})
    \end{equation}
    For any component of $\vec{g_1}$, the $(\partial W)$ term is $\partial_{1,j}W = (\partial_{1,j} U_1)U_2$. Plugging this into Duhamel's formula gives
    \begin{equation}
        \partial_{1,j}f(\vec{g_1},\vec{g_2}) = -\frac{ip\theta}{N\sqrt{N}}\int_0^1 dr \; \tr(H_j A_{1,r})
    \end{equation}
    where the matrix $A_{1,r}$ in the integrand is defined as
    \begin{equation}
        A_{1,r} \coloneq e^{-ir \theta G_1}U_2W^{p-1}e^{-i\theta(1-r)G_1}
    \end{equation}
    Summing the modulus-squared of all the $\partial_{1,j}f$ terms gives 
    \begin{equation}
        \sum_{j=1}^{N^2}\abs{\partial_{1,j}f}^2 = \frac{p^2\theta^2}{N^3}\sum_{j=1}^{N^2}\abs{\int_0^1dr \; \tr(H_jA_{1,r})}^2
    \end{equation}
    Using Jensen's inequality with respect to the uniform measure on $[0,1]$ to upper bound the right hand side, and interchanging the sum and the integral, we get
    \begin{equation}
        \sum_{j=1}^{N^2}\abs{\partial_{1,j}f}^2 \leq \frac{p^2\theta^2}{N^3}\int_0^1dr \; \sum_{j=1}^{N^2}\abs{\tr(H_jA_{1,r})}^2
    \end{equation}
    As in the proof of \lem{single_g_conc}, we recognize that the sum is computing the squared Hilbert-Schmidt norm of $A_{1,r}$, and since $A_{1,r}$ is unitary (being a product of unitaries), this evaluates to $\tr{\mathbf{I}} = N$. By analogous reasoning about derivatives with respect to components of $\vec{g_2}$, we obtain the following bound on the gradient of $f(\vec{g_1}, \vec{g_2})$ with respect to the combined vector $(\vec{g_1}, \vec{g_2})$:
    \begin{equation}
        \norm{\grad f}_2^2 \leq \frac{2p^2\theta^2}{N^{2}}
    \end{equation}
    which gives us a Lipschitz constant $L = \sqrt{2}p\theta/N$. The rest of the proof proceeds analogously to that of \lem{single_g_conc}, yielding the desired concentration inequality:
    \begin{equation}
        \text{Pr}\biggl[\abs{\ntr{N}(W^p) - \EE\ntr{N}(W^p)} \geq \delta \biggr] \leq 2\exp\biggl(-\frac{\delta^2 N^2}{8p^2\theta^2}\biggr)
    \end{equation}
\end{proof}
For the main theorem, we are interested in the behavior of the GUE evolution at certain special times, determined by roots of a Bessel function. So in the next lemma, we bound $\abs{\EE (\ntr{N}(W^p))}$ for the case where $W = e^{-i\theta_r G_1}e^{-i\theta_r G_2}$, where $2\theta_r$ is one of these roots (above a minimum threshold). There are infinitely many such roots \cite{Chen_2024_gue}. Although this may appear to be a special case of \lem{EW_bound}, specializing to Bessel root times allows us to explicitly control the second term in the bound of \lem{EW_bound} (which depends on the first trace moments of $G_1$ and $G_2$). Additionally, while \lem{EW_bound} is conditional on the first $p$ trace moments being sufficiently small, we use Gaussian concentration to get an unconditional bound, which will be used to prove the main theorem.
\begin{lemma}\label{lem:EW_roots}
    Let $J_1(x)$ be the first Bessel function of the first kind, and let $2\theta_r$ be a root of $J_1(x)$. For $N$-dimensional $G_1, G_2 \overset{\text{i.i.d.}}{\sim} \text{GUE}$ and $W = e^{-i\theta_r G_1}e^{-i\theta_r G_2}$, the following bound holds for $\theta_r > (72)^{1/3}$ and $N \geq c_{
    \theta_r}(p+1)^4$:
    $$ \abs{\EE_{W}(\ntr{N}(W^p))} \leq C_{\theta_r}\biggl(\frac{(p+1)^8}{N}\biggr)$$
    where $C_{\theta_r}$ and $c_{
    \theta_r}$ are constants that depend on $\theta_r$.
\end{lemma}
\begin{proof}
    Let the diagonal eigenvalue matrices of $e^{-i\theta G_1}$ and $e^{-i\theta G_2}$ be $D_1$ and $D_2$ respectively, where $\theta$ is the evolution time. Recall that the bound on $\abs{\EE_{W}(\ntr{N}(W^p))}$ in \lem{EW_bound}, proved by the polynomial method, required the following condition on the normalized trace moments of each $D_i$ for $i = 1,2$:
    \begin{equation}\label{eq:tm_condition}
        \sum_{k=1}^{p}\abs{\ntr{N}(D_i^k)} \leq 1/4.
    \end{equation}
    
    For this lemma, we wish to prove an unconditional bound. We do this by conditioning on whether or not the above trace moment condition is satisfied, and using the law of total expectation. On the event that the moment condition fails, we use Gaussian concentration to bound the resulting contribution. When the moment condition satisfied, the fact that the evolution time $\theta_r$ is related to a Bessel root allows us to control the second term that appears in the bound in \lem{EW_bound}, as we will see below.
    
    We start by upper bounding the left-hand side of \eq{tm_condition} using the triangle inequality, and identifying when the resulting expression is bounded by 1/4. Let the evolution time be some $\theta$, without the Bessel root condition; we will impose that condition later on. For now, we want to know when the following bound is satisfied:
    \begin{align}\label{eq:tm_expand}
        &\sum_{k=1}^{p}\abs{\ntr{N}(D_i^k)}\\
        &\leq \underbrace{\sum_{k=1}^{p} \abs{\frac{J_1(2k\theta)}{k\theta}}}_{\text{Term I}} + \underbrace{\sum_{k=1}^{p} \abs{\EE \ntr{N}(D_i^k) - \frac{J_1(2k\theta)}{k\theta}}}_{\text{Term II}} + \underbrace{\sum_{k=1}^{p} \abs{\ntr{N}(D_i^k) - \EE \ntr{N}(D_i^k)}}_{\text{Term III}}\\
        &\leq \frac{1}{4}.
    \end{align}
     This expansion is motivated by the fact that in the $N \to \infty$ limit, the expected normalized trace moments are \cite{Chen_2024_gue}:
     \begin{equation}
         \lim_{N \to \infty} \EE_{G \sim GUE} \ntr{N}(e^{-iG\theta}) = \frac{J_1(2\theta)}{\theta}
     \end{equation}
    where $J_1$ is the first Bessel function of the first kind. The finite-$N$ deviation from this value is controlled, which we will use below.
    
    Consider each of the three terms in \eq{tm_expand} in turn.
    
    For Term I, we use the following bound on a sum of $J_1$ Bessel functions, proved in \cite{Chen_2024_gue}:
    \begin{equation}
        \sum_{q=1}^{p} \abs{\frac{J_1(2q\theta)}{q\theta}} < \frac{3}{\sqrt{2\theta^3}}
    \end{equation}
    Choosing $\theta > (72)^{1/3}$ ensures that Term I $< 1/4$. Notice that for Term I, we want the inequality to be strict, so that there is an ``error budget'' for the other two terms. Let the error budget be $\eta > 0$, so Term I $\leq 1/4 - \eta$. Now we would like each of Term II and Term III to be $\leq \eta/2$.
    
    For Term II, we use the following fact from \cite{Chen_2024_gue} about the expected finite-$N$ trace moment of an exponentiated GUE matrix:
    \begin{equation}\label{eq:bessel_deviation}
        \abs{\EE \ntr{N}(e^{-iG\theta}) - \frac{J_1(2\theta)}{\theta}}\leq \frac{K_0\theta}{N}
    \end{equation}
    which gives the following bound on Term II:
    \begin{equation}
        \sum_{k=1}^{p} \abs{\EE \ntr{N}(D_i^k) - \frac{J_1(2k\theta)}{k\theta}} \leq \frac{K_0\theta p(p+1)}{2N}
    \end{equation}
    For the right-hand side above to be bounded by $\eta/2$, the dimension $N$ needs to be sufficiently large: $N > K_0\theta p(p+1)/\eta$. Recall that from \lem{EW_bound}, we also require $N \geq C_L(p+1)^4$. So we can choose a sufficiently large constant $c_{\theta}$, such that $N \geq c_{\theta}(p+1)^4$ is sufficiently large for both purposes.

    Now consider Term III. A sufficient condition for the sum to be bounded by $\eta/2$ is for each summand to be bounded by $\eta/(2p)$. Each summand is the absolute deviation of a normalized trace moment of $D_i$ from its mean. So by \lem{single_g_conc} and a union bound, the probability that Term III exceeds $\eta/2$ is
    \begin{equation}\label{eq:term_III_conc}
        \text{Pr}\biggl[\sum_{k=1}^{p} \abs{\ntr{N}(D_i^k) - \EE \ntr{N}(D_i^k)} \geq \eta/2 \biggr] \leq 2p\exp\biggl(-\frac{\eta^2 N^2}{16p^4\theta^2}\biggr)
    \end{equation}
    As we have seen above, choosing $\theta$ and $N$ to be sufficiently large ensures that Terms I and II are always sufficiently small. So whether or not the moment condition for each $D_i$ is satisfied depends on the failure of Term III to be bounded by $\eta/2$. The probability for the moment condition to fail due to either $D_1$ or $D_2$ is, by \eq{term_III_conc} and a union bound,
    \begin{equation}
        \text{Pr}[\text{moment condition fails}] \leq 4p\exp\biggl(-\frac{\eta^2 N^2}{16p^4\theta^2}\biggr)
    \end{equation}
    In the event that the moment condition fails, we can trivially upper bound $\abs{\EE_{W}(\ntr{N}(W^p))} \leq 1$ by unitarity.

    Now consider the event that the moment condition succeeds. In this case, \lem{EW_bound} applies:
    \begin{equation}\label{eq:EWbound_restated}
        \abs{\EE_{W}[\ntr{N}(W^p) | \mathcal{M}]} \leq C\biggl(\frac{(p+1)^8}{N}\biggr) + \EE_{D_1,D_2}\biggl[p\bigl(\abs{\ntr{N}(D_1)} + \abs{\ntr{N}(D_2)} + \abs{\ntr{N}(D_1)\ntr{N}(D_2)}\bigr)\; | \; \mathcal{M} \biggr]
    \end{equation}
    where the expectations on both the left- and right-hand sides above are conditioned on $\mathcal{M}$, which is the condition assumed in \lem{EW_bound}. To control the second term above, we will use the fact that, for each $D_i$,
    \begin{equation}\label{eq:conditional_unconditional}
        \EE_{D_i}\biggl[\bigl(\abs{\ntr{N}(D_i)}\bigr)\; | \; \mathcal{M}\biggr]\text{Pr}[\mathcal{M}] \leq \EE_{D_i}\abs{\ntr{N}(D_i)}
    \end{equation}
    where the expectation on the right-hand-side is unconditional. This follows from the nonnegativity of $\abs{\ntr{N}(D_i)}$ and the law of total expectation.
    
    To use \eq{conditional_unconditional}, we need an upper bound on $\EE_{D_i}\abs{\ntr{N}(D_i)}$, where the absolute value is inside the expectation. By the triangle inequality,
    \begin{equation}\label{eq:trD_bound_expand}
        \EE_{D_i}\abs{\ntr{N}(D_i)} \leq \abs{\EE_{D_i}\ntr{N}(D_i)} + \EE_{D_i}\abs{\ntr{N}(D_i) - \EE \ntr{N}(D_i)}
    \end{equation}
    By \eq{bessel_deviation}, and choosing $\theta = \theta_r$ such that $J_1(2\theta_r) = 0$, the first term is bounded by
    \begin{equation}\label{eq:trD_bound_pt1}
        \abs{\EE_{D_i}\ntr{N}(D_i)} \leq \frac{K_0\theta_r}{N} 
    \end{equation}
    The second term, the expected absolute deviation of the first trace moment, can be bounded using Gaussian concentration, for instance via the layer-cake formula:
    \begin{align}\label{eq:trD_bound_pt2}
        &\EE_{D_i}\abs{\ntr{N}(D_i) - \EE \ntr{N}(D_i)}\\
        &\leq \int_0^{\infty}du\; \text{Pr}\biggl[\abs{\ntr{N}(D_i) - \EE \ntr{N}(D_i)} \geq u \biggr]\\
        &\leq \int_0^{\infty}du\; 2\exp\biggl(-\frac{u^2 N^2}{4\theta_r^2}\biggr)\\
        &\leq \frac{2\theta_r\sqrt{\pi}}{N}
    \end{align}
    By \eq{trD_bound_expand}, \eq{trD_bound_pt1}, and \eq{trD_bound_pt2}, 
    \begin{equation}
        \EE_{D_i}\abs{\ntr{N}(D_i)} \leq \frac{(K_0+2\sqrt{\pi})\theta_r}{N}
    \end{equation}
    So there is some constant $K$ such that the second term in \eq{EWbound_restated} is bounded as
    \begin{align}
        &\EE_{D_1,D_2}p\bigl(\abs{\ntr{N}(D_1)} + \abs{\ntr{N}(D_2)} + \abs{\ntr{N}(D_1)\ntr{N}(D_2)} \bigr)\\
        &\leq \frac{Kp\theta_r}{N},
    \end{align}
    so by \eq{EWbound_restated} and \eq{conditional_unconditional}, when the moment condition is satisfied,
    \begin{equation}
        \abs{\EE_{W}[\ntr{N}(W^p) | \mathcal{M}]\text{Pr}[\mathcal{M}]} \leq C\biggl(\frac{(p+1)^8}{N}\biggr) + \frac{Kp\theta_r}{N}
    \end{equation}
    where in the first term on the right-hand-side we have trivially bounded $\text{Pr}[\mathcal{M}]$ by 1. 
     
     Let $\mathcal{M}$ be the event that the moment condition is satisfied. Putting everything together, using the law of total expectation,
    \begin{align}
    &\abs{\EE_{W}(\ntr{N}(W^p))}\\
    &\leq \abs{\EE_{W}[\ntr{N}(W^p) | \mathcal{M}]\text{Pr}[\mathcal{M}] + \EE_{W}[\ntr{N}(W^p) | \mathcal{M}^c]\text{Pr}[\mathcal{M}^c]}\\
    &\leq C\biggl(\frac{(p+1)^8}{N}\biggr) + \frac{Kp\theta_r}{N} + 4p\exp\biggl(-\frac{\eta^2 N^2}{16p^4\theta_r^2}\biggr)\\
    &\leq C_{\theta_r}\biggl(\frac{(p+1)^8}{N}\biggr)
    \end{align}
    for some constant $C_{\theta_r}$ that depends on $\theta_r$. This proves the statement of the lemma.
\end{proof}
 Finally, we are ready to prove the main theorem.

\begin{proof}[Proof of \cref{thm:gue_main}]
    First, a caveat on notation: in the steps below, we use the symbols $C_{\theta_r}$, $\tilde{C}_{\theta_r} $, and $\tilde{C'}_{\theta_r}$ to denote distinct constants that depend on $\theta_r$, but do not depend on $d$ or $t$. 
    
    Recall from \lem{fp_bilinear} that $\fpl(D,E) =  a^{T}(D)\; \Pmat\; a(E)$. Using the lemmas proved above, we want to express $\fpl(D,E)$ in terms of $\tilde{u}(D)\Pmat \tilde{u}(E)$, which can be computed explicitly, plus a bounded error. First, let us compute $\tilde{u}(D)\Pmat \tilde{u}(E)$. Since the $\tilde{u}$ vectors are $1$ for perfectly paired permutations and 0 elsewhere, 
    \begin{equation}\label{eq:Pmat_eval}
        \tilde{u}(D)\Pmat \tilde{u}(E) = \sum_{\sigma, \alpha \in \mathcal{P}_t} p_{\sigma\alpha} (\lambda)
    \end{equation}
    The net effect of composing two perfectly-pairing permutations of $S_{2t}$ is that the unprimed indices are permuted among themselves and the primed indices are permuted among themselves. One can check that the effect of such a permutation can be equivalently described in terms of a pair of permutations $\pi, \pi' \in S_t$ rather than $S_{2t}$, such that the cycle structure of the permutations on the two sets of indices is the same. Since the $p_{\pi}(\lambda)$ polynomials only depend on the cycle type of the argument $\pi$, this allows us to express the right-hand side of \eq{Pmat_eval} as 
    \begin{equation}
        \sum_{\sigma, \alpha \in \mathcal{P}_t} p_{\sigma\alpha} (\lambda) = \sum_{\pi, \pi' \in S_t}p_{\pi'^{-1}\pi}(\lambda)^2
    \end{equation}
    Define $\gamma = \pi'^{-1}\pi$, so we can rewrite the above sum as
    \begin{align}
        &\sum_{\gamma, \pi \in S_t}p_{\gamma}(\lambda)^2\\
        &= t!\sum_{\gamma}p_{\gamma}(\lambda)^2\\
        &\leq t!(1 + 2t^2P_2(\lambda)^2)
    \end{align}
    where the last inequality follows from similar reasoning to that of \lem{schmidt_dep}.
    
    Before using this to bound $\fpl(D,E)$, let us define some notation to keep track of normalization factors. Let:
    \begin{align}
        \mathsf{R} &\coloneq d^{2t}\Wmat - I\\
        v(D) &\coloneq d^{2t}\Wmat u(D) = (I+\mathsf{R})u(D)
    \end{align}
    In terms of the $v(D)$ vectors defined above, 
    \begin{equation}\label{eq:fpl_v}
        \fpl(D,E) = d^{-2t}v(D)^T\Pmat v(E).
    \end{equation}
    
     Recall from \lem{trace_vector} the quantity $B(D) = \max_{1\leq q \leq t}\{1, \abs{\tr(D^q)}\}$, which contains a regular trace, not a normalized trace. $B(D)$ and $B(E)$ will appear in the difference between \eq{fpl_v} and \eq{Pmat_eval} when bounding $\fpl(D,E)$. So to bound the frame potential, we will use the law of total expectation, splitting into two cases: the ``good event'' where $B(D)$ and $B(E)$ are both smaller than some threshold $B_{\theta_r}$, and the ``bad event'' where at least one of them exceeds $B_{\theta_r}$. We will choose the threshold B$_{\theta_r}$ to be
     \begin{equation}\label{eq:B_threshold}
         B_{\theta_r} = \tilde{C'}_{\theta_r}[(t+1)^8 + t^{3/2}\sqrt{\log(d)}]
     \end{equation}
     The reason for this choice will become clear when we compute the probability of the bad event later in the proof.

     In the steps below, we assume we are working with parameters $d, t$ satisfying
    \begin{equation}\label{eq:params_regime}
         \tilde{C}_{\theta_r} \frac{(t+1)^{19}(\log d)}{d} \leq 1
     \end{equation}
     for a constant $\tilde{C}_{\theta_r}$ that is implicitly defined by \eq{delta_*_bound} below. We will see the utility of this condition in the following calculations. We can assume it because when it does not hold, the theorem is already true as stated.\footnote{One can see this by the following argument. By the triangle inequality, $\norm{M_{\mathcal{E}}^{(t)} - M_H^{(t)}}_1 \leq 2$. Suppose that $\tilde{C}_{\theta_r} \frac{(t+1)^{19}(\log d)}{d} \geq 1$. Then, one can directly bound the one-norm distance as follows:
    \begin{align}
        \norm{M_{\mathcal{E}}^{(t)} - M_H^{(t)}}_1 &\leq 2\\
        &\leq 2\biggl[\tilde{C}_{\theta_r} (t+1)^{10}\sqrt{\frac{\log d}{d}}\biggr]\\
        &\leq C_{\theta_r}\biggl[tP_2(\lambda) + (t+1)^{10}\sqrt{\frac{\log d}{d}}\biggr]
    \end{align}
    for a sufficiently large choice of final constant $C_{\theta_r}$.}
     
    First, consider the good event, where $B(D), B(E) \leq B_{\theta_r}$. We want to bound $\fpl(D,E)$ based on its expression in \eq{fpl_v}. 
    
    Define the following expressions:
    \begin{align}\label{eq:alpha_delta_defs}
        \alpha(D) &\coloneq \sqrt{12t}\frac{(2t)^2B(D)^2}{d}\\
        \delta(D) &\coloneq \alpha(D) + \frac{8t^2}{d} = \sqrt{12t}\frac{(2t)^2B(D)^2}{d} + \frac{8t^2}{d}\\
        \delta_* &\coloneq \max\{\delta(D), \delta(E)\}
    \end{align}
    By \eq{alpha_delta_defs}, \eq{B_threshold}, and the fact that we are considering the good event, it follows that
    \begin{equation}\label{eq:delta_*_bound}
        6\delta_* \leq \tilde{C}_{\theta_r} \frac{(t+1)^{19}(\log d)}{d}.
    \end{equation}
    for some constant $\tilde{C}_{\theta_r}$.\footnote{We include a factor of 6 here as it is convenient later, the constant $\tilde{C}_{\theta_r}$ can be chosen sufficiently large to satisfy this.}
    
    By the assumption in \eq{params_regime}, we have $\alpha(D),\alpha(E),\delta_* \leq 1$. One consequence is that the conditions for \lem{trace_vector} are met. By \lem{trace_vector}, we have that $\norm{u(D) - \tilde{u}(D)}_2/\sqrt{t!} \leq \alpha_D$ and therefore $\norm{u(D)}_2/\sqrt{t!} \leq 1 + \alpha_D$. Using \lem{W_identity_approx}, we have that
    \begin{align}\label{eq:v_u_intermediate}
        \frac{\norm{v(D) - \tilde{u}}_2}{\sqrt{t!}} &\leq \alpha(D) + \opnorm{\mathsf{R}}(1+\alpha(D))\\
        &\leq \delta(D) \leq \delta_*.
    \end{align}

    Now we can use these bounds along with that of \lem{schmidt_dep} to bound the approximation error, starting with
    \begin{align}
        &\abs{v(D)^T\Pmat v(E) - \tilde{u}(D)\Pmat \tilde{u}(E)}\\ 
        &\leq \opnorm{\Pmat}(\norm{v(D) - \tilde{u}}_2 \norm{\tilde{u}}_2 + \norm{\tilde{u}}_2\norm{v(E) - \tilde{u}}_2 + \norm{v(D) - \tilde{u}}_2\norm{v(E) - \tilde{u}}_2)\\
        &\leq 2t!(2\delta_* + \delta_*^2) \leq 6t!\delta_*
    \end{align}
    where $\tilde{u} = \tilde{u}(D) = \tilde{u}(E)$ by its definition.

    Combining this with the result of \lem{trace_vector} and the fact that $\fpl(D,E) = d^{-2t}v(D)^T\Pmat v(E)$ gives
    \begin{align}
        \fpl(D,E) &\leq \frac{t!}{d^{2t}}\biggl[ 1 + 2t^2P_2(\lambda)^2 + 6\delta_*\biggr]\\
        &\leq \frac{t!}{d^{2t}}\biggl[1 + 2t^2P_2(\lambda)^2 + \tilde{C}_{\theta_r} \frac{(t+1)^{19}(\log d)}{d}\biggr].
    \end{align}
        
    Since the right-hand-side expression above no longer depends on $D$ and $E$, it is trivial to take its expectation over $D$ and $E$. 

    Next, consider the bad event. We can use the concentration of trace moments to show that the bad event probability is small. For any $q \in [t]$, by the reverse triangle inequality, the proof of \lem{prod_g_conc}, and \lem{EW_roots}, we have
    \begin{align}
        &\text{Pr}\biggl[\abs{\tr(D^q)} > B_{\theta_r} \biggr]\\
        &\leq \text{Pr}\biggl[\abs{\tr(D^q) -\EE\tr(D^q)} > \tilde{C'}_{\theta_r}t^{3/2}\sqrt{\log d} \biggr]\\
        &\leq 2\exp\biggl(-\frac{\tilde{C'}_{\theta_r}^2t \log d}{8\theta_r^2}\biggr)\\
        &\leq 2d^{-2t-1}
    \end{align}
    where the final inequality follows by taking the constant $\tilde{C'}_{\theta_r}$ to be sufficiently large. The concentration inequality we have used above follows immediately from the proof of \lem{prod_g_conc}, where the Lipschitz constant for the regular (unnormalized) trace moment $\tr(W_{\theta_r}^q)$ is $\sqrt{2}\abs{q\theta_r}$ without a dependence on dimension, and the fact that $\abs{q\theta_r} \leq \abs{t\theta_r}$ for $q \in [t]$.
    
    Now by a union bound,
    \begin{equation}\label{eq:B_dev_bound}
        \text{Pr}\biggl[\max\abs{\tr(D^q)} > B_{\theta_r} \biggr] \leq 2td^{-2t-1},
    \end{equation}
    so the probability that either $B(D)$ or $B(E)$ exceeds $B_{\theta_r}$ is at most $ 4td^{-2t-1}$. Hence on the bad event, we can trivially bound $\fpl(D,E)$ by $1$.
    
    We can now use the law of total expectation to get the following unconditional bound:
    \begin{equation}
        \fpl = \EE_{D,E}\, [\fpl(D,E)] \leq \frac{t!}{d^{2t}}\biggl[1 + 2t^2P_2(\lambda)^2 + \tilde{C}_{\theta_r} \frac{(t+1)^{19}(\log d)}{d}\biggr] + 4td^{-2t-1}.
    \end{equation}

    To convert this into a bound in $1$-norm, we use the relation
    \begin{equation}
     \Vert M_{\mathcal{E}}^{(t)} - M_H^{(t)} \Vert_1  \leq \sqrt{s_{d^2,t}\fpl - 1},
    \end{equation}
    where the symmetric subspace dimension is bounded by
    \begin{equation}
        s_{d^2,t} = \binom{d^2 + t - 1}{t} \leq \frac{d^{2t}}{t!}\exp\left(\frac{t^2}{2d^2}\right) = \frac{d^{2t}}{t!}\left(1 + \frac{t^2}{2d^2} + \mathcal{O}\left(\frac{t^4}{d^4}\right)\right).
    \end{equation}
    which gives the bound as stated in the theorem, for a sufficiently large constant $C_{\theta_r}$:
    \begin{equation}\label{eq:td_gue_final_bound}
        \Vert M_{\mathcal{E}}^{(t)} - M_H^{(t)} \Vert_1 \leq C_{\theta_r}\biggl[tP_2(\lambda) + (t+1)^{10}\sqrt{\frac{\log d}{d}}\biggr].
    \end{equation}
\end{proof}
 
\section{State design obstructions from tensor product of SYK Hamiltonian evolutions on bipartite systems}\label{sec:SYK}
In this section, we consider two independently sampled SYK Hamiltonians $H_A$, $H_B$, evolved for times $\theta_A$, $\theta_B$ respectively. The initial state is the maximally entangled state $\ket{\Phi} = d^{-1/2}\sum_{a=1}^d\ket{a}_A\ket{a}_B$, and the output and its $t-$copy moment are
\begin{equation}
    \ket{\psi} = (e^{-i\theta_AH_A} \otimes e^{-i\theta_BH_B})\ket{\Phi}, \quad \mathcal{M}^{(t)}_{SYK}=\mathbb{E}(\ket{\psi}\bra{\psi})^{\otimes t}.
\end{equation}
This is compared to the $t-$copy moment of a Haar-random pure state 
\begin{equation}
    \epsilon_t (\theta_A,\theta_B) = \norm{\mathcal{M}^{(t)}_{SYK} - \mathcal{M}_{Haar,d^2}^{(t)}}_1.
\end{equation}
For Bell input $\ket{\Phi}$, we have the identity $(U_A \otimes U_B) \ket{\Phi} = \ket{W}$, $\ket{W} = (W \otimes I) \ket{\Phi}$, $W = U_AU_B^T$. 

\subsection{A general bipartite, constant-degree lower bound}\label{subsec:fixed_deg}
A static Hamiltonian conserves its own direction in operator space. \cite{cui2025hamiltonian} uses this observation to construct no-go theorems for unitary designs and pseudorandom unitaries for constant-local Hamiltonians. Their construction tests two copies evolved under one static Hamiltonian from a random stabilizer product input. Here we adapt the conserved-direction property for the bipartite setup, allowing for two independent static factors and a fixed maximally entangled input. 

Let $\mathcal{K}$ be the real Hilbert space of traceless Hermitian operators with inner product $\langle X, Y\rangle_d = \frac{1}{d}\Tr{XY}$ and $\norm{X}^2_{2,d} = \langle X, X \rangle_d$. Denote the real linear span of the Hamiltonian distribution by $\mathcal{S} \subseteq \mathcal{K}$ with dimension $M \geq 1$. Assume $H \neq 0$. Define the normalized direction of the Hamiltonian and its second moment by
\begin{equation}
    h(H) = \frac{H}{\norm{H}_{2,d}}, \quad C = \mathbb{E}\ket{h(H)}\bra{h(H)}. 
\end{equation}
Therefore $C \succeq 0$ and $\Tr_{\mathcal{S}}C=1$. We also introduce some notations that will be used throughout this section. Let $P$ denote the superoperator that orthogonally projects onto $\mathcal{S}$, $U_j = e^{-i\theta_jH_j}$, $R_U(X) = UXU^{\dagger}$, and $\norm{\cdot}_F$ denote the superoperator Hilbert-Schmidt norm induced by $\langle \cdot, \cdot \rangle_d$.
\begin{lemma}\label{lem:ham_dir}
    Let $H_A, H_B$ be independent Hamiltonian samples drawn from the same distribution within $\mathcal{S}$, and let $R_j(O) = U_j O U_j^{\dagger}$. Then for every $\theta_A,\theta_B \in \mathbb{R}$,
    \begin{equation}
        \norm{PR_BR_AP}^2_F \geq |\langle h(H_A), h(H_B)\rangle_d |^2, \quad \mathbb{E}\norm{PR_BR_AP}^2_F \geq \Tr_{\mathcal{S}}(C^2) \geq \frac{1}{M}.
    \end{equation}
\end{lemma}
\begin{proof}
    Set $h_A = h(H_A)$, $h_B = h(H_B)$, and $T = PR_BR_AP$. Since $U_j$ commutes with its own generator $H_j$, $R_jh(H_j) = R^*_jh(H_j)=h(H_j)$. Since $h(H_j)$ lies within the subspace $\mathcal{S}$, the orthogonal projection $P$ leaves it invariant, so $Ph_j = h_j$. Since both directions are unit vectors, by Cauchy-Schwarz we have
    \[
    \norm{T}^2_F \geq |\langle h_B, Th_A\rangle_d|^2 = |\langle R^*_Bh_B, R_Ah_A\rangle_d|^2 = |\langle h_B,h_A\rangle|^2,
    \]
    where the second equality uses the above identities of $R_j$ and $P$.

    Taking the expectation over the two independent samples allow the squared overlap to factorize into $\Tr{\mathbb{E}\ket{h(H_A)}\bra{h(H_A)}\mathbb{E}\ket{h(H_B)}\bra{h(H_B)}}=\Tr_{\mathcal{S}}{C^2}$. By Cauchy-Schwarz, we have $\Tr_{\mathcal{S}}(C^2) \geq (\Tr_{\mathcal{S}}{C})^2/M = \frac{1}{M}$.
\end{proof}
Choose a Hermitian $\langle \cdot, \cdot\rangle_d$-orthonormal basis $H_1, \cdots, H_M$ of $\mathcal{S}$. Either of the two following conditions will ensure that the correlation witness is bounded:
\begin{enumerate}
    \item Bounded basis ($\gamma = B^4$): $\norm{H_a}_{\infty} \leq B $ for every $a$. 
    \item Invariant span ($\gamma = 1$): $\mathcal{S}$ is invariant under conjugation by an irreducible unitary group on $\mathbb{C}^d$. 
\end{enumerate}
\begin{theorem}\label{Thm:two_static_no_go}
    Under either condition, suppose $H_A,H_B$ are independently drawn from the same transpose-invariant Hamiltonian distribution supported in $\mathcal{S}$. Then for Bell input, at arbitrary evolution times $\theta_A, \theta_B$, and every $t \geq 2$,
    \begin{equation}
        \epsilon_t \geq \frac{1}{2\gamma}\left[\frac{\Tr_S{C^2}}{M^2}-\frac{1}{d^2+1}\right]_+ \geq \frac{1}{2\gamma}\left[\frac{1}{M^3}-\frac{1}{d^2+1}\right]_+.
    \end{equation}
\end{theorem}
\begin{proof}
    Lemma \cref{lem:ham_dir} enables us to bound a sum of squared correlations within the space of allowed Hamiltonians. We can detect this surviving correlation using two copies of the state. Define the observable
    \begin{equation}
        \Omega = \frac{1}{\gamma M^2}\sum_{a,b=1}^M O_{ab} \otimes O_{ab}, \quad O_{ab} = H_a \otimes H_b^T.
    \end{equation}
   For bounded basis, $\norm{O_{ab}\otimes O_{ab}} \leq B^4 = \gamma$, so $\norm{\Omega}_{\infty} \leq 1$. For invariant span, conjugation changes the basis $\{H_a\}$ by a real orthogonal matrix, hence $\sum_a H_a^2$ commutes with the irreducible group, and its eigenspaces are also invariant under the group. Since $\frac{1}{d}\Tr(H_a^2)=1$, we have $\sum_a H_a^2 = MI$. By defining $K = \sum_a H_a \otimes H_a$, Cauchy-Schwarz gives
    \begin{equation}
        \norm{K} \leq \norm{\sum_a H_a^2}^{1/2}\norm{\sum_a H_a^2}^{1/2} = M.
    \end{equation}
    Regrouping the $A$ and $B$ registers gives $\Omega = \frac{1}{M^2}K_A \otimes K_B^T$, so $\norm{\Omega}_{\infty} \leq 1$. 

    For Bell input $\ket{\Phi}$, we have $\bra{W}O_{ab}\ket{W} = \frac{1}{d}\Tr(W^{\dagger}H_aWH_b)$. Then the two-copy expectation is 
    \begin{equation}
        \bra{W}^{\otimes 2} \Omega \ket{W}^{\otimes 2}  =\frac{1}{\gamma M^2}\sum_{a,b}\left\vert\frac{1}{d}\Tr(W^{\dagger}H_aWH_b)\right\vert^2 = \frac{\norm{PR_{W^{\dagger}}P}^2_F}{\gamma M^2}. 
    \end{equation}
    Define $\tilde{R}_A(X) = e^{i\theta_AH_A}Xe^{-i\theta_AH_A}$ and $\tilde{R}_B(X) = e^{i\theta_BH_B^T}Xe^{-i\theta_BH_B^T}$. Since $W^{\dagger}=\overline{U}_BU_A^{\dagger}$, we have $R_{W^{\dagger}} = \tilde{R}_B\tilde{R}_A$. Transpose invariance ensures that $H_A$, $H_B^T$ remain independent samples from the same distribution. Applying \cref{lem:ham_dir}, we have 
    \[\mathbb{E}\bra{W}^{\otimes 2} \Omega \ket{W}^{\otimes 2} = \frac{\mathbb{E}\norm{P\tilde{R}_B\tilde{R}_A P}^2_F}{\gamma M^2} \geq \frac{\Tr_S{C^2}}{\gamma M^2}.\]

    For the global Haar state reference, $\mathcal{M}^{(2)}_{Haar }=\mathbb{E}_{\ket{\psi}\sim \text{Haar}}[(\ket{\psi}\bra{\psi})^{\otimes 2}] = \frac{I + F}{d^2(d^2+1)}$, where $F$ is the swap operator between the two copies. Since each $O_{ab}$ is traceless and $\Tr{O^2_{ab}}=d^2$
    \begin{equation}
        \Tr{\Omega \mathcal{M}_{Haar}^{(2)}} = \frac{1}{\gamma (d^2+1)}.
    \end{equation}
    Since $\norm{\Omega} \leq 1$, by trace-norm duality we have
    \[
    \epsilon_2 \geq \left\vert\Tr{\Omega \mathcal{M}^{(2)}_{SYK}-\Omega\mathcal{M}^{(2)}_{Haar}}\right\vert \geq \frac{1}{\gamma}\left[\frac{\Tr_S{C^2}}{M^2}-\frac{1}{d^2+1}\right]_+,
    \]
    giving the desired lower bound. Tracing out any copies beyond $t=2$ gives $\epsilon_t \geq \epsilon_2$ for every $t>2$. 
\end{proof}
We specialize the lower bound into no-go results for two variants of constant-order SYK evolutions.
\paragraph{Constant-degree Majorana SYK}
Let $n$ be even, $\{\chi_i,\chi_j\}=2\delta_{ij}I$, and for an even $q \geq 2$ and index set $A \subseteq \{1,2, \cdots, n\}$, the Majorana SYK Hamiltonian is given by
\begin{equation}
    H = \sum_{|A| = q}J_A\Gamma_A,\quad \Gamma_A = i^{q(q-1)/2}\prod_{j \in A}^{\nearrow}\chi_j,  \quad J_A \overset{\mathrm{iid}}{\sim} \mathcal{N}(0,\sigma^2).
\end{equation}
We restrict the ensemble to one parity sector and assume $n > 2q$. 
\begin{theorem}\label{thm:fix_deg_maj_SYK}
    For maximally-entangled input state and two independent Majorana q-SYK evolutions where $n>2q$, at arbitrary times $\theta_A$, $\theta_B$ and every $t \geq 2$,
    \begin{equation}
        \epsilon_t \geq \frac{1}{2}\left[\binom{n}{q}^{-3}-\frac{1}{2^{n-2}+1}\right]_+.
    \end{equation}
    For fixed, even $q \geq 2$ and sufficiently large $n$, this is at least $\frac{1}{4}\binom{n}{q}^{-3} \geq (q!)^3/(4n^{3q})$. 
\end{theorem}
\begin{proof}[Proof of \cref{thm:fix_deg_maj_SYK}]
    Every $\Gamma_A$ is Hermitian and unitary. The trace of an operator $X$ restricted to the odd or even parity sector is $\Tr_{\pm}{X} = \frac{1}{2}\Tr{(I \pm P_{ferm})X}$, where $P_{ferm}$ is the total fermion parity operator. Then we have
    \begin{equation}
        \Tr_\pm(\Gamma_A \Gamma_B) \propto \frac{1}{2}\Tr(\Gamma_S) \pm \frac{1}{2}\Tr(\Gamma_S P_{ferm}),
\end{equation}
where $S = A \triangle B$. The first term is only nonzero when $A=B$, where $\Tr{\Gamma_S} = \Tr{I}=2^{n/2}$. The second term vanishes since $n > 2q$. Therefore $\Tr_{\pm}{\Gamma_A\Gamma_B} = d \delta_{AB}$, with $d = 2^{n/2-1}$. Each $\Gamma_A$ is also traceless on the sector. In the Jordan-Wigner basis, each Majorana matrix obeys $\chi_j^T =\pm \chi_j$. Transposition reverses the product order, so $\Gamma_A^T = \pm \Gamma_A$, and the Gaussian coefficients have the same distribution after the sign changes, hence the Hamiltonian distribution is transpose-invariant. The Hamiltonian subspace dimension is $M = \binom{n}{q} \leq n^q/q!$ and the bounded-basis constant is $B=1$. Applying \cref{Thm:two_static_no_go} with condition $1$ gives the desired bound.
\end{proof}

\paragraph{Constant-degree complex SYK} Another physically motivated variant of the SYK model is the complex SYK with full covariance. For $N$ complex modes, write $C_I = c_{i_p}\cdots c_{i_1}$ for $I = \{i_1 < \cdots < i_p\}$ and
\begin{equation}
    H_0 = \sum_{|I|=|J|=p} J_{IJ}C_I^{\dagger}C_J, \quad J = J^{\dagger},\quad H=H_0-d^{-1}\Tr_{\mathcal{H}_Q}(H_0)I,
\end{equation}
where $\mathcal{H}_Q = \bigwedge^Q \mathbb{C}^N$ with dimension $d= \binom{N}{Q}$ is the Hilbert space of the fixed-$Q$ charge sector. The interaction order is $2p$, and the conserved total charge $Q$ is set to $N/2$ where the dimension of $\mathcal{H}_Q$ is maximized. The coefficient matrix $J_{IJ}$ has size $\binom{N}{p} \times \binom{N}{p}$ and is GUE on $\bigwedge^p \mathbb{C}^N$, with an arbitrary overall variance normalization that acts as a time-scaling factor. The subtracted trace term in the definition of $H$ is a trivial global energy shift that makes the Hamiltonian centered (traceless).  When $p = N/2$, the resulting Hamiltonian is \textit{exactly} GUE up to an overall normalization. Note that the interaction terms $C^{\dagger}_IC_J$ do not form an orthogonal basis, unlike that of the Majorana variant, since $I$ and $J$ can be identical or overlapping tuples. 

\begin{theorem}\label{thm:fix_deg_cmp_SYK}
    For the half-filled complex-SYK ensemble of \cref{def:cSYK} with two independent samples and maximally entangled input state, for all $t \geq 2$ and arbitrary times $\theta_A$, $\theta_B$,
    \begin{equation}
        \epsilon_t(\theta_A,\theta_B) \geq \frac{1}{2}\left[\left(\binom{N}{p}^2-1\right)^{-3}-\left(\binom{N}{Q}^2+1\right)^{-1}\right]_+
    \end{equation}
    At fixed $p$ and filling fraction $Q = N/2$, this lower bound becomes $\Omega_{p}(N^{-6p})$. 
\end{theorem}
\begin{proof}[Proof of \cref{thm:fix_deg_cmp_SYK}]
    Let $\mathcal{V}$ denote the operator space of traceless Hamiltonian span, which consists of all possible $p$-body interaction operators acting on $\mathcal{H}_Q$, and let $M=\dim \mathcal{V}$. With the additional traceless condition, the dimension of this operator subspace is $M \leq \binom{N}{p}^2-1$. 

    Since the coupling matrix $J_{IJ}$ is drawn from the GUE, its ensemble statistics is invariant under single-particle rotations $V \in U(N)$. Next, we want to then show that the induced representation $\Gamma_Q(V) = \bigwedge^Q V$ acting on the state space $\mathcal{H}_Q$ is irreducible. Suppose $W \subseteq \mathcal{H}_Q$ is an invariant subspace, and let $P_W$ be its orthogonal projector. Since every $\Gamma_Q(V)$ is unitary and both $W$ and $W^{\perp}$ are invariant under the entire group, we have $[P_W,\Gamma_Q(V)] = 0$ for every $V \in U(N)$. Consider the mode phase rotations $V_{\phi}=\text{diag}(e^{i\phi_1},\cdots,e^{i\phi_N})$, we have $\Gamma_Q(V_{\phi})\ket{I} = e^{i\sum_{j \in I}\phi_j}\ket{I}$. Taking an $I,J$ matrix element of the commutation relation for any arbitrary phase rotations gives
    \begin{equation}
        \left(e^{i\sum_{j\in J}\phi_j}-e^{i\sum_{j\in I}\phi_j}\right)\bra{I}P_W\ket{J} = 0 \quad\Rightarrow \quad \bra{I}P_W\ket{J}=0 \quad (I \neq J).
    \end{equation}
    Therefore $P_W$ is diagonal. Next consider the mode permutations $V_{\sigma}$ where $\Gamma_Q(V_{\sigma})\ket{I}=\pm \ket{\sigma(I)}$, where the sign comes from fermionic reordering. Commutation with $P_W$ implies that all diagonal elements of the operator has to be equal, so $P_W = cI_d$. Since $P_W^2 = P_W$, $c \in \{0,1\}$, so $W = \{0\}$ or $W = \mathcal{H}_Q$. Therefore $\Gamma_Q(V)$ is irreducible. It follows that the ensemble satisfies condition $2$ of \cref{Thm:two_static_no_go}, with $\gamma =1$.
    
    Furthermore, in the occupation basis $\ket{n_1, \cdot, n_N}$, $c_i\ket{n_1, \cdots, n_N}=(-1)^{\sum_{j<i}n_j}n_i\ket{n_1,\cdots, 0_i, \cdots, n_N}$, so every matrix element is $0$ or $\pm 1$. Consequently the matrices $C_I = c_{i_p} \cdots c_{i_1}$ are real. Therefore $(C_I^{\dagger}C_J)^T = C^{\dagger}_JC_I$, $H(J)^T = H(J^T)$, where $H(J)$ denotes the centered Hamiltonian with GUE coupling matrix $J$. Since GUE is transpose invariant, the joint distribution is unchanged $J^T \overset{law}{=} J$. Therefore
    \begin{equation}
        H_0(J)^T=\sum_{I,K}J_{IK}(C^{\dagger}_IC_K)^T = \sum_{I,K}J_{IK}C^{\dagger}_KC_I=\sum_{I,K}J_{KI}C^{\dagger}_IC_K=H_0(J^T). 
    \end{equation}
    since centering respects this identity, $H(J)^T = H(J^T)\overset{\text{law}}{=}H(J)$. Therefore the Hamiltonian distribution is transpose-invariant. Applying \cref{Thm:two_static_no_go} with condition $2$ gives the desired bound. 
\end{proof}

\subsection{Complex SYK with growing interaction order}\label{subsec:growing_deg}
The constant-order argument detects the conserved Hamiltonian within its interaction span. As $p$ grows, the dimension of that span makes the resulting lower bound too small. \cref{sec:GUE} proves that approximate state-design is achievable for two independent GUE evolutions at suitable times. This corresponds to the full-order limit of the complex SYK, which means having the interaction order grow as $p=Q=N/2$. One natural question to ask is whether a slower growth rate is sufficient for state designs. In this section, we investigate the memory of a one-body occupation observable, which yields a state-design no-go result on every polynomial normalized-time window in a substantial growing-order regime. 

We retain the complex-SYK ensemble, maximally entangled input, and trace-norm error $\epsilon_t$ of the preceding sections. We use the uncentered $H_0$ and write $\tau(X) = \frac{1}{d}\Tr(X)$. We also use $\langle X, Y \rangle_{\tau} = \tau(X^{\dagger}Y)$ and $\norm{X}_{2,\tau}$ for the normalized Hilbert-Schmidt norm, and $\norm{X}$ as the operator norm. For a channel $\mathcal{S}$, we denote its induced norm by $\norm{\mathcal{S}}_{2,\tau \rightarrow 2,\tau}:= \sup_{X \neq 0}\frac{\norm{\mathcal{S}(X)}_{2,\tau}}{\norm{X}_{2,\tau}}$. Writing $\mathbb{E}J_{IJ}J_{KL}=v_J^2\delta_{IL}\delta_{JK}$ with $v_J>0$, we normalize the Hamiltonian and time as follows
\begin{equation}\label{eq:complex_SYK_variance}
    s_0^2 = \mathbb{E}\tau(H_0^2)=v_J^2\binom{Q}{p}\binom{Q+p}{p},\quad \hat{H_0} = H_0/s_0, \quad u = s_0\theta, \quad r=\frac{Q-p}{Q+p}.
\end{equation}
Here $d = \binom{N}{Q}$, $p$ counts the creation-annihilation pairs, and $Q=N/2$. The variance $s_0^2$ follows from embedded GUE ensemble identities derived in \cite{Benet_2001}, and is the identity-sector eigenvalue of the unnormalized map $X \mapsto \mathbb{E}[H_0XH_0]$. We denote the normalized covariance channel
\begin{equation}\label{def:norm_covariance_channel_S}
    \mathcal{S}(X) :=\mathbb E[\widehat H_0X\widehat H_0], 
\end{equation}
with $r$ being its normalized one-body-sector eigenvalue as discussed below, which measures how much of an observable survives this covariance averaging independently of the overall coupling strength. Thus $u$ is dimensionless and the physical Hamiltonian's variance remains arbitrary. Throughout this section, we allow possibly different evolution times $\theta_A,\theta_B$ with corresponding normalized times $u_A = s_0\theta_A$, $u_B = s_0\theta_B$. 

\paragraph{Operator space and covariance channel.} First we establish some common notations and identify the covariance information that needs to be tracked for the comparison. The complex SYK ensemble has been studied in \cite{Benet_2001, Pluha__2002} as the fermionic embedded-GUE$(p)$ (EGUE$(p)$). We include their properties here to make the discussions self-contained. Use $K = \binom{N}{p}$ to denote the number of interaction combinations, so the coupling matrix $J = (J_{IJ})$ is a $K \times K$ matrix. Use $L = \binom{Q}{p}\binom{Q+p}{p}$ to denote the Hamiltonian's total second-moment scale, so the variance identity \cref{eq:complex_SYK_variance} becomes $s_0^2 = \mathbb{E}\tau(H_0^2)=v_J^2L$. A relevant quantity here is $\mathbb{E}[(\tau(H_0))^2]$ which measures the variance of the overall shift in energy. Since $\tau(C_I^{\dagger}C_J) = \delta_{IJ}\binom{Q}{p}/K$, we have $\tau(H_0)=\binom{Q}{p}/K\sum_IJ_{II}$. Use $v_0 = \binom{Q}{p}^2/K$ to denote this variance quantity so that $\mathbb{E}[(\tau(H_0))^2]=v_J^2v_0$. The fraction carried by the scalar shift component will be denoted by $\rho = \frac{\mathbb{E}[(\tau(H_0))^2]}{\mathbb{E}\tau(H_0^2)}=\frac{v_0}{L} \leq \frac{1}{K}$. 
    
    We rewrite the Hamiltonian $\hat{H_0} = \sum_a g_a A_a$ in terms of independent standard real Gaussian variables $g_a$, where $A_a$ are fixed (independent of samples) Hermitian combinations of the original fermion strings and $\sum_a A_a^2 = I$. 
    
    Recall that we have previously defined the covariance channel $\mathcal{S}(X) = \sum_a A_aXA_a$. One can easily check that this channel is unital, trace-preserving, and self-adjoint in the Hilbert-Schmidt operator space with $\norm{\mathcal{S}}_{2,\tau \rightarrow 2,\tau}\leq 1$. Here we also define a frame operator that measures the covariance along the operator direction, in the same spirit as the constant-degree setup $\Gamma(X) = \sum_a A_a \tau(A_a X)$. One can check that $\Gamma$ is positive in the operator space, and satisfies $\norm{\Gamma}_{2,\tau \rightarrow 2,\tau}=\rho$ as we will show below. Its quadratic form bound is then $\sum_a |\tau(A_a Y)|^2 \leq \rho \norm{Y}_{2,\tau}^2$.

    $\mathcal{S}$ and $\Gamma$ provides covariance information needed for the observable response comparison. To study their properties, we organize the operator space into body-degree sectors and determine how the two covariance maps act on each sector. \cite{Pluha__2002} and \cite{Benet_2001} establish the following properties of the operator space and covariance maps, which are necessary ingredients for the next steps of the proof: 

    Define $\mathcal{W}_s:= \text{span}_{\mathbb{C}}\left\{C_I^{\dagger}C_J\vert_{\mathcal{H}_Q}: |I| = |J| \leq s\right\}$, which is the span on $\mathcal{H}_Q$ of number-conserving monomials with at most $s$ creation and $s$ annihilation operators. Set $\mathcal{V}_0 = \mathbb{C}I$ and $\mathcal{V}_s = \mathcal{W}_s \ominus \mathcal{W}_{s-1}$, so $s$ denotes the operator body degree with lower-degree contributions removed. Note that for $s=1$, being orthogonal to $\mathcal{W}_0$ means $\tau(I^{\dagger}X)=0$, so $\mathcal{V}_1$ recovers the traceless one-body sector. A single-particle rotation $U \in U(N)$ induces orbital conjugation $X \mapsto R(U)XR(U)^{\dagger}$ where $R(U) = \bigwedge^Q U$, and each $\mathcal{V}_s$ is irreducible. Following \cite{Pluha__2002}, the space of all complex-linear operators on $\mathcal{H}_Q$ then decomposes with multiplicity one as
    \begin{equation}
        \text{End}(\mathcal{H}_Q)= \bigoplus_{s=0}^Q \mathcal{V}_s, \qquad m_s:= \dim \mathcal{V}_s = \binom{N}{s}^2 - \binom{N}{s-1}^2,
    \end{equation}
    where $\binom{N}{-1}=0$. Since $\mathcal{S}$ and $\Gamma$ are covariant under orbital rotations, they act by a scalar on each $\mathcal{V}_s$. \cite{Benet_2001} derive the following identities for the embedded ensembles:
    \begin{align}\label{eq:covariance_id_S}
        \mathcal{S}\vert_{\mathcal{V}_s} &= r_s \text{id}, \qquad r_s = \frac{\binom{Q-s}{p}\binom{Q+p-s}{p}}{L}\\\label{eq:covariance_id_gamma}
        \Gamma\vert_{\mathcal{V}_s} &=\lambda_s \text{id}, \qquad \lambda_s = \frac{\binom{Q-s}{Q-p}\binom{N-p-s}{Q-p}}{dL} \quad (0\leq s\leq p).
    \end{align}
    where id is the identity map on the operator space $\mathcal{V}_s$, and $\lambda_s = 0$ for $s > p$. Therefore $\mathcal{S}(X_s) = r_sX_s$ and $\Gamma(X_s) = \lambda_sX_s$ for every $X_s \in \mathcal{V}_s$. 

    We now make the following observations on these identities: 
    
    First, setting $s=0$, $d=\binom{N}{Q}$ and $K = \binom{N}{p}$ in \cref{eq:covariance_id_gamma} gives $\lambda_0=v_0/L=\rho$. Taking the ratio between consecutive eigenvalues gives $\frac{\lambda_{s+1}}{\lambda_s}=\frac{p-s}{N-p-s}\leq 1$ for $s<p$. It follows that $\lambda_s$ decreases with $s$, and no operator direction picks up more Hamiltonian variance than the identity direction $\mathcal{V}_0$. This shows $\norm{\Gamma}_{2,\tau \rightarrow 2,\tau}=\rho$ as discussed before. 
    
    Next, setting $s=0$ in \cref{eq:covariance_id_S} gives $r_0 = 1$, which is essentially the spectral version of $\mathcal{S}(I) = I$. Note that setting $s=1$ gives $r_1 = \frac{Q-p}{Q+p}=r$. Taking the ratio between consecutive eigenvalues gives $\frac{r_{s+1}}{r_s}=\frac{Q-p-s}{Q+p-s}$, hence $r_s=\prod_{j=0}^{s-1}\frac{Q-p-j}{Q+p-j}\leq r^s$ for $s\leq Q-p$ and $r_s = 0$ for $s > Q-p$. This shows that the eigenvalues in the high-degree directions are suppressed. 

\begin{theorem}\label{thm:growing_deg_SYK_nogo}
    There exists an absolute constant $c > 0$ with the following property. Let $p = p(N)$ be integers satisfying $1 \leq p \leq Q-1$ and 
    \begin{equation}\label{eq:growing_syk_p_condition}
        \frac{p^2}{N\log N} \rightarrow \infty \quad as \; N\rightarrow \infty \; through \; even \; integers.
    \end{equation}
    For every fixed $C>0$, there exists a sufficiently large $N_0$, dependent on $C$ and the sequence $p(N)$, such that for all even $N \geq N_0$, for every evolution time $u_A, u_B$ satisfying $|u_A|, |u_B| \leq N^C$ and every integer copy number $t \geq 1$, 
    \begin{equation}
        \epsilon_t(u_A/s_0, u_B/s_0) \geq c\left(\frac{Q-p}{Q+p}\right)^2(1+|u_A|)^{-3}(1+|u_B|)^{-3}. 
    \end{equation}
\end{theorem}
Since $r \geq (N-1)^{-1}$, the infimum over $|u_A|, |u_B| \leq N^C$ is at least $c_CN^{-(6C+2)}$. Therefore, for maximally-entangled input and evolution under arbitrary pairs of polynomial normalized-times at interaction order $p = \omega(\sqrt{N\log N})$, we have an information-theoretic no-go theorem for forming state design. In physical time, the window is $|\theta_A|, |\theta_B| \leq N^C/s_0$. If $s_0 \leq N^a$ for some $a \geq 0$, then every pair of polynomially bounded physical-time evolution is covered by increasing $C$. 

Schematically, we prove the no-go theorem by detecting the residual occupation correlations between the two subsystems under Hamiltonian evolution. The observable reduces the moment-distance bound to a product of single-subsystem autocorrelation functions $f(u_A)f(u_B)$. We compare $f(u)$ with a tractable semicircular reference response that retains an inverse-polynomial signal, which we use as an intermediate reference. We then work in the energy domain and use the Hamiltonian covariance to control the difference between the two responses. Lastly, we convert the comparison back to time evolution, and shows that the differences are too small to erase the residual signal throughout the polynomial normalized time window.

\paragraph{The Observable.} Consider a general 1-body observable $B_i = 2c_i^{\dagger}c_i-I$, and choose $B = B_1$, $O = B \otimes B^T$. At half filling $\tau(B)=0$ and $B^2=I$, and the maximally entangled input satisfies $\bra{\Phi}O\ket{\Phi}=1$. This measures the correlation between occupation of the same mode across the cut using one copy of the bipartite state. We introduce the averaged response $\Phi_u(X)$ to quantify how the observable on a single subsystem transforms under evolution of the bipartite SYK Hamiltonian for normalized time $u$, and the occupation autocorrelation $f(u)$ to quantify how much the response still resembles the original observable
\begin{equation}\label{eq: conj_channel_and_autocor}
    \Phi_u(X) = \mathbb{E}[e^{-iu\hat{H}_0}Xe^{iu\hat{H}_0}], \quad f(u) = \tau(B \Phi_u(B)). 
\end{equation}
We apply the autocorrelation bound in \cite{Kim_2015} to prove a general bound for an initial polynomial time window.
\begin{lemma}\label{lem:SYK_growing_order_general}
    For every finite even $N$ and $1 \leq p \leq Q$, the autocorrelation $f$ is real and even, and for all real $u$, 
    \begin{equation}
        |f(u)| \leq 1,\quad f(u) \geq 1-a_{N,p}u^2,
    \end{equation}
    where $a_{N,p}:=1-r = 4p/(N+2p)$. When the two sides are independently evolved at times $u_A$, $u_B$, 
    \begin{equation}
        \mathbb{E}\langle B_i \otimes B_i^T \rangle = f(u_A)f(u_B).
    \end{equation}
    In particular, $\epsilon_t(u_A/s_0, u_B/s_0) \geq [1-a_{N,p} u_A^2]_+ [1-a_{N,p} u_B^2]_+$ for all $t \geq 1$. 
\end{lemma}
\begin{proof}
For each sampled Hamiltonian, choose an eigenbasis
\begin{equation}
    \hat{H}_0\ket{\alpha} = E_{\alpha}\ket{\alpha}.
\end{equation}
In this basis, $f(u) = \mathbb{E}\tau(Be^{-iu\hat{H}_0}Be^{iu\hat{H}_0}) = \frac{1}{d}\mathbb{E}\sum_{\alpha,\beta}|B_{\alpha \beta}|^2\cos(u(E_{\alpha}-E_{\beta}))$, where the spectral weights are nonnegative and normalized such that $\frac{1}{d}\sum_{\alpha,\beta}|B_{\alpha \beta}|^2 = \tau(B^2) = 1$. Therefore $f$ is a weighted average of cosines, which is real, even, and satisfies $|f(u)| \leq 1$. Then
\begin{equation}
    1-f(u) \leq \frac{u^2}{2d}\mathbb{E}\sum_{\alpha,\beta}(E_{\alpha}-E_{\beta})^2|B_{\alpha \beta}|^2 = \frac{u^2}{2}\mathbb{E}\norm{[\hat{H}_0,B]}^2_{2,\tau}=a_{N,p}u^2.
\end{equation}
The first inequality uses the fact that $1-\cos x \leq \frac{x^2}{2}$. The last equality uses the fact that $\norm{[\hat{H}_0,B]}^2_{2,\tau} = \tau([\hat{H}_0,B]^{\dagger}[\hat{H}_0,B])=2\tau(\hat{H}_0^2)-2\tau(B\hat{H}_0B\hat{H}_0)$, and applying the ensemble average allows us to use properties of the covariance channel from \cref{eq:covariance_id_S} and get $\mathbb{E}\norm{[\hat{H}_0,B]}^2_{2,\tau} = 2\tau(\mathcal{S}(I))-2\tau(B\mathcal{S}(B))=2(1-r)=2a_{N,p}$. These identities hold at $p=Q$ with $r=0$.

Since $B$ is invariant under independent phase rotations of all modes and permutations of modes $2, \cdots, N$, channel covariance ensures that $\Phi_u(B)$ has the same invariances. Phase rotations make it diagonal in the occupation basis, and the remaining permutations mean that the diagonal values are either $f(u)$ or $-f(u)$ depending on whether mode $1$ is occupied. Therefore $\Phi_u(B) \in $ span$\{I,B\}$, and with trace preservation it follows that $\Phi_u(B) = f(u)B$. 

The output correlation is $\bra{\psi}O\ket{\psi} = \bra{\Phi}(U^{\dagger}_A B U_A) \otimes (U^{\dagger}_B B^T U_B)\ket{\Phi} = \tau\left[(U^{\dagger}_ABU_A)(U^{\dagger}_BB^TU_B)^T\right]$. Since the Hamiltonian distribution is transpose invariant, the first factor averages to $\Phi_{-u_A}(B)$ while the second averages to $\Phi_{u_B}(B)$. Since the centered Gaussian coupling distribution is unchanged under sign change, $\Phi_{-u}=\Phi_u$. Since $H_A, H_B$ are drawn independently, the average output correlation factorizes, hence 
\begin{equation}
    \mathbb{E}\bra{\psi}O\ket{\psi} =\tau(\Phi_{-u_A}(B) \Phi_{u_B}(B)) = f(u_A)f(u_B).
\end{equation}
Since $B$ is traceless, $\mathbb{E}_{Haar}\langle O \rangle = 0$, while $\norm{B \otimes B^T} = 1$. Then
\begin{equation}\label{eq:growing_syk_tracenormdual}
    \epsilon_t(u_A/s_0,u_B/s_0) \geq \epsilon_1(u_A/s_0, u_B/s_0) \geq |f(u_A)f(u_B)| \geq [1-a_{N,p}u_A^2]_+[1-a_{N,p}u_B^2]_+, \quad t\geq 1,
\end{equation}
where $[x]_+ = \max\{x,0\}$. The first inequality is due to partial trace, and the second due to trace-norm duality. 
\end{proof}

This general lower bound is only informative whenever $|u_A|, |u_B| < a_{N,p}^{-1/2}$. For the interaction order range $p = \omega(\sqrt{N\log N})$,  the no-go theorem can be proven for a much longer time window. To prove this, we introduce a comparison function and show that it retains polynomial memory. We use the semicircular Poisson-Mehler kernel from \cite{Bo_ejko_1997}, whose $j-$th polynomial mode is weighted by $r^j$, with $r$ chosen to match the covariance property $\mathcal{S}(B) = rB$ for the channel defined in \cref{def:norm_covariance_channel_S}. This reference also solves the fluctuation-free scalar resolvent equations, allowing for direct comparison with the SYK ensemble-averaged resolvent quantities later in \cref{lem:growing_syk_complex_vs_reference}. 
\begin{lemma}\label{lem:growing_syk_comparison_response}
    For $0 < r < 1$, define
    \begin{equation}
        F_u(r) = \sum_{j \geq 0}r^j w_j(u), \quad w_j(t) = \left[\frac{(j+1)J_{j+1}(2u)}{u}\right]^2.
    \end{equation}
    where $J_j$ is the Bessel function of the first kind, and the values at $u=0$ are defined continuously. The weights are nonnegative and sum to one. There exists a $c_0 > 0$ such that, for all real $u$,
    \begin{equation}
        F_u(r) \geq c_0 r(1+|u|)^{-3}.
    \end{equation}
\end{lemma}
\begin{proof}
    Let
    \begin{equation}\label{eq:Chebyshev}
        \mu_{\rm sc}(dx)=\frac{\sqrt{4-x^2}}{2\pi}\mathbf1_{[-2,2]}(x)\,dx, \quad P_j(x)=U_j(x/2),\quad m(z)=\int\frac{\mu_{\rm sc}(dx)}{z-x}.
    \end{equation}
    The $P_j$ are the Chebyshev polynomials whose marginal is $\mu_{sc}$ and squared norm is $1$. They form a complete orthonormal basis with respect to the semicircular measure $\mu_{sc}$. The Poisson-Mehler kernel as defined in \cite{Bo_ejko_1997} at $q=0$ is $K_r(x,y) = \sum_{j \geq 0}r^jP_j(x) P_j(y)$. Notice that its expansion retains the covariance eigenvalue $r$ through the factor $r^j$. 

    The Fourier response of this kernel gives the reference function $F_u(r)$. Using the Bessel integral and recurrence relation, substitute $x = 2\cos v$ and use $P_j(2\cos v) = \sin((j+1)v)/\sin v$, we have
    \begin{align}
        a_j(u)&:=\int e^{-i ux}P_j(x)\,\mu_{\rm sc}(dx)\notag\\
        &=\frac1\pi\int_0^\pi e^{-2i u\cos v} \bigl[\cos(jv)-\cos((j+2)v)\bigr]\,dv =(-i)^j\frac{(j+1)J_{j+1}(2u)}u.
    \end{align}
    Parseval's identity gives $\sum_j|a_j(u)|^2=1$. Integrating the kernel against the forward and backward phases, each polynomial mode then contributes a coefficient times its conjugate to give a sum over nonnegative squares:
    \begin{equation}
        \iint e^{-iux}e^{iuy}K_r(x,y)\mu_{\rm sc}(dx)\mu_{\rm sc}(dy)=\sum_{j\ge0}r^j|a_j(u)|^2=F_u(r). 
    \end{equation}
    This proves the representation and normalization factors in the lemma. To then prove the lower bound, we discard every nonnegative term except the first two and get $F_u(r) \geq r[w_0(u)+w_1(u)]$. Using the definition of the weights, we have 
    \begin{equation}
        w_0(u)+w_1(u)=\frac{J_1(2u)^2+4J_2(2u)^2}{u^2}.
    \end{equation}
    The Bessel function identity $J'_1(x)=J_1(x)/x - J_2(x)$ shows that $J_1$ and $J_2$ have no common positive zero. At large $u$, the asymptotes of $J_1$ and $J_2$ have phases differing by $\pi/2$, so the numerator is bounded below by $1/(2\pi u)$. At $u=0$, $w_0 + W_1 \rightarrow 1$. Since the expression is continuous and strictly positive on a closed finite interval, we prove the desired claim. 
\end{proof}

The next step is to show that the SYK evolution remains sufficiently close to the reference response. The main strategy is to split the operator space at a body-degree cutoff $\ell$. The low-degree part contains relatively few scalar coefficients for Gaussian concentration to control their fluctuations, while the high-degree part is suppressed by the covariance channel $\mathbb{E}[\hat{H}_0 X \hat{H}_0]$. 
\begin{lemma}\label{lem:growing_syk_complex_vs_reference}
    There exists an absolute $A > 0$ such that for every even $N \geq 4$, every $1 \leq p \leq Q-1$, and every real $u$, 
    \begin{equation}
        |f(u) - F_u(r)| \leq A\frac{N^2}{p} e^{-p^2/8N}(1+|u|)^{16} + 2^{1-N/2} =: \Delta_{{N,p}}(u)
    \end{equation}
\end{lemma}

\begin{proof}
    The general goal is to show that the response of the observable under the actual complex SYK evolution, $f(u)$, stays close to the reference response, $F_u(r)$. As an overview, the proof proceeds according to the following broad stages:
    \begin{enumerate}
        \item Derive the ensemble-averaged resolvent equations for the SYK ensemble and compare them with the reference.
        \item Control the fluctuation errors by splitting the operator space at a body-degree cutoff.
        \item Convert the resolvent comparison into a comparison of time responses. 
    \end{enumerate}

    \paragraph{Closeness of the ensemble average.} Consider the resolvent $G(z) = (z-\hat{H}_0)^{-1}$, where $z$ is a complex number with nonzero imaginary part. Since the action of induced orbital rotation on the fixed-charge Hilbert space is irreducible and commutes with $\mathbb{E}G(z)$, we have $\mathbb{E}G(z) = g(z)I$. Since our observable $B$ lies in the irreducible space $\mathcal{V}_1$ which exists with multiplicity one, and $\mathbb{E}[G(z)XG(w)]$ is covariant with respect to orbital rotations, we have $\mathbb{E}[G(z)BG(w)]=\mathbb{E}F=\kappa(z,w)B$. 

    Therefore $g = \mathbb{E}\tau(G)$ and $\kappa = \mathbb{E}\tau(BF)$ are deterministic coefficients. We would like to first derive an equation for $g(z)$. Since the resolvent depends nonlinearly on $\hat{H}_0$, we will separate the contribution from the average from the correction due to fluctuations around the average.    

    Recall that $\hat{H}_0 = \sum_a g_a A_a$, $\mathcal{S}(X) = \sum_a A_aXA_a$. It is easy to check that $\partial_a G = GA_aG$. Gaussian integration by parts further gives $\mathbb{E}[g_a h] = \mathbb{E}[\partial_a h]$ for each $g_a$. Therefore, $zG = I + \hat{H_0}G$ yields $z \mathbb{E}G = I + \mathbb{E}[\mathcal{S}(G)G]$. Expanding $\mathcal{S}(G)$, where $G = gI + \delta G$ gives
    \begin{equation}
        \mathcal{S}(G)G = g^2I + g\delta G + g\mathcal{S}(\delta G)+S(\delta G)\delta G.
    \end{equation}
    Taking the ensemble average makes the middle two terms vanish, and taking the normalized trace gives
    \begin{equation}
        zg = 1 + g^2 + e_z, \qquad e_z = \mathbb{E}\tau(\mathcal{S}(G-gI)(G-gI)),
    \end{equation}
    where $e_z$ records the fluctuation correction. This gives us an exact equation for $g(z)$.

    Next, we would like to do the same for $\kappa(z,w)$. For notation clarity, write $G_1 = G(z)$, $G_2 = G(w)$, $g_1 = g(z)$, $g_2 = g(w)$, and $\delta G_j = G_j - g_jI$, $\delta F = F - \kappa B$. We repeat the argument for the inserted resolvent $F = G_1BG_2$. Starting from the resolvent definition, multiplying both sides by $BG_2$ gives $zF = BG_2 + \hat{H}_0F$. One can similarly check that $\partial_a F = G_1 A_a F + F A_a G_2$. Applying Gaussian integration by parts and substituting the definition of $\mathcal{S}$ gives
    \begin{equation}
        \mathbb{E}[\hat{H}_0F]=\mathbb{E}[\mathcal{S}(G_1)F]+\mathbb{E}[\mathcal{S}(F)G_2]. 
    \end{equation}
    Expanding $S(G)F$ where $F = \kappa B + \delta F$ for $G_1, G_2$ and taking the normalized trace gives
    \begin{equation}
        (z-g_1-rg_2)\kappa = g_2 + e_{12}, \qquad e_{12} = \mathbb{E}\tau(B\mathcal{S}(\delta G_1)\delta F)+\mathbb{E}\tau(B\mathcal{S}(\delta F)\delta G_2),
    \end{equation}
    where $e_{12}$ records the error involving two spectral parameters. This gives us an exact equation for $\kappa(z, w)$.

    To establish closeness between the complex SYK ensemble and the reference object, we compare the ensemble-averaged quantities to the corresponding quantities for the semicircular probability distribution $\mu_{sc}$. Set $\eta = \min \{1, |\Im z|, |\Im w|\}$. Intuitively, moving away from the real energy spectrum prevents the inverse matrix from becoming arbitrarily large, so $\norm{G_j} \leq \eta^{-1}$, $\norm{F} \leq \eta^{-2}$, and $|\kappa| \leq \eta^{-2}$. 
    
    We now recall the reference response introduced in \cref{eq:Chebyshev}. Their generating function $\sum_{j\ge0}\zeta^jP_j(x)=(1-x\zeta+\zeta^2)^{-1}$ gives $zm(z) = 1+m(z)^2$, with $m(z) \sim \frac{1}{z}$ at infinity and its imaginary part having the opposite sign to that of $z$. Writing $z = m + m^{-1}$, we have $\Im z = \Im m (1-|m|^{-2})$, so $|m(z)|<1$. This allows setting $\zeta = m(z)$ in the generating function and gives
    \begin{equation}
        \frac1{z-x}=\sum_{j\ge0}m(z)^{j+1}P_j(x),\quad \int\frac{P_j(x)}{z-x}\,\mu_{\rm sc}(dx)=m(z)^{j+1}.
    \end{equation}
    Since $|P_j(x)| \leq j+1$ for $x \in [-2,2]$, the series converges uniformly there. We now compare $g(z)$ with $m(z)$. Subtracting the reference equation $zm = 1 + m^2$ from the actual equation, we have $z(g-m) = g^2-m^2+e_z \Rightarrow |g-m|=|e_z|/|g-m^{-1}|$. It is easy to verify that $\Im z$ has opposite sign to $\Im g$ and $\Im m$, while having the same sign to $\Im m^{-1}$. Also $|g-m^{-1}| \geq |\Im z|$, so
    \begin{equation}
        |g(z)-m(z)| \leq \frac{|e_z|}{|\Im z|}. 
    \end{equation}

    We also recall the Poisson-Mehler kernel $K_r(x,y) = \sum_{j \geq 0}r^jP_j(x) P_j(y)$. For fixed $0<r<1$, one can check that it is continuous and uniformly convergent on $[-2,2]^2$. Its double Cauchy transform is
    \begin{equation}
        \iint\frac{K_r(x,y)}{(z-x)(w-y)}\,\mu_{\rm sc}(dx)\mu_{\rm sc}(dy) =\frac{m(z)m(w)}{1-rm(z)m(w)}=: \kappa_0(z,w).
    \end{equation}
    We now compare $\kappa(z,w)$ with $\kappa_0(z,w)$. Set $D_0 = m_1^{-1}-rm_2$ and subtracting the two equations gives
    \begin{equation}
        D_0(\kappa - \kappa_0) = (g_2 - m_2) + e_{12} + [(g_1-m_1)+r(g_2-m_2)]\kappa.
    \end{equation}
    By triangle inequality, we have
    \begin{equation}\label{eq:complex_syk_ensemble_reference_bound_kappa}
        |\kappa-\kappa_0| \leq \frac{\alpha_2 + |e_{12}|+(\alpha_1 + r\alpha_2)\eta^{-2}}{1-r},
    \end{equation}
    where $\alpha_j = |g_j-m_j|$. We have therefore reduced the question of closeness between the ensemble averaged response and the reference response to controlling the fluctuation errors $e_z$, $e_w$, and $e_{12}$.

    \paragraph{Controlling the fluctuation.} Having established the ensemble averages and identified their error terms, we would like to bound the fluctuations after applying the covariance channel $\mathcal{S}$. The quantity that we care about is therefore
    \begin{equation}
        \left(\mathbb{E}\norm{\mathcal{S}(Y-\mathbb{E}Y)}^2_{2,\tau}\right)^{1/2},
    \end{equation}
    where $Y = Y(g)$ is a differentiable matrix-valued function of the independent Gaussian coordinates $g = (g_1, g_2, \cdots)$, which we also used to expand $\hat{H_0}$. Let $L_Y \geq 0$ be a bound satisfying 
    \begin{equation}\label{eq: Gaussian_trace_dir_condition}
    \mathbb{E}\sum_a|\partial_a\tau(DY)|^2\le\rho L_Y^2,
    \end{equation}
    for all deterministic Hermitian test matrix $D$ with $\tau(D^2) = 1$. Here $\partial_a = \partial/\partial g_a$. Thus $L_Y$ bounds the sensitivity of each coefficient $\tau(DY)$ to the Gaussian coordinates. We will later verify this condition for the particular matrix functions used in the response calculation. 

    Applying the Gaussian Poincar\'e inequality \cite{haagerup2007newapplicationrandommatrices}  $\mathbb{E}|h-\mathbb{E}h|^2 \leq \mathbb{E}\sum_a|\partial_a h|^2$ allows us to express this in terms of a variance bound $\mathbb{E}|\tau(D(Y-\mathbb{E}Y))|^2 \leq \mathbb{E}\sum_a|\partial_a\tau(DY)|^2\le\rho L_Y^2$. This bounds the amount each fixed, normalized operator direction can contribute to the total mean-square fluctuation. Summing over an orthonormal basis of End$(\mathcal{H}_Q)$ gives $\mathbb{E}\norm{Y - \mathbb{E}Y}^2_{2,r} \leq d^2 \rho L_Y^2$. As we see now, naively applying Gaussian concentration in each fixed direction introduces a prohibitively large dimension factor.
    
    To circumvent this dimension factor, we choose a body-degree cutoff $\ell$ and split the operator space into two sectors. We then track the number of operator directions in the low-degree sector, while suppressing the high-degree sector using the covariant channel. Let $\Pi_{\leq \ell}$ project onto $\mathcal{W}_{\ell}$, with $0 \leq \ell < Q$. The low-degree space has dimension
    \begin{equation}
        D_\ell=\rank\Pi_{\leq\ell}=\binom N\ell^2.
    \end{equation}
    Choose a deterministic Hermitian orthonormal basis of $\mathcal{W}_\ell$, with $\tau(D_{\mu}D_{\nu})=\delta_{\mu\nu}$ and summing the variance bound over this basis gives
    \begin{equation}
        \mathbb{E}\norm{X_{\leq \ell}}^2_{2,\tau} = \sum_{\mu=1}^{D_\ell}\mathbb{E}|\tau(D_{\mu} X)|^2 \leq D_{\ell}\rho L_Y^2. 
    \end{equation}
    As we have shown previously, $\mathcal{S}$ is a contraction in normalized Hilbert-Schmidt norm, we have for the low-degree sector
    \begin{equation}
        \left(\mathbb E\|\mathcal{S}(X_{\le\ell})\|_{2,\tau}^{2}\right)^{1/2} \leq \sqrt{D_{\ell}\rho}L_Y.
    \end{equation}
    For the high-degree sector, instead of counting all the remaining dimensions, we bound how much of the remaining fluctuation survives after applying the covariance channel $\mathcal{S}$. From the previous stage, we know that the largest eigenvalue of the sector is
    \begin{equation}
        \vartheta_\ell=\max_{s>\ell}r_s\leq r^{\ell+1}.
    \end{equation}
    Since each $s-$sector is orthogonal, we have $\norm{\mathcal{S}(X_{>\ell})}^2_{2,\tau} = \sum_{s>l}r_s^2\norm{X_s}^2_{2,\tau} \leq \vartheta_\ell^2\norm{X_{>\ell}}^2_{\tau}\leq \vartheta_\ell^2\norm{X}^2_{2,\tau}$. Therefore,
    \begin{equation}
        \left(\mathbb E\|\mathcal{S}(X_{>\ell})\|_{2,\tau}^{2}\right)^{1/2} \leq \vartheta_\ell \left(\mathbb E\|X\|_{2,\tau}^{2}\right)^{1/2}.
    \end{equation} 
    Combining the low- and high-degree estimates, we have
    \begin{equation}\label{eq:fluctuation_bound}
        \left(\mathbb{E}\norm{\mathcal{S}(Y-\mathbb{E} Y)}_{2,\tau}^2\right)^{1/2} \leq\sqrt{D_\ell\rho}\,L_Y +\vartheta_\ell\left(\mathbb{E}\norm{Y-\mathbb{E} Y}_{2,\tau}^2 \right)^{1/2}.
    \end{equation}

    \paragraph{Applying the split to the resolvent functions.} To apply the fluctuation estimate to $G(z)$ and $F = G_1BG_2$, we verify that they satisfy the condition in \cref{eq: Gaussian_trace_dir_condition}. For $Y = G$, cyclicity of trace gives $\partial_a \tau(DG) = \tau(A_a GDG)$, so
    \begin{equation}
        \sum_a |\partial_a \tau (DG)|^2 \leq \rho \norm{GDG}^2_{2,\tau}\leq \rho \eta^{-4}. 
    \end{equation}
    Hence we can choose $L_G = \eta^{-2}$. Note that no operator bound on $D$ is needed, the only condition is that $\norm{D}_{2,\tau}=1$. For $Y = F$, differentiation and cyclicity gives $\partial_a \tau(DF) = \tau(A_aT_1)+\tau(A_aT_2)$, where $T_1 = G_1BG_2DG_1$, $T_2 = G_2DG_1BG_2$, so
    \begin{equation}
        \sum_a|\partial_a\tau(DF)|^2 \leq 2\rho(\norm{T_1}^2_{2,\tau}+\norm{T_2}^2_{2,\tau})\leq 4\rho\eta^{-6}.
    \end{equation}
    Hence we can choose $L_F = 2\eta^{-3}$. For the second term in \cref{eq:fluctuation_bound}, we apply $\mathbb{E}\norm{X - \mathbb{E}X}_{2,\tau}^2 \leq \mathbb{E}\norm{X}_{2,\tau}^2$ to get $\mathbb{E}\norm{G-gI}^2_{2,\tau}\leq \eta^{-2}$ and $\mathbb{E}\norm{F-\kappa B}^2_{2,\tau}\leq \eta^{-4}$. Since $\eta \leq 1$, substituting into \cref{eq:fluctuation_bound} gives
    \begin{align}
        \left(\mathbb{E}\norm{\mathcal{S}(G-gI)}^2_{2,\tau}\right)^{1/2} &\leq \sqrt{D_\ell \rho}\eta^{-2}+\theta_\ell\eta^{-1} \leq e_\ell\eta^{-2},\\\left(\mathbb{E}\norm{\mathcal{S}(F-\kappa B)}^2_{2,\tau}\right)^{1/2} &\leq 2\sqrt{D_\ell \rho}\eta^{-3}+\theta_\ell\eta^{-2}\leq 2e_\ell\eta^{-3},
    \end{align}
    where $e_\ell = \sqrt{D_\ell \rho}+ \vartheta_\ell$. These bound the fluctuation of the responses around the means of the actual complex SYK ensemble. 

    Now we are able to finally bound $e_z = \mathbb{E}\tau[\mathcal{S}(\delta G)\delta G]$ and $e_{12} = \mathbb{E}\tau[B\mathcal{S}(\delta G_1)\delta F]+\mathbb{E}\tau[B \mathcal{S}(\delta F) \delta G_2]$. Applying Cauchy-Schwarz for the Hilbert-Schmidt product and for scalar product yields 
    \begin{equation}
        |e_z| \leq e_\ell \eta^{-3} , \qquad |e_{12}| \leq 3e_\ell \eta^{-4}.
    \end{equation}
    Then $|g(z)-m(z)| \leq e_\ell \eta^{-4}$. Substituting into \cref{eq:complex_syk_ensemble_reference_bound_kappa} with $\eta \leq 1$, $r \leq 1$ gives
    \begin{equation}\label{eq:resolvent_eigenvalue_bound}
        |\kappa(z,w) - \kappa_0(z,w)| \leq \frac{6 e_\ell}{1-r} \eta^{-6}.
    \end{equation}
    It follows that the SYK resolvent response is close to the reference resolvent response. 

    \paragraph{Closeness of the response functions.} We now know that the actual ensemble and the reference are close in terms of resolvents. The final step is to express time evolution as an integral of resolvents and bound the difference between their time responses. Writing $\hat{H}_0 = \sum_a g_aA_a$, Gaussian integration by parts yields 
    \[
    \mathbb{E}\tau(\hat{H}_0^{2k}) = \sum_{j=0}^{2k-2}\mathbb{E}\sum_a \tau(A_a \hat{H}_0^j A_a \hat{H}_0^{2k-2-j}).
    \]
    For $k \geq 2$, diagonalize $\hat{H}_0$ with eigenvalues $\gamma_{\alpha}$. For $0 \leq j \leq 2k-2$, applying AM-GM inequality and $\sum_a A_a^2 = I$ gives $\left|\sum_a\tau(A_a \hat{H}_0^j A_a \hat{H}_0^{2k-2-j})\right| \leq \frac{1}{d}\sum_{a,\alpha,\beta}|(A_a)_{\alpha \beta}|^2|\gamma_{\beta}|^j|\gamma_{\alpha}|^{2k-2-j} \leq \tau(|\hat{H}_0|^{2k-2})$. Therefore
    \begin{equation}
        \mathbb{E}\tau(\hat{H}_0^{2k}) \leq (2k-1)\mathbb{E}\tau(\hat{H}_0^{2k-2}) \leq (2k-1)!! \leq (2k-1)^k,
    \end{equation} 
    where $(2k-1)!! = (2k-1)(2k-3)\cdots3 \cdot 1$ is the odd double factorial. Since the actual Hamiltonian can have arbitrarily large eigenvalues, we introduce a smooth spectral cutoff and show that it changes the response very little. Fix a positive integer $M$ as an auxiliary cutoff parameter and let $R = 2\sqrt{M}$. The spectral theorem imply
    \begin{equation}
        \mathbb{E}\tau \mathbf{1}_{\{|\hat{H}_0| > R\}} \leq \frac{(2M-1)^M}{(4M)^M} \leq 2^{-M}. 
    \end{equation}
    Hence the expected fraction of spectral weight outside the cutoff is exponentially small in $M$. 
    Choose a smooth function $0 \leq \chi \leq 1$ such that $\chi(x) = 1$ for $|x| \leq 1$ and $\chi(x) = 0$ for $|x| \geq 2$. Define $h_{\mp}(x) = \chi(x/R)e^{\mp iux}$, so $h_{\mp}$ are smoothly truncated versions of $e^{\mp iux}$.

    Let the cutoff response be $f_R(u) = \mathbb{E}\tau[Bh_-(\hat{H}_0)Bh_+(\hat{H}_0)]$. For any particular Hamiltonian sample, the cutoff satisfies $\mathbb{E}\norm{e^{\mp iu\hat{H}_0}-h_{\mp}(\hat{H}_0)}^2_{2,\tau} \leq  \mathbb{E}\tau\mathbf{1}_{\{|\hat{H}_0| > R\}}\leq 2^{-M}$. Telescoping the two factors and applying Cauchy-Schwarz yields $|f(u) - f_R(u)| \leq 2^{1-M/2}$. The reference response has no cutoff error since its spectral variables lie in $[-2, 2] \subseteq [-R,R]$.

    To express the cutoff functions through resolvents, we construct integration weights that suppress the resolvent singularity since resolvents become large near the real axis. Choose a fixed smooth $\psi$ supported in $[-1,1]$ and equals one near zero, and define
    \begin{equation}
        \Tilde{h}_{\pm}(x+iy) = \psi(y)\sum_{k=0}^7\frac{(iy)^k}{k!}h_{\pm}^{(k)}(x), \qquad \Bar{\partial}=\frac{1}{2}(\partial_x + i\partial_y).
    \end{equation}
    Cancellation of consecutive Taylor terms gives $|\Bar{\partial}\Tilde{h}(x+iy)|\leq C(1+|u|)^8|y|^6$, with support in $\{|x| \leq 2R, |y| \leq 1 \}$. Following \cite{Cipolloni_2022}, by Helffer-Sj\"ostrand representation we have
    \begin{equation}
        h_{\pm}(T) = -\frac{1}{\pi}\int_{\mathbb{C}}\Bar{\partial}\Tilde{h}_{\pm}(z)(zI-T)^{-1}dxdy
    \end{equation}
    for Hermitian $T$. Applying this to both cutoff factors gives
    \begin{equation}\label{eq:fR_Fu}
        f_R(u)-F_u(r)=\frac{1}{\pi^2} \int_{\mathbb{C}^2} \Bar{\partial}\Tilde{h}_-(z_1)\Bar{\partial}\Tilde{h}_+(z_2)[\kappa(z_1,z_2)-\kappa_0(z_1,z_2)]d^2z_1 d^2z_2. 
    \end{equation}
    Therefore we see that the difference between time responses is an integral of the difference between resolvent responses. \cref{eq:resolvent_eigenvalue_bound} bounds the bracket by $\frac{6 e_\ell}{1-r}\min \{|y_1|,|y_2|\}^{-6}$. 

    The imaginary integrals each range over an interval of fixed length, so contribute an absolute constant, while the real integrals contribute $\mathcal{O}(R^2) = \mathcal{O}(M)$. Combining with \cref{eq:fR_Fu}, we have
    \begin{equation}
        |f(u)-F_u(r)| \leq A_0 \frac{M e_\ell}{1-r}(1+|u|)^{16}+2^{1-M/2},
    \end{equation}
    with an absolute $A_0$. Take $M=N$, choose $\ell = \lfloor p/32 \rfloor$, we can bound the high-degree contribution
    \[
    \vartheta_\ell \leq r^{\ell +1 } \leq e^{-(4p/N)(\ell+1)} \leq  e^{-p^2/(8N)}.
    \]
    For the low-degree terms, using $\rho \leq \binom{N}{p}^{-1}$, $\binom{N}{p} \geq (N/p)^p$, and $N/p \geq 2$, binomial estimates give $\ln \sqrt{D_{\ell}\rho} \leq \frac{p}{32}\ln\frac{32eN}{p}-\frac{p}{2}\ln\frac{N}{p} \leq -\frac{p^2}{8N}$. Therefore we have $e_\ell \leq 2e^{-p^2/8N}$. Substituting $1-r \geq 2p/N$ proves the desired result.
\end{proof}

We can now prove the main theorem.
\begin{proof}[Proof of \cref{thm:growing_deg_SYK_nogo}]
\cref{eq:growing_syk_tracenormdual}, \cref{lem:growing_syk_comparison_response}, and \cref{lem:growing_syk_complex_vs_reference} give the lower bound
\begin{equation}
    \epsilon_t(u_A/s_0, u_B/s_0) \geq [c_0r(1+|u_A|)^{-3}-\Delta_{N,p}(u_A)]_+[c_0r(1+|u_B|)^{-3}-\Delta_{N,p}(u_B)]_+.
\end{equation}
For a fixed $C>0$, consider all $|u|\leq N^C$. Since $p \leq Q-1 = N/2-1$, $r \geq \frac{1}{N-1}$, so $L(u) = c_0r(1+|u|)^{-3} \geq \frac{c_0}{8}N^{-1-3C}$. Under \cref{eq:growing_syk_p_condition}, the factor $e^{-p^2/8N} = N^{-\omega(1)}$ dominates every fixed polynomial, so 
\[
\sup_{|u| \leq N^C}\Delta_{N,p}(u) \leq A2^{16}N^{2+16C-\omega(1)}+2^{1-N/2} = o(N^{-1-3C}). 
\]
Therefore for sufficiently large $N$, we have $\Delta_{N,p}(u) \leq \frac{1}{2}L(u)$ for all $|u| \leq N^C$. In particular, $f(u) \geq L(u)/2 > 0$ uniformly throughout the time window. Therefore for all $t \geq 1$,
\begin{equation}
    \epsilon_t(u_A/s_0,u_B/s_0) \geq \frac{1}{4}c_0^2r^2(1+|u_A|)^{-3}(1+|u_B|)^{-3}.
\end{equation}
\end{proof}

\subsection{The Double Scaling Limit}
The same observable identified in for the growing interaction order regime extends the no-go theorem to the double-scaling limit, where $p^2/N$ is kept fixed as $N \rightarrow \infty$, for a polynomially growing initial time window. We retain the complex-SYK ensemble, maximally entangled input, and trace-norm error $\epsilon_t$ introduced in the preceding sections. We further take $N$ even, $Q = N/2$, $d=\binom{N}{Q}$, and integers $p = p(N)$ such that for $N \rightarrow \infty$,
\[
\quad \frac{p^2}{N} \rightarrow \lambda_c \in (0,\infty).
\] 
It follows from \cref{lem:SYK_growing_order_general} that the bound $\hat{\epsilon}_t(u_A,u_B) \geq [1-a_{N,p}u_A^2]_+[1-a_{N,p}u_B^2]_+$ is uniformly positive when $|u_A|, |u_B| \leq \eta a_{N,p}^{-1/2}$ for every fixed $0< \eta <1 $. In the double-scaling regime, $a_{N,p}^{-1/2}  \sim N^{1/4}/(2\lambda_c^{1/4})$. Therefore, the no-go theorem holds for the normalized time window $|u_A|,|u_B| \leq T_N =o(N^{1/4})$, where $\hat{\epsilon}_t(u_A,u_B) \geq 1- o(1)$. Physical times are again obtained by dividing the normalized time windows by $s_0$. The behavior of the double-scaling SYK beyond this time window remains open, and we leave the investigation for future work.

\section*{Acknowledgements}
The authors would like to thank William Munizzi for suggesting pseudo-non-local magic as an interesting direction to explore after our early pseudoentanglement results, Adam Bouland for help with proof ideas and Patrick Hayden, Michelle Xu, Wayne Weng, Charles Cao, Vedika Khemani, Cheng Gong, Anqi Li, and Xiaoliang Qi for helpful discussions. This work was partially supported by the National Science Foundation under award No. 2016245 and 2440805 and by the DOE Office of Science under grant agreement DE-SC0025934. AM thanks the Herb and Jane Dwight Stanford Graduate Fellowship. HW acknowledges support from Knight-Hennessy Scholars. SL thanks the Oxford CS departmental scholarship.

\section*{AI usage statement}
During the development of this work, the authors used OpenAI GPT 5.6-Sol as an interactive research aid. 
The authors first established bipartite constructions of pseudoentanglement with tunable pseudo-nonlocal magic, then provided their proofs and relevant context to the tool as a starting point for proving our conjectured multipartite extensions. For the GUE, SYK, and PRU/PRS comparison sections, the authors suggested the set-up, and used the tools to suggest proof techniques.
The authors took the suggested proof techniques and worked on them, iterating in collaboration with the tools, to come up with the final proof.
The authors subsequently reconstructed, simplified, and wrote up all proofs and calculations.
The authors take full responsibility for the correctness and presentation of the work.
\appendix

\section{\texorpdfstring{$O(n)$}{O(n)} copy distinguisher for locally rotated stabilizer states}\label{sec:distinguisher}

\begin{proposition}\label{prop:distinguisher}
    There exists an $O(n)$-copy measurement that distinguishes locally rotated stabilizer states from Haar random states.
\end{proposition}
\begin{proof}
    Let:
    \[
    \mathcal{W}_t = \textrm{span}\left\{\left[ \left( \otimes_{i=1}^n U_i\right)\ket{S}\right]^{\otimes t}: \ket{S} \in \textrm{Stab}_n, U_i \in U(2) \right\} 
    \]
    Consider measuring $\{\Pi_{\mathcal{W}_t},\mathbb{I}-\Pi_{\mathcal{W}_t} \}$. Every locally rotated stabilizer state is accepted with probability one.  We will demonstrate that Haar random states are rejected with probability exponentially close to one for $t=n$.

    To see this, note first that all stabilizer states are locally equivalent to graph states \cite{Van_den_Nest_2004}. Since the local Clifford can be absorbed into the $U_i$, we only have to consider the set of all $2^{\binom{n}{2}}$ graph states when determining the dimension of $\mathcal{W}_t$.  We also have that:
    \[
    \dim \textrm{span}\{U^{\otimes t}: U \in U(2)\} \leq \binom{t+3}{3}
    \]
    because the entries of $U^{\otimes t}$ are homogeneous degree-$t$ polynomials in the four entries of $U$. Consequently,
    \[
    \dim \mathcal{W}_t \leq 2^{\binom{n}{2}}\binom{t+3}{3}^n
    \]
    Recall that $\mathbb{E}_{\psi \sim H}[\ketbra{\psi}^{\otimes t}] = \frac{\Pi_{sym}}{\binom{2^n+t-1}{t}}$ \cite{harrow2013churchsymmetricsubspace}. Therefore, since $\mathcal{W}_t \subseteq \textrm{Sym}^t(\mathbb{C}^{2^n})$, we have:
    \[
    \textrm{Pr}_H[\textrm{accepts}] = \frac{\dim \mathcal{W}_t}{\binom{2^n+t-1}{t}} \leq \frac{2^{\binom{n}{2}}\binom{t+3}{3}^n}{\binom{2^n+t-1}{t}}
    \]
    Taking $t=n$ gives:
    \[
     \textrm{Pr}_H[\textrm{accepts}] \leq 2^{-\frac{1}{2}n^2 + O(n\log n)} = 2^{-\Omega(n^2)}
    \]
    
\end{proof}

\section{Details for comparing the preparation unitaries for PRS to PRUs}\label{app:proofs for generating}

In this section, we consider two resources for comparison. They are T state cost before a free final local unitary and ordinary T state cost.

\paragraph{Notation in this section}

We use forward oracle PRU security as in \cref{def:gen:prior-pru} with security parameter $n$. Write $d_{\mathrm{sys}}=2^n$ and $F(\psi,\phi)=|\langle\psi|\phi\rangle|^2$ for pure states. For an $N$ qubit unitary $X$, use the normalized Choi state

\[
 \ket{J_X}=(X\otimes I)\ket{\Phi_{2^N}},
\]

where $\ket{\Phi_{2^N}}$ is the normalized maximally entangled state in the computational basis as in the preliminaries. The purity estimates below and the comparison in \cref{app:merge:terminal-proofs} use even $n\ge2$ and a public balanced cut $A:B$.

For the preparations $W_{\boldsymbol\xi}$ of \cref{sec:generating}, the cut groups whole blocks, so $U_{\boldsymbol\xi}=U_{A,\boldsymbol\xi}\otimes U_{B,\boldsymbol\xi}$. The ordinary cost results in \cref{genext:subsec:ordinary-cost} require no bipartition and allow any $n\ge1$. 

In this section, $\mathcal P_N=\{I,X,Y,Z\}^{\otimes N}$ includes the identity. We label its elements by $z=(a,b)\in\mathbb F_2^{2N}$ using $P_{(a,b)}=\bigotimes_{j=1}^N i^{a_jb_j}X^{a_j}Z^{b_j}$.

\subsection{T state cost with a free final local unitary}\label{app:merge:terminal-proofs}

\paragraph{Results}
We now count T states allowing one free local output unitary.

\paragraph{Purity quantities for the implementation bounds} 
For an $n$ qubit unitary $V$, split its Choi reference into $A_0B_0$ corresponding to the physical cut $A:B$, and define

\begin{equation}
 \begin{gathered}
 \mathfrak q(V)=\operatorname{Tr}\!\left[
  \left(\operatorname{Tr}_{AA_0}\ket{J_V}\bra{J_V}\right)^2\right],\\
 \mathfrak p(V)=4^{-n}\sum_{P\in\mathcal P_n}\mathfrak q(VPV^\dagger),
 \qquad B(V)=-\log_2\mathfrak p(V).
 \end{gathered}
 \label{eq:gen:pauli-purity}
\end{equation}

Here $\mathfrak q(V)$ is the purity of the normalized operator Schmidt spectrum. In the forward conjugation convention of \cref{sec:generating}, $\mathfrak p(V)=1-\mathcal G_{A:B}(V)$. In particular, $\mathfrak p(W_{\boldsymbol\xi})=1$ and $B(W_{\boldsymbol\xi})=0$.

\begin{lemma}[Forward query purity estimate]
\label{lem:gen:forward-purity-tests}

An efficient test using four parallel forward queries to $V$ accepts with probability $(1+\mathfrak p(V))/2$. For a Haar random unitary $H$ on the balanced cut,

\begin{equation}
 \begin{split}
 h_{4,n}:=\mathbb E_H\mathfrak p(H)
 &=1-\frac{(d_{\mathrm{sys}}-1)^2(d_{\mathrm{sys}}^2-10)}
 {d_{\mathrm{sys}}^2(d_{\mathrm{sys}}^2-9)}\\
 &=2^{1-n}+O(2^{-3n}).
 \end{split}
 \label{eq:gen:haar-four}
\end{equation}

For an ensemble $\{U_\xi\}$, let $\eta_4(n)$ be the absolute difference between this test's average acceptance probabilities for the ensemble and for Haar. Then

\begin{equation}
 \mathbb E_\xi\mathfrak p(U_\xi)
 \le\nu_{4,n}:=h_{4,n}+2\eta_4(n).
 \label{eq:gen:nu4}
\end{equation}
For a forward secure PRU, $\nu_{4,n}=\negl(n)$.
\end{lemma}

\begin{definition}[Implementation costs]
\label{genaudit:def:terminal-architecture}
We consider trace preserving adaptive protocols that terminate with probability one for every input, with finitely many operations and qubits in each terminating branch. 
The permitted operations are global Clifford gates, preparation of stabilizer ancillas, Pauli measurements, classical randomness, classical feedforward, and discarding of registers. 
The only nonstabilizer resources supplied are independent copies of $\ket T=(\ket0+e^{i\pi/4}\ket1)/\sqrt2$ and an optional finite pure catalyst, which is initially independent of the input and returned exactly for every input.  
The final operation is a free local unitary $L_{A,j}\otimes L_{B,j}$ acting only on the physical output registers. 
The complete sequence $j$ of measurement outcomes and classical random choices takes values in a standard Borel space and all choices depending on this sequence are measurable.

With $t_j$ the number of supplied T states and $\mu_\Pi(dj)=p_\Pi(dj\mid I/d_{\rm in})$, set that 
\[
 t_{\max}(\Pi)=\operatorname*{ess\,sup}_{j\sim\mu_\Pi}t_j,
 \qquad t_{\rm av}(\Pi)=\sup_\rho\int t_j\,p_\Pi(dj\mid\rho).
\]

For $0\le\varepsilon<1$, define

\begin{equation}
 \mathsf T^{\rm term}_\varepsilon(V)=\inf_\Pi t_{\max}(\Pi),\qquad
 \mathsf T^{\rm term,av}_\varepsilon(V)=\inf_\Pi t_{\rm av}(\Pi),
 \label{merge:eq:terminal-cost-definition}
\end{equation}

over protocols with $\tfrac12\|\mathcal E_\Pi-\mathcal V\|_\diamond \le\varepsilon$, where $\mathcal V(\rho)=V\rho V^\dagger$. empty infima are $+\infty$. Protocols need not be efficient. Setting that $L_{A,j}\otimes L_{B,j}=I$ defines the ordinary costs $\mathsf T_\varepsilon$ and $\mathsf T^{\rm av}_\varepsilon$.
For $V^{\otimes k}$ the terminal cut is $A^k:B^k$, allowing coupling within each lab.
\end{definition}

The normalized Choi fidelity is $F_{\rm Ch}(V,\mathcal E)= \langle J_V|(\mathcal E\otimes\operatorname{id})(\Phi_{d_{\mathrm{sys}}}) |J_V\rangle$, where $\Phi_{d_{\mathrm{sys}}}$ is the normalized Bell projector. the input dimension for $V^{\otimes k}$ is $d_{\mathrm{sys}}^k$.

\begin{theorem}[Cost before a free local output correction]
\label{genaudit:thm:terminal-architecture}
Assume $B=B(V)$ and $k\ge1$. Every suitable implementation with $t_{\max}\le t$ satisfies

\begin{equation}
 F_{\rm Ch}(V^{\otimes k},\mathcal E)
 \le\min\{1,2^{(t-kB)/4}\}.
 \label{genaudit:eq:terminal-architecture-bound}
\end{equation}

Thus for $0\le\varepsilon<1$,

\begin{equation}
 \begin{split}
 \mathsf T^{\rm term}_\varepsilon(V^{\otimes k})
 &\ge[kB+4\log_2(1-\varepsilon)]_+,\\
 \mathsf T^{\rm term,av}_\varepsilon(V^{\otimes k})
 &\ge kB\left[1-\frac{\varepsilon}{1-2^{-kB/4}}\right]_+\quad(B>0).
 \end{split}
 \label{merge:eq:terminal-collective-costs}
\end{equation}

The second lower bound is zero for $B=0$. The bounds remain valid after replacing $B$ by any positive lower bound. Every complete Bell preparation $W_{\boldsymbol\xi}=U_{\boldsymbol\xi}C_G$ has

\begin{equation}
 \mathsf T^{\rm term}_0(W_{\boldsymbol\xi}^{\otimes k})
 =\mathsf T^{\rm term,av}_0(W_{\boldsymbol\xi}^{\otimes k})=0.
 \label{genaudit:eq:terminal-architecture-PRS}
\end{equation}

For every forward secure PRU there is a deterministic $\beta_n=\omega(\log n)$ such that $B(U_\xi)\ge\beta_n$ except with negligible probability over the key. On this same event, the cost bounds with $B=\beta_n$ hold simultaneously for all $k$ and $\varepsilon$.
\end{theorem}

\begin{corollary}[A comparator with linear T state costs]
\label{genadv:thm:design-comparator}
Let $\{U_\xi\}$ be a forward secure PRU ensemble and independently sample $G_\theta$ from an efficiently sampled and implemented approximate unitary $4$-design $\mathcal G$ which satisfies $\|\mathcal N_{4,\mathcal G}-\mathcal N_{4,H}\|_\diamond\le2^{-3n}$. Then $Z_{\xi,\theta}=G_\theta U_\xi$ is a PRU. For every fixed $0<\gamma<1$, with probability $1-O(2^{-\gamma n})$,

\begin{equation}
 B(Z)\ge c_n:=(1-\gamma)n.
 \label{genadv:eq:common-design-event}
\end{equation}

On this event, \cref{merge:eq:terminal-collective-costs} holds with $B=c_n$. In particular, both one copy T state costs before a free final local unitary are $\Omega(n)$ at every fixed $0\le\varepsilon<1$, while the complete Bell preparations have zero exact cost by \cref{genaudit:eq:terminal-architecture-PRS}.
\end{corollary}

\paragraph{Proof overview}
We first refine the protocol into pure state branches. By additivity of stabilizer nullity and exact return of the pure catalyst, the nullity of each branch is bounded above by its T-state count.
We then bound the fidelity using fourth moments of Pauli expectation values, exploiting invariance under local unitaries to account for the final local correction. 
Averaging over the branches gives the cost bounds with concavity providing the lower bound on the expected cost. 
Finally, tests using only forward queries establish these bounds for PRUs with negligible failure probability, while composition with an independently sampled approximate unitary 4 design strengthens the lower bounds to linear scaling in the number of qubits.

\paragraph{Proof setup}
For an $N$ qubit pure state, define its stabilizer labels and nullity by
\[
 \mathcal S_\psi=\{z\in\mathbb F_2^{2N}:
 |\langle\psi|P_z|\psi\rangle|=1\},\qquad
 \nu_{\rm st}(\psi)=N-\dim_{\mathbb F_2}\mathcal S_\psi
\]
\cite{genext:Beverland2020}. 

The purity in \cref{eq:gen:pauli-purity} obeys that 
\begin{equation}
 \mathfrak p((L_A\otimes L_B)V)=\mathfrak p(V),\qquad
 \mathfrak p(V^{\otimes k})=\mathfrak p(V)^k.
 \label{merge:eq:p-invariance-product}
\end{equation}

These follow from local invariance of operator Schmidt coefficients and factorization of the Pauli average.

\begin{lemma}[Pure branch reduction]\label{lem:gen:pure-branches}
For a normalized Bell input with untouched reference, we can refine the protocol into branches with pure conditional states without changing its channel or either T state cost. Before the final local unitary, the joint state $\phi_j$ of the output and reference satisfies $\nu_{\rm st}(\phi_j)\le t_j$ with probability one.
\end{lemma}

\begin{lemma}[Nullity purity bound]\label{genext:lem:nullity-purity}
If $\nu_{\rm st}(\phi)\le t$ on the $2n$ Choi qubits and $F=|\langle\phi|J_{LV}\rangle|^2$, where $L=L_A\otimes L_B$, then
\begin{equation}
 \mathfrak p(V)\ge2^{-t}F^4.
 \label{genext:eq:nullity-purity}
\end{equation}
\end{lemma}

\subsubsection{Proofs}

\begin{proof}[Proof of \cref{lem:gen:forward-purity-tests}]
Set 
\[
 Q_4=d_{\mathrm{sys}}^{-2}\sum_{P\in\mathcal P_n}P^{\otimes4},
 \qquad
 T_A=\operatorname{SWAP}_{12}^{A}\operatorname{SWAP}_{34}^{A}.
\]
At each qubit position, choose one of the four Bell states uniformly and prepare that same state on register pairs $12$ and $34$. This prepares the normalized state $Q_4/d_{\mathrm{sys}}^2$. Apply $V^{\otimes4}$ and measure $T_A$. The swap identity, equivalently \cite[Eq.~(6)]{Andreadakis_2026} in our forward conjugation convention, gives
\[
 \mathfrak p(V)=d_{\mathrm{sys}}^{-2}\operatorname{Tr}
 [T_AV^{\otimes4}Q_4(V^\dagger)^{\otimes4}].
\]
Thus the $+1$ outcome has probability $(1+\mathfrak p(V))/2$. The adjoints in this density matrix expression require no inverse oracle queries. Haar invariance under inversion and \cite[Proposition~3]{Andreadakis_2026} give \cref{eq:gen:haar-four}. Mean purity differences are twice the acceptance probability differences which proves \cref{eq:gen:nu4}. Forward PRU security makes $\eta_4(n)$ negligible.
\end{proof}

\begin{proof}[Proof of \cref{lem:gen:pure-branches}]
Express each mixed stabilizer ancilla as a mixture of pure stabilizer states. Measure each register in the computational basis immediately before discarding it, and apply the same measurement to any remaining auxiliary registers before the final local unitary. Leave the physical output, reference, and catalyst registers untouched.  Include the additional outcomes in the classical information describing each branch, without using them for feedforward. This preserves the implemented channel and the distribution of T state counts for every input, while ensuring that the conditional states for the Bell input are pure almost everywhere. Stabilizer nullity is additive under tensor products, invariant under Clifford operations, zero for pure stabilizer states, and equal to one for $\ket T$. A Pauli measurement can remove at most one independent stabilizer generator.  If a generator is lost, the measured Pauli with the appropriate sign, provides a replacement. Thus stabilizer nullity cannot increase in any measurement branch of nonzero probability.

The exactly returned pure catalyst factors almost surely. Cancelling its nullity proves the claim. Refined records remain standard Borel and have probability one by almost sure termination.

Since $\rho\le d_{\rm in}(I/d_{\rm in})$, $p_\Pi(E\mid\rho)\le d_{\rm in}\mu_\Pi(E)$ for every event $E$. Thus $t_{\max}$ bounds consumption almost surely on every input, and $t_{\rm av}\ge\int t_j\,\mu_\Pi(dj)$.
\end{proof}

\begin{proof}[Proof of \cref{genext:lem:nullity-purity}]
Put $a_{P,Q}=\langle J_{LV}|P\otimes Q|J_{LV}\rangle$. These are the normalized Pauli coefficients of $LVQ^{\mathsf T}V^\dagger L^\dagger$, so $A_Q=(a_{P_A\otimes P_B,Q})$ satisfies

\[
 \mathfrak q(LVQ^{\mathsf T}V^\dagger L^\dagger)
 =\operatorname{Tr}[(A_QA_Q^\dagger)^2]\ge\sum_P|a_{P,Q}|^4.
\]

Hence $\mathfrak p(V)\ge d_{\mathrm{sys}}^{-2}\sum_{P,Q}|a_{P,Q}|^4$. The signed stabilizer group $G_\phi$ has size $K\ge2^{2n-t}$ and projector $\Pi_\phi=K^{-1}\sum_{g\in G_\phi}g\ge|\phi\rangle\langle\phi|$. Writing $g=\epsilon_g(P_g\otimes Q_g)$, H'older's inequality gives
\[
 \sum_{g\in G_\phi}|a_{P_g,Q_g}|^4
 \ge K\langle J_{LV}|\Pi_\phi|J_{LV}\rangle^4\ge KF^4.
\]

The labels are distinct and $d_{\mathrm{sys}}^2=2^{2n}$, proving the claim.
\end{proof}

\begin{proof}[Proof of \cref{genaudit:thm:terminal-architecture}]
The two lemmas, with $L$ the inverse final correction, and \cref{merge:eq:p-invariance-product} give $F_j\le\min\{1,2^{(t_j-kB)/4}\}$ on each corrected branch. Averaging proves \cref{genaudit:eq:terminal-architecture-bound}. Measuring the target Choi projector gives $\int F_j\,\mu_\Pi(dj)=F_{\rm Ch}\ge1-\varepsilon$ at half diamond error at most $\varepsilon$, hence the worst-case cost bound.

For $B>0$, put $F_0=2^{-kB/4}$. The concave function $kB+4\log_2 F$ lies above its chord on $[F_0,1]$, so $t_j\ge kB(F_j-F_0)/(1-F_0)$. below $F_0$ the right side is nonpositive. Averaging gives the expected-cost bound, with $B=0$ following from nonnegativity. the argument also applies to any positive lower bound on $B$. Implementing $C_G^{\otimes k}$ followed by the free local $U_{\boldsymbol\xi}^{\otimes k}$ gives zero cost. By \cref{eq:gen:nu4} and Markov's inequality, $B(U_\xi)\ge\beta_n:=-\tfrac12\log_2\nu_{4,n}=\omega(\log n)$ with probability at least $1-\sqrt{\nu_{4,n}}$. On this event the cost bounds hold simultaneously for all $k$ and $\varepsilon$.
\end{proof}

\begin{proof}[Proof of \cref{genadv:thm:design-comparator}]
Set $\delta_n=2^{-3n}$. Choose a fixed finite inverse closed universal two qubit gate set in $SU(4)$ with algebraic entries, obtained from Clifford+$T$ gates by adjusting global phases. The parallel construction of \cite[Corollary~7]{brandao2016local} gives relative design error $\delta_n/2$ with polynomially many gates and \cite[Lemma~3]{brandao2016local} gives $\|\mathcal N_{4,\mathcal G}-\mathcal N_{4,H}\|_\diamond\le\delta_n$.

To prove security, sample $G_\theta$ once and apply it after every forward challenge query. Left invariance of Haar measure ensures that a Haar random challenge remains Haar random. For each fixed $\xi$, right invariance of Haar measure and the normalization of the input state and observable in \cref{lem:gen:forward-purity-tests} give that

\begin{equation}
 \mathbb E_\theta\mathfrak p(G_\theta U_\xi)
 \le h_{4,n}+\delta_n.
 \label{genadv:eq:design-purity-means}
\end{equation}

Markov's inequality therefore gives
\[
 \Pr_\theta[B(G_\theta U_\xi)<c_n]
 \le2^{c_n}(h_{4,n}+\delta_n)=O(2^{-\gamma n}),
\]
uniformly in $\xi$. Averaging over $\xi$ proves \cref{genadv:eq:common-design-event}. \cref{merge:eq:terminal-collective-costs} gives the cost bounds.

\end{proof}

\subsection{Ordinary T state cost}
\label{genext:subsec:ordinary-cost}

\paragraph{Results}

The ordinary T state cost counts the entire implementation including final local operations. Using the implementation model of \cref{genaudit:def:terminal-architecture} and the same normalized Choi convention, we define $v(V)=\nu_{\rm st}(J_V)$. Our bounds hold for arbitrary system sizes, require no bipartition, and allow adaptive protocols with exactly returned pure catalysts. While linear T gate lower bounds for Clifford + T preparation of PRSs are known \cite{genext:Grewal2024}, the channel implementation and approximation bounds below require additional arguments.

\begin{theorem}[Fixed target cost and strong converse]\label{genpoint:thm:ordinary-pointwise-rate}
For each fixed $n$ qubit $V$, $n\ge1$, there is $c_V>0$ such that, for every integer $k\ge1$, any ordinary implementation of $V^{\otimes k}$ with $t_{\max}\le t$ satisfies

\begin{equation}\label{genpoint:eq:unitary-pointwise-strong-converse}
 F_{\rm Ch}(V^{\otimes k},\mathcal E)
 \le e^{-c_V[kv(V)-t]_+}.
\end{equation}

Thus, for fixed $0\le\varepsilon<1$,

\begin{equation}\label{genpoint:eq:exact-regularized-rates}
 \liminf_{k\to\infty}\frac{\mathsf T_\varepsilon(V^{\otimes k})}{k}\ge v(V),
 \qquad
 \liminf_{k\to\infty}\frac{\mathsf T^{\rm av}_\varepsilon(V^{\otimes k})}{k}
 \ge(1-\varepsilon)v(V).
\end{equation}

Vanishing global error gives expected cost rate at least $v(V)$. any worst case rate below $v(V)$ makes half diamond error tend to one.
The target $V$ and its dimension are fixed before $k\to\infty$.
\end{theorem}

The constant $c_V$ need not be uniform in dimension. efficient tests give a separate uniform bound for the following ensembles.

\begin{corollary}[Ordinary costs for global and block local PRUs]\label{genstrong:thm:ordinary-affine-cost}
Let $V$ be sampled from a forward-secure $n$ qubit PRU ensemble, or let $V=W_{\boldsymbol\xi}=U_{\boldsymbol\xi}C_G$ be the complete preparation on $m=n/b$ equal blocks. In the latter case assume $b=\omega(\log n)$ and local PRU security against circuits of size polynomial in the global parameter $n$, with negligible advantage in $n$ uniformly over the block index.

With probability $1-\negl(n)$ over keys, simultaneously for all $0\le\varepsilon<1$,
\begin{equation}\label{genmerge:eq:ordinary-one-copy}
 \begin{gathered}
 v(V)=2n,\\
 \min\{\mathsf T_\varepsilon(V),\mathsf T^{\rm av}_\varepsilon(V)\}
 \ge[(4(1-\varepsilon)^2-2)n-o(n)]_+.
 \end{gathered}
\end{equation}

The remainder is uniform in the error and implementation. Thus both costs are $\Omega(n)$ for fixed $\varepsilon<1-1/\sqrt2$. For each $n$ and key in this event, held fixed as $k\to\infty$, \cref{genpoint:eq:exact-regularized-rates} gives rates at least $2n$ and $(1-\varepsilon)2n$.
\end{corollary}

\paragraph{Proof overview}
Because only nullity does not control approximation error, we use Bell sampling to bound the Choi fidelity of each low nullity branch through the probability assigned to an affine subspace. For fixed targets, the strict bound on non constant fourier coefficients implies exponential decay of fidelity below the nullity rate. As the system size grows, efficient tests provide uniform bounds on these probabilities. Successive coordinate projections extend the argument to multiple blocks and copies, even when implementation branches couple them. Combining these estimates with the pure branch nullity bound and averaging establishes the T state cost lower bound. 

\paragraph{Proof setup}
For a pure $N$ qubit state $\psi$, let $b_\psi$ be the distribution obtained by measuring $\psi^{\otimes2}$ in the Bell basis $(P_x\otimes I)\ket{\Phi_{2^N}}$, $x\in\mathbb F_2^{2N}$.
Set $[x,z]=a\cdot v+b\cdot u$ for $x=(a,b)$, $z=(u,v)$, and $\pi(a,b)=a\cdot b$ over $\mathbb F_2$. 

The Bell vector labeled by $x$ has $P_z\otimes P_z$ eigenvalue $(-1)^{\pi(z)+[x,z]}$, so

\begin{equation}\label{genstrong:eq:two-copy-Bell-Fourier}
 \widehat b_\psi(z)=\sum_xb_\psi(x)(-1)^{[x,z]}
 =(-1)^{\pi(z)}\langle\psi|P_z|\psi\rangle^2.
\end{equation}

Fixed parities correspond exactly to $\mathcal S_\psi$. hence the affine hull $H_\psi$ of the support has
\begin{equation}\label{genmerge:eq:Bell-affine-support}
 \dim H_\psi=2N-\dim\mathcal S_\psi=N+\nu_{\rm st}(\psi).
\end{equation}

For another pure $N$-qubit state $\phi$, let $S=\mathcal S_\phi$ and set $\epsilon_z=\langle\phi|P_z|\phi\rangle\in\{\pm1\}$ for each $z\in S$. With these signs, the operators $\epsilon_zP_z$ commute pairwise and satisfy $\epsilon_zP_z\ket{\phi}=\ket{\phi}$. They therefore form the Pauli stabilizer group of $\phi$, and
\[
 \Pi_S=|S|^{-1}\sum_{z\in S}\epsilon_zP_z
\]

is its orthogonal code projector. In particular that $\Pi_S\ket\phi=\ket\phi$ and $\Pi_S\ge\ket\phi\!\bra\phi$. Write $S^\perp=\{x:[x,z]=0\text{ for all }z\in S\}$. The Pauli operators labelled by $S$ commute pairwise, so $[x,y]=0$ for all $x,y\in S$. 
The identity $\pi(x+y)=\pi(x)+\pi(y)+[x,y]$ therefore implies that $\pi$ is linear on $S$. Since the pairing $[\cdot,\cdot]$ is nondegenerate, every linear functional on $S$ can be represented by pairing with some vector $x_0$. In particular, we can choose $x_0$ such that $[x_0,z]=\pi(z)$ for every $z\in S$. Fourier inversion expresses the probability assigned to $x_0+S^\perp$, which we bound using the Cauchy Schwarz inequality:

\[
 \left(|S|^{-1}\sum_{z\in S}
 \epsilon_z\langle\psi|P_z|\psi\rangle\right)^2
 \le |S|^{-1}\sum_{z\in S}
 \langle\psi|P_z|\psi\rangle^2
\]

Together with $\langle\psi|\Pi_S|\psi\rangle\ge F(\psi,\phi)$, this proves

\begin{equation}\label{genmerge:eq:Bell-code-coset}
 \begin{split}
 b_\psi(x_0+S^\perp)
 &=|S|^{-1}\sum_{z\in S}\langle\psi|P_z|\psi\rangle^2
 \ge\langle\psi|\Pi_S|\psi\rangle^2\ge F(\psi,\phi)^2,\\
 \dim(x_0+S^\perp)&=N+\nu_{\rm st}(\phi).
 \end{split}
\end{equation}

This affine set may couple factors. If $b_i(A_i)\le g_i(\dim A_i)$ for every nonempty affine set in factor $i$, successive conditioning gives

\begin{equation}\label{genmerge:eq:affine-fibers}
 (\bigotimes_{i=1}^L b_i)(A)\le\prod_{i=1}^L g_i(d_i),\qquad
 d_i=\dim A^{(i)}-\dim A^{(i-1)},\quad \sum_i d_i=\dim A,
\end{equation}

where $A^{(i)}$ projects $A$ onto its first $i$ factors:
every nonempty crossection of $A^{(i)}\to A^{(i-1)}$ has dimension $d_i$.

\subsubsection{Proofs}

\begin{proof}[Proof of \cref{genpoint:thm:ordinary-pointwise-rate}]
For pure $N$ qubit $\psi$, put $\nu=\nu_{\rm st}(\psi)$, $h=N+\nu$, and

\[
 \kappa_\psi=\tfrac12\left(1+
 \max_{z\notin\mathcal S_\psi}|\langle\psi|P_z|\psi\rangle|^2\right)<1.
\]

A proper affine subset of $H_\psi$ lies in a hyperplane with nonconstant parity, so its probability is at most $\kappa_\psi$ by \cref{genstrong:eq:two-copy-Bell-Fourier}. Thus any dimension $d$ affine subset, $d\le h$, has probability at most $\kappa_\psi^{(h-d)/h}$. For a $kN$ qubit $\phi$ with $\nu_{\rm st}(\phi)\le t$, intersect the coset in \cref{genmerge:eq:Bell-code-coset} with $H_\psi^k$.

An empty intersection gives zero overlap. Otherwise its dimension is at most $\min\{kh,kN+t\}$ and each cross-section has dimension at most $h$.  \cref{genmerge:eq:affine-fibers} therefore gives

\begin{equation}\label{genpoint:eq:pointwise-nullity-fidelity}
 F(\psi^{\otimes k},\phi)
 \le\kappa_\psi^{[k\nu-t]_+/(2h)}.
\end{equation}

Apply this estimate to the pure branches from \cref{lem:gen:pure-branches} with $\psi=J_V$, $N=2n$, and $c_V=-\ln\kappa_{J_V}/[2(2n+v(V))]$. Averaging proves \cref{genpoint:eq:unitary-pointwise-strong-converse}.

Half diamond error at most $\varepsilon$ implies $F_{\rm Ch}\ge1-\varepsilon$, so

\begin{equation}\label{genpoint:eq:unitary-pointwise-worst-cost}
 \mathsf T_\varepsilon(V^{\otimes k})
 \ge[kv(V)+c_V^{-1}\ln(1-\varepsilon)]_+.
\end{equation}

For expected cost, first replace the fidelity bound by its endpoint chord. If $v(V)>0$, put $q=e^{-c_Vkv(V)}$. Convexity of $e^{-c_V(kv(V)-t)}$ on $[0,kv(V)]$ gives $t_j\ge kv(V)(F_j-q)/(1-q)$, also valid for $t_j\ge kv(V)$.

Averaging gives

\begin{equation}\label{genpoint:eq:unitary-pointwise-expected-cost}
 \mathsf T^{\rm av}_\varepsilon(V^{\otimes k})
 \ge kv(V)\left[1-\frac{\varepsilon}{1-e^{-c_Vkv(V)}}\right]_+.
\end{equation}

For $v(V)=0$ the bound is zero. Dividing by $k$ proves the rates.
\end{proof}

\begin{proof}[Proof of \cref{genstrong:thm:ordinary-affine-cost}]

We use Bell sampling to test whether the stabilizer nullity is maximal and to bound the probability of outcomes lying in affine subspaces. Each sample is obtained by performing a Bell measurement on two copies of $J_X$, requiring two forward queries to the $b$ qubit oracle $X$. Given Bell measurement outcomes $x_1,\ldots,x_{8b}\in\mathbb F_2^{4b}$, we translate the outcomes by $x_1$ and compute the rank of the resulting vectors over $\mathbb F_2$. The nullity test accepts precisely when 

\[
 \operatorname{rank}_{\mathbb F_2}
 \{x_i+x_1:2\le i\le8b\}<4b,
\]
meaning that the original outcomes lie in an affine subspace of dimension strictly less than $4b$. In particular, it accepts with probability one whenever $v(X)<2b$. Let $a_M(\psi)$ be the probability that $M$ Bell samples are affinely dependent. If $a_M(\psi)\le\lambda$, then

\begin{equation}\label{genstrong:eq:affine-mass-bound}
 b_\psi(A)\le\min\{1,(\dim A+1)/M+\lambda\}.
\end{equation}

If the outcome vectors $x_i+x_1$, $2\le i\le M$, are linearly independent over $\mathbb F_2$, then at most $\dim A+1$ sampled outcomes lie in $A$. Otherwise, at most $M$ do. Averaging the number of outcomes in $A$ and dividing by $M$ gives \cref{genstrong:eq:affine-mass-bound}.

To bound both tests under Haar measure, let $D=2^b\ge2(6!-1)$ and let $P,Q$ be nonidentity Hermitian Paulis. The six copy Weingarten formula
\cite{audit46:CollinsSniady2006} gives $\mathbb E a_{P,Q}(H)^6=D^{-6}f^{\mathsf T}G^{-1}f$, where $a_{P,Q}(H)=D^{-1}\operatorname{Tr}(PHQH^\dagger)$, $G_{\sigma,\tau}=D^{\#\mathrm{cycles}(\sigma^{-1}\tau)}$ and $f_\sigma=\prod_{c\in\mathrm{cycles}(\sigma)}\operatorname{Tr}(P^{|c|})$.

Writing $G=D^6(I+E)$ gives $\|E\|\le719/D\le1/2$ and $\|f\|_2^2=15D^6+90D^4+120D^2\le225D^6$. Hence

\begin{equation}\label{genext:eq:Pauli-sixth-moment}
 \mathbb E a_{P,Q}(H)^6\le450D^{-6},\qquad
 \Pr_H[\max_{z\ne0}|\langle J_H|P_z|J_H\rangle|>1/2]
 \le28800D^{-2}.
\end{equation}

Outside this event, nontrivial Bell parities have bias at most $1/4$. A union bound over affine hyperplanes gives nullity-test acceptance at most

\begin{equation}\label{genext:eq:haar-nullity-test}
 h_b=28800\,2^{-2b}+2(2^{4b}-1)(5/8)^{8b}=e^{-\Omega(b)}.
\end{equation}

Lyapunov's inequality also gives that 

\begin{equation}\label{genmerge:eq:Haar-fourth-sum}
 \mathbb E_H\Gamma(J_H)\le C_*:=1+450^{2/3},\qquad
 \Gamma(\psi)=\sum_z\langle\psi|P_z|\psi\rangle^4.
\end{equation}

Affine dependence requires a nonempty even linear relation of weight $w\ge2$. For an $N$ qubit $\psi$, each such relation has probability $2^{-2N}\sum_z\widehat b_\psi(z)^w\le2^{-2N}\Gamma(\psi)$ by \cref{genstrong:eq:two-copy-Bell-Fourier}. There are $2^{M-1}-1$ relations, so

\begin{equation}\label{genstrong:eq:affine-Haar-bound}
 \mathbb E_H a_M(J_H)\le C_*2^{M-1-4b}.
\end{equation}

We now establish a single event over the keys on which the bounds hold for all copy numbers. For a global PRU, set $m=1$, $b=n$, $U_{\xi_1}=V$, and $C_G=I$. Otherwise retain the given blocks. Choose $r=\lceil\sqrt{b\lceil\log_2 n\rceil}\rceil=\omega(\log n)$ with $r=o(b)$ and put $M=4b-r$, $\delta_0=1+M/n^2$, $a_0=2b+\delta_0$, $r_0=M-a_0>0$ for sufficiently large $n$. Both tests have size polynomial in $n$. Forward security, Markov's inequality and a union bound give a key event of probability $1-\negl(n)$ on which every block has $a_M(J_{U_{\xi_i}})\le n^{-2}$ and $v(U_{\xi_i})=2b$. Since

\begin{equation}\label{genext:eq:block-choi-nullity}
 \ket{J_W}=(I\otimes C_G^{\mathsf T})
                 \bigotimes_{i=1}^m\ket{J_{U_{\xi_i}}},
\end{equation}

Clifford invariance and additivity give $v(W)=2n$.

Fix a key in this event. The following bounds hold deterministically for all copy numbers and implementations. For $k$ copies, set $L=mk$ and write $\ket{\Psi}=\bigotimes_{\ell=1}^{L}\ket{\psi_\ell}$, where each block Choi state $J_{U_{\xi_i}}$ appears $k$ times. Undoing the Clifford operation on the reference registers in \cref{genext:eq:block-choi-nullity} transforms each pure implementation branch into a state $\widetilde\phi_j$ with

\[
 F_j=|\langle\Psi|\widetilde\phi_j\rangle|^2,
 \qquad \nu_{\rm st}(\widetilde\phi_j)\le t_j.
\]

Here the nullity bound follows from \cref{lem:gen:pure-branches} and Clifford invariance. Applying \cref{genmerge:eq:Bell-code-coset} with $N=2bL$ gives a nonempty affine set $A_j\subseteq(\mathbb F_2^{4b})^L$ such that

\[
 F_j^2\le
 \left(\bigotimes_{\ell=1}^{L}b_{\psi_\ell}\right)(A_j),
 \qquad \dim A_j\le 2bL+t_j.
\]

Let $A_j^{(\ell)}$ denote the projection of $A_j$ onto its first $\ell$ factors, with $\dim A_j^{(0)}=0$, and define

\[
 d_{j,\ell}
 =\dim A_j^{(\ell)}-\dim A_j^{(\ell-1)}.
\]

For each fixed choice of the first $\ell-1$ coordinates in $A_j^{(\ell-1)}$, the corresponding set of possible $\ell$th coordinates is an affine subspace of dimension $d_{j,\ell}$. Moreover, $\sum_\ell d_{j,\ell}=\dim A_j$.
For the fixed key, \cref{genstrong:eq:affine-mass-bound} bounds the probability assigned to each such affine subspace by $\min\{1,(d_{j,\ell}+\delta_0)/M\}$. Combining \cref{genmerge:eq:affine-fibers} with the arithmetic geometric mean inequality then gives

\[
 \begin{split}
 F_j^2
 &\le\prod_{\ell=1}^{L}
       \min\left\{1,\frac{d_{j,\ell}+\delta_0}{M}\right\}\\
 &\le\min\left\{1,
       \prod_{\ell=1}^{L}\frac{d_{j,\ell}+\delta_0}{M}\right\}\\
 &\le\min\left\{1,
       \left(\frac{\dim A_j/L+\delta_0}{M}\right)^L\right\}\\
 &\le\min\left\{1,
       \left(\frac{a_0+t_j/L}{M}\right)^L\right\}.
 \end{split}
\]

Taking square roots and rearranging using $t_j\ge0$ proves that

\begin{equation}\label{genstrong:eq:affine-nullity-fidelity}
 F_j\le\min\{1,[(a_0+t_j/L)/M]^{L/2}\},\qquad
 t_j\ge L[MF_j^{2/L}-a_0]_+.
\end{equation}

Averaging for $t_{\max}\le t$ gives

\begin{equation}\label{genstrong:eq:ordinary-affine-worst}
 \begin{split}
 F_{\rm Ch}(V^{\otimes k},\mathcal E)
 &\le\min\{1,[(a_0+t/L)/M]^{L/2}\},\\
 \mathsf T_\varepsilon(V^{\otimes k})
 &\ge L[M(1-\varepsilon)^{2/L}-a_0]_+.
 \end{split}
\end{equation}

For expected cost with $L\ge2$, use the chord of the concave branch bound on $[q,1]$, where $q=(a_0/M)^{L/2}$. It joins $(q,0)$ to $(1,Lr_0)$ and is nonpositive below $q$, so averaging gives

\begin{equation}\label{genstrong:eq:ordinary-affine-expected}
 \mathsf T^{\rm av}_\varepsilon(V^{\otimes k})
 \ge Lr_0[1-\varepsilon/(1-(a_0/M)^{L/2})]_+.
\end{equation}

For one copy and every $m\ge1$, $F_j^{2/m}\ge F_j^2$ and Jensen's inequality instead give

\[
 \min\{\mathsf T_\varepsilon(V),\mathsf T^{\rm av}_\varepsilon(V)\}
 \ge m[M(1-\varepsilon)^2-a_0]_+
 \ge[(4(1-\varepsilon)^2-2)n-m(r+1)-4/n]_+.
\]

Since $mr=o(n)$ and $m=o(n)$, the remainder is uniform as claimed. If $m\to\infty$, the collective bounds at $k=1$ further give $\mathsf T_\varepsilon(V)\ge2n-o(n)$ and $\mathsf T^{\rm av}_\varepsilon(V)\ge(1-\varepsilon)(2n-o(n))$ for each fixed $\varepsilon<1$. Composing with $C_G$ or $C_G^\dagger$ preserves diamond error and both resource counts, so that

\begin{equation}\label{genext:eq:ordinary-Clifford-invariance}
 \mathsf T_\varepsilon(W)=\mathsf T_\varepsilon(U_{\boldsymbol\xi}),\qquad
 \mathsf T^{\rm av}_\varepsilon(W)=\mathsf T^{\rm av}_\varepsilon(U_{\boldsymbol\xi}).
\end{equation}
\end{proof}

\printbibliography

\end{document}